\documentclass[
aps,prd,reprint,onecolumn,floatfix,superscriptaddress,
amsmath,amssymb,longbibliography, nofootinbib
]{revtex4-2}

\usepackage{graphicx}
\usepackage{lmodern}
\DeclareUnicodeCharacter{03B1}{\ensuremath{\alpha}}
\usepackage{booktabs}
\usepackage{xcolor}

\usepackage[
colorlinks=true,
citecolor=blue,
linkcolor=blue,
urlcolor=blue
]{hyperref}

\usepackage{orcidlink}

\DeclareMathOperator{\sech}{sech}

\newcommand{\mpl}{M_{\rm Pl}}
\newcommand{\dd}{\mathrm{d}}
\newcommand{\LO}{\mathrm{LO}}
\newcommand{\NLO}{\mathrm{NLO}}
\newcommand{\eref}{\mathrm{ref}}

\begin{document}
	\title{Geometric Reconstruction and Comparison of Single-Field Inflationary Potentials}
	\author{Debottam Nandi\,\orcidlink{0000-0002-7719-9623}}
	\affiliation{Department of Physics, School of Advanced Sciences,
		Vellore Institute of Technology (VIT) Chennai, Chennai 600127, India}

	\begin{abstract}
		Two canonical single-field inflationary models can predict the same
		scalar tilt $n_s$ and tensor-to-scalar ratio $r$ at the pivot scale
		yet give different numbers of e-folds before inflation ends. We show
		how to compare their potentials by writing $U=\sqrt{V/V_0}$, where
		$V_0$ sets the scale of the potential, and defining $G=(\ln U')''$
		as the curvature of the logarithm of the positive slope $U'$.
		Primes denote derivatives with respect to the inflaton field in
		reduced Planck units. We match each model to a Starobinsky-type
		reference with $G=0$ and the same leading-order $n_s$ and $r$.
		If $G$ stays positive from the pivot up to whichever end of
		inflation is reached first as the field decreases, the model gives
		fewer e-folds than the reference and the inflaton moves a shorter
		distance. At the illustrative pivot $n_s=0.974$ and $r=0.003$,
		the reference gives about 74 e-folds, while
		the plateau benchmarks give roughly 54--56 e-folds under
		instantaneous thermalization. Positive curvature offers a way to
		reduce the e-fold count while keeping the same pivot predictions.
		Prescribing the curvature also lets us construct familiar potential
		shapes and compare how they evolve until inflation ends. Of the 24 benchmarks studied under instantaneous thermalization,
		three fall within the quoted ACT range for the scalar tilt and
		below the separate tensor bound; all three are plateau potentials
		with polynomial approach to the plateau.
	\end{abstract}
	\maketitle
	
	\section{Introduction}
	\label{sec:introduction}
	
	Cosmic inflation provides a dynamical explanation for the large-scale
	homogeneity and near spatial flatness of the Universe, as well as a
	mechanism for generating the primordial fluctuations
	\cite{Starobinsky:1980te,Guth:1980zm,Sato:1980yn,Linde:1981mu,Albrecht:1982wi}.
	The quantum origin of these fluctuations was established in the early
	studies of inflationary perturbations
	\cite{Starobinsky:1979ty,Mukhanov:1981xt,Hawking:1982cz,Guth:1982ec,Starobinsky:1982ee,Bardeen:1983qw,Sasaki:1986hm,Mukhanov:1990me}.
	A wide variety of inflationary models have since been proposed, ranging
	from simple scalar-field potentials to realizations motivated by particle
	physics, modified gravity and string theory
	\cite{Lyth:1998xn,Linde:2007fr,Bassett:2005xm,Baumann:2009ds,Mazumdar:2010sa,Martin:2013tda,Martin:2013nzq,Chowdhury:2019otk,Martin:2024qnn}.
	Among them, Starobinsky inflation, metric Higgs inflation and the
	exponential $\alpha$-attractors occupy a particularly important place:
	despite their different theoretical origins, their predictions approach
	a common form and depend only weakly on some of the underlying model
	parameters \cite{Starobinsky:1980te,Bezrukov:2007ep,Kallosh:2013hoa,Kallosh:2013yoa,Galante:2014ifa}.
	
	Recent measurements of the cosmic microwave background (CMB) by the
	Atacama Cosmology Telescope (ACT) have renewed interest in the viability
	of these models. The Planck 2018 analysis gives a scalar spectral index
	$n_s=0.9649\pm0.0042$, whereas the ACT DR6 analysis combined with Planck,
	CMB lensing and DESI DR1 baryon acoustic oscillation (BAO) measurements
	gives $n_s=0.974\pm0.003$ \cite{Planck:2018jri,AtacamaCosmologyTelescope:2025blo}.
	For exponential plateau models, the leading large-$N$ prediction is
	$n_s\simeq1-2/N_*$, where $N_*$ is the number of inflationary e-folds
	remaining after the observed pivot scale exits the Hubble radius.
	The higher central value of $n_s$ would therefore suggest $N_*\simeq77$,
	rather than the commonly considered range of $50$--$60$ e-folds.
	Such an increase cannot be prescribed independently of the inflationary
	energy scale and the expansion history after inflation
	\cite{Liddle:2003as,Dai:2014jja,Cook:2015vqa,Martin:2014nya}.
	At the same time, the absence of a detected primordial tensor signal
	continues to constrain the tensor-to-scalar ratio $r$
	\cite{BICEP:2021xfz,Tristram:2021tvh,AtacamaCosmologyTelescope:2025nti,Balkenhol:2025wms}.
	The degree of tension is sensitive to the data combination, particularly
	to the inclusion of BAO measurements, and to the assumed primordial
	spectrum \cite{DESI:2025zgx,Camphuis:2025SPT,McDonough:2025lzo,Ellis:2025zrf,Bezerra-Sobrinho:2025gfg}.
	Thus, the recent measurements motivate a reassessment of conventional
	plateau models, rather than establishing their exclusion independently
	of these assumptions.
	
	Numerous approaches to this problem have already been investigated.
	One possibility is to change how the inflationary potential approaches
	its plateau. Polynomial plateaus, including those arising in brane
	inflation and polynomial attractors, can yield higher values of $n_s$
	without requiring a corresponding increase in $N_*$
	\cite{Kallosh:2018zsi,Kallosh:2022feu,Kallosh:2025ijd,Yi:2025dms}.
	Recent extensions include singular attractors, generalized
	$\xi$-attractors and families interpolating between exponential and
	polynomial plateaus
	\cite{Kallosh:2025sji,Kallosh:2026qrc,Kallosh:2026tke}.
	Other investigations consider fractional attractors, supergravity
	realizations and deformations of existing plateau potentials
	\cite{Dioguardi:2025vci,Pallis:2025gii,Haque:2025uga,Pal:2025ewf,Shobcha:2026mpc,Haque:2025uis}.
	Another possibility is to retain the original model as a starting point
	and modify its predictions through radiative corrections
	\cite{Gialamas:2025kef,Wolf:2025ecy,Ellis:2025bzi,Han:2025cwk,Ahmed:2025rrg},
	higher-curvature terms
	\cite{Addazi:2025qra,Modak:2025bjv,Bianchi:2025tyl,Gialamas:2025ofz},
	or changes in the nonminimal coupling to gravity
	\cite{Gao:2025onc,Dioguardi:2025mpp,McDonald:2025tfp,Yuennan:2025mlg}.
	More general departures from the conventional picture have also been
	explored, including Gauss--Bonnet couplings
	\cite{Yogesh:2025wak,Odintsov:2025wai,Herrera:2026mhr},
	noncanonical scalar-field dynamics
	\cite{Mohammadi:2026iod,Solbi:2026muk},
	additional degrees of freedom
	\cite{Aoki:2025ywt,Byrnes:2025kit}, dissipative inflation
	\cite{Berera:2025vsu}, and departures from the Bunch--Davies initial
	state \cite{Maity:2025czp,Ashoorioon:2026cfu}.
	These possibilities illustrate the variety of physical mechanisms
	through which similar scalar and tensor spectra can be obtained.
	
	A complementary approach is to modify the post-inflationary history, where
	the duration of reheating and its effective equation of state can change the predicted values of $n_s$ and $r$ without modifying
	the potential over the observable inflationary region.
	The importance of this connection has long been recognized
	\cite{Turner:1983he,Liddle:2003as,Martin:2010kz,Dai:2014jja,Martin:2014nya,Cook:2015vqa,Drewes:2015coa, Kaur:2023wos, Nandi:2024dil, Nandi:2019xve}.
	In light of ACT, the reheating dependence of Starobinsky, Higgs and
	attractor models has been reconsidered in a number of studies
	\cite{Zharov:2025zjg,Drees:2025ngb,Liu:2025qca,Haque:2025uri,Haque:2025uis,German:2025mzg,Chakraborty:2025oyj}.
	Reheating and the spectrum of relic gravitational waves have also
	been used to distinguish models with degenerate CMB predictions
	\cite{Mishra:2021wkm}.
	Recent analyses account for the form of the potential near its
	minimum, gravitational-wave constraints on a stiff post-inflationary
	phase, and the self-consistent matching of the pivot scale
	\cite{Ellis:2025zrf,Iacconi:2025odq,DelGrosso:2026bkp,Carrion:2026srx}.
	
	While these developments extend the range of viable inflationary
	scenarios, they also raise a question about their predictive power.
	Introducing additional parameters, interactions or freedom in the
	post-inflationary history can make it increasingly difficult to
	identify the underlying inflationary dynamics from measurements of
	$n_s$ and $r$. Wolf \cite{Wolf:2025ecy} has shown that even small
	radiative corrections can substantially shift the predictions of
	inflationary attractors. Del Grosso \textit{et al.}
	\cite{DelGrosso:2026bkp} have further demonstrated that certain
	higher-curvature extensions of Starobinsky inflation increase its
	sensitivity to ultraviolet physics, potentially requiring fine-tuning,
	and that a stiff reheating phase is difficult to reconcile with
	oscillations about the minimum of the unmodified potential.
	This does not imply that all extensions are fine-tuned or that every
	additional ingredient is unjustified. Some arise from independently
	motivated physical theories. The more general concern is that agreement
	with the measured spectra, by itself, may cease to provide a strong
	criterion for selecting among increasingly flexible models.
	It is therefore desirable to identify restrictions that apply to entire
	classes of inflationary potentials before introducing further model
	parameters.
	
	The reconstruction of inflation from primordial spectra has a long
	history \cite{Hodges:1990bf,Salopek:1990jq,Copeland:1993jj,Lidsey:1995np}.
	The Hamilton--Jacobi formulation and inflationary flow equations provide
	ways to describe the background and reconstruct its evolution
	\cite{Liddle:1994dx,Hoffman:2000ue,Kinney:2002qn,Easther:2002rw}.
	Other approaches prescribe the spectral tilt or the evolution of
	slow-roll parameters \cite{Chiba:2015zpa,Lin:2015fqa,Motohashi:2014ppa,Barrow:2016wiy}.
	A particularly useful development is the classification of inflationary
	models according to their large-$N$ behavior, using the equation of
	state, slow-roll hierarchy, inflationary beta function or the pole
	structure of the kinetic term
	\cite{Mukhanov:2013tua,Roest:2013fha,Garcia-Bellido:2014gna,Binetruy:2014zya,Galante:2014ifa,Broy:2015qna,Linder:2021dia}.
	These classifications explain why distinct potentials can share the
	same leading predictions. At a specified pivot scale, corrections to the leading large-$N$
	relations can be important. The predicted tilt, for example, can
	depend on logarithmic corrections and on where inflation ends.
	Similarly, the Lyth relation connects the change in the inflaton
	field to the tensor amplitude along its trajectory
	\cite{Lyth:1996im,Efstathiou:2005tq,Easther:2006qu,Garcia-Bellido:2014eva,Garcia-Bellido:2014wfa,Antusch:2014cpa,Banerjee:2015qen,Yang:2026rzn}.
	Its evaluation requires information about the tensor amplitude
	after the pivot scale leaves the Hubble radius, including near
	the end of inflation
	\cite{Auclair:2024udj,Kaur:2023wos,Nandi:2024dil}. This leaves a question about models that give the same scalar tilt
	$n_s$ and tensor-to-scalar ratio $r$ when the pivot scale leaves
	the Hubble radius. What property of their potentials tells us
	which model gives more e-folds before inflation ends, and in
	which model the inflaton moves farther?
	
	We address this question for canonical single-field inflation in
	Einstein gravity. We write the potential as $V=V_0U^2$, where
	$V_0>0$ and $U>0$ during inflation. The reason for using $U$ is
	simple: in slow roll, its fractional slope $U'/U$ determines how
	far the field moves per e-fold. Here a prime denotes a derivative
	with respect to the field in reduced Planck units. At leading
	order, $n_s$ and $r$ fix $U'/U$ and $-U''/U'$ at the pivot.
	The scalar running then fixes $G=(\ln|U'|)''$ there. For the
	exponential-square family, which includes the Starobinsky
	potential, $G=0$ and one recovers the known relation between the
	tilt, tensor-to-scalar ratio and running
	\cite{Garcia:2023tkk}. This connects our construction with earlier
	work on inflationary consistency relations and the running
	\cite{Chiba:2014gfa,Chiba:2014sva,Motohashi:2014tra,Martin:2024nlo}.
	
	Our main result is that $G$ gives a way to compare two models
	beyond the pivot. For models with the same leading-order $n_s$
	and $r$, we prove that a weighted integral of the difference
	between their values of $G$ determines the ordering of both
	the number of e-folds and the distance the field moves, provided
	the integral keeps one sign over the field values the models
	share. The curvature difference itself may change sign, and the
	two models may end inflation at different field values. We first
	prove this result using the potential slow-roll equations. We
	then show that the same comparison applies to exact solutions
	when the field moves in one direction, using the Hubble parameter
	in place of $U$.
	
	The same construction also works in reverse: prescribing $G$ and
	the pivot values reconstructs the shape of the potential. A
	constant value of the normalized curvature, $c=G/\kappa^2$ with
	$\kappa=-U''/U'\ne0$, gives three forms for $U$: exponential,
	power-law and logarithmic. A constant slope gives the fourth,
	linear form. These families include familiar plateau, hilltop
	and monomial potentials. They also provide a second comparison
	result: if $\kappa>0$ from the pivot to the end of inflation,
	exactly one constant-$c$ reference with the same pivot slopes
	gives the same number of e-folds as the model.
	
	We apply these results to 24 benchmarks, comparing the potential
	slow-roll and exact Hubble calculations and evaluating the
	next-to-leading-order spectral corrections at the same pivot
	field value
	\cite{Stewart:1993bc,Schwarz:2001vv,Gong:2001he,Auclair:2022yxs}.
	With the pivot fixed by instantaneous thermalization, three
	benchmark choices lie within the quoted ACT-based interval for
	$n_s$ and below the separate upper bound on $r$: the inverse-power
	plateaus with $p=1,2$ and the polynomial plateau with
	$(p,\mu)=(2,1)$. A companion paper currently in preparation \cite{Nandi:PaperII} examines how the expansion
	during reheating changes the field value at which the pivot
	scale leaves the Hubble radius.
	
	The paper is organized as follows. Sec.~\ref{sec:geometry} introduces
	the geometrical formulation and relates it to the primordial observables.
	Sec.~\ref{sec:universality} reconstructs the model families and
	establishes their connection with inflationary universality classes.
	Sec.~\ref{sec:comparison} derives bounds on the number of
	e-folds and on how much the inflaton field changes between
	horizon exit and the end of inflation. Sec.~\ref{sec:models} investigates representative
	inflationary models and assesses higher-order spectral corrections.
	Sec.~\ref{sec:observations} examines the observational implications.
	Sec.~\ref{sec:conclusions} summarizes the results.
	
	\section{Inflationary geometry and primordial observables}
	\label{sec:geometry}
	
	We consider a canonical scalar field $\phi$ minimally coupled to
	Einstein gravity, with action (in natural units, $\hbar=c_{\rm light}=1$)
	\begin{equation}
		S=\int \dd^4 y\,\sqrt{-g}\left[
		\frac{\mpl^2}{2}R-\frac12 g^{\mu\nu}\partial_\mu\phi\,
		\partial_\nu\phi-V(\phi)\right],
		\label{eq:canonical_action}
	\end{equation}
	where $g$ is the determinant of the
	metric with signature $(-,+,+,+)$, $R$ is the Ricci scalar, and
	$\mpl$ is the reduced Planck mass. For a spatially flat
	Friedmann--Lema\^{i}tre--Robertson--Walker (FLRW) background,
	\begin{equation}
		\begin{aligned}
			&3\mpl^2H^2=\frac12\dot\phi^2+V,\\
			&\dot H=-\frac{\dot\phi^2}{2\mpl^2},\\
			&\ddot\phi+3H\dot\phi+V_{,\phi}=0,
		\end{aligned}
		\label{eq:friedmann}
	\end{equation}
	where $H=\dot a/a$ is the Hubble parameter, $a$ is the scale factor,
	dots denote derivatives with respect to cosmic time, and
	$V_{,\phi}=\dd V/\dd\phi$. During slow roll,
	$3\mpl^2H^2\simeq V$ and $3H\dot\phi\simeq-V_{,\phi}$.
	We introduce the dimensionless field $x=\phi/\mpl$ and the remaining
	number of inflationary e-folds $N=\ln(a_e/a)$,\footnote{We count
		e-folds backwards from the end of inflation, so that $N=0$ at the end
		and $\dot N=-H$. This convention facilitates comparison with the
		large-$N$ universality classes.}
	where $a_e$ is the scale factor at the end of inflation. Primes denote
	derivatives with respect to $x$. The potential slow-roll parameters are
	\begin{equation}
		\epsilon_V\equiv\frac12\left(\frac{V'}{V}\right)^2,\quad
		\eta_V\equiv\frac{V''}{V},\quad
		\xi_V^2\equiv\frac{V'V'''}{V^2}.
		\label{eq:potential_hierarchy}
	\end{equation}
	At horizon exit, we assume $\epsilon_V,\eta_V=O(\sigma)$ and
	$\xi_V^2=O(\sigma^2)$, where $\sigma\ll1$ measures the smallness of
	the slow-roll parameters. The notation $\xi_V^2$ does not imply
	positivity.
	
	The scalar spectral index $n_s$, tensor-to-scalar ratio $r$ and scalar
	running $\alpha_s$ are defined by
	$n_s-1=\dd\ln\mathcal P_{\mathcal R}/\dd\ln k$,
	$r=\mathcal P_t/\mathcal P_{\mathcal R}$ and
	$\alpha_s=\dd n_s/\dd\ln k$, where $\mathcal P_{\mathcal R}$ and
	$\mathcal P_t$ are the dimensionless scalar and total tensor power
	spectra, and $k$ is the comoving wavenumber. For the standard
	Bunch--Davies vacuum and a slow-roll attractor, their leading-order
	(LO) expressions at horizon exit ($k=aH$) are
	\cite{Liddle:1994dx,Lidsey:1995np,Stewart:1993bc}
	\begin{equation}
		\begin{aligned}
			n_s&\simeq1-6\epsilon_V+2\eta_V,\\
			r&\simeq16\epsilon_V,\\
			\alpha_s&\simeq16\epsilon_V\eta_V-24\epsilon_V^2-2\xi_V^2.
		\end{aligned}
		\label{eq:lo_potential_spectra}
	\end{equation}
	Here LO means retaining first-order terms in $n_s-1$ and $r$ and
	second-order terms in $\alpha_s$. Unless otherwise stated, the spectral
	quantities in Secs.~\ref{sec:geometry}--\ref{sec:comparison} denote
	these LO expressions. Since $H\simeq\sqrt{V/(3\mpl^2)}$ during slow roll, it is useful to write
	\begin{equation}
		V(x)=V_0U^2(x),\qquad U(x)=\sqrt{V(x)/V_0},
		\label{eq:potentialfunction}
	\end{equation}
	Here $V_0>0$ sets the energy scale, and $U=\sqrt{V/V_0}$ is
	dimensionless. We consider a field interval on which $U$ is
	positive, has continuous derivatives up to and including third
	order, and has a nonzero first derivative. We choose the direction
	of the field coordinate so that $U'>0$. With this choice, $x$
	decreases as the field evolves towards the end of inflation.
	
	In the slow-roll approximation, $\dd x/\dd N\simeq V'/V=2U'/U$.
	Thus the fractional slope $U'/U$ determines how much the field
	changes per e-fold. To follow how this slope changes as inflation
	proceeds, we introduce
	\begin{equation}
		u\equiv\frac{U'}{U},\qquad
		\kappa\equiv-\frac{U''}{U'},\qquad
		G\equiv-\kappa'=(\ln U')''.
		\label{eq:def}
	\end{equation}
	The first two quantities satisfy $u'=-u(u+\kappa)$. Since $x$
	decreases during inflation, $u$ increases whenever $\kappa\geq0$.
	The third quantity, $G=-\kappa'$, describes how $\kappa$ changes
	as the field moves towards the end of inflation: $\kappa$
	increases for $G>0$ and decreases for $G<0$. Throughout this
	paper, $G$ is the curvature of $\ln U'$ as a function of $x$.
	All three quantities are independent of the overall normalization
	of the potential. In terms of these quantities, the potential
	slow-roll parameters are
	\begin{equation}
		\begin{aligned}
			\epsilon_V&=2u^2,\\
			\eta_V&=2u(u-\kappa),\\
			\xi_V^2&=4u^2(\kappa^2+G-3u\kappa).
		\end{aligned}
		\label{eq:geometric_potential_hierarchy}
	\end{equation}
	Substituting these exact identities into Eq.~\eqref{eq:lo_potential_spectra}
	gives the LO spectra
	\begin{equation}
		\begin{aligned}
			r&=32u^2,\\
			n_s&=1-8u^2-4u\kappa,\\
			\alpha_s&=-8u^2(4u^2+5u\kappa+\kappa^2+G).
		\end{aligned}
		\label{eq:loobs}
	\end{equation}
	At leading order, $r$ fixes $u$, and $n_s$ then fixes $\kappa$.
	For these same values of $n_s$ and $r$, Eq.~\eqref{eq:loobs}
	also gives the running that a model with $G=0$ would produce.
	To isolate the effect of $G$, we subtract the model's running
	from this reference value and define
	\begin{equation}
		D\equiv-\frac{\delta^2}{2}-\frac{r\delta}{16}
		+\frac{r^2}{64}-\alpha_s,\qquad \delta=1-n_s.
		\label{eq:D}
	\end{equation}
	For the exponential-square family, the first three terms in
	Eq.~\eqref{eq:D} give the running derived by Garcia et al.\ in
	Eq.~(4.10) of Ref.~\cite{Garcia:2023tkk}. For a general potential
	on the branch considered here, substitution of Eq.~\eqref{eq:loobs} gives
	\[
	D_{V,\mathrm{LO}}=8u^2G=\frac{r_{\mathrm{LO}}}{4}G,
	\]
	where the subscript $V$ denotes the potential formulation. At fixed LO
	$n_s$ and $r$, positive (negative) $G$ makes the running smaller
	(larger) than its value for $G=0$. This provides a common geometrical
	interpretation of consistency relations for particular potentials
	\cite{Chiba:2014gfa,Chiba:2014sva,Motohashi:2014tra}.
	Next-to-leading-order (NLO) corrections are examined in
	Sec.~\ref{sec:nlo}.
	
	Denoting quantities at the pivot $k_*=a_*H_*$ by an asterisk, we obtain
	for $r_*>0$
	\begin{equation}
		u_*=\sqrt{\frac{r_*}{32}},\quad
		\kappa_*=\frac{\delta_*-r_*/4}{4u_*},\quad
		G_*=\frac{4D_*}{r_*}.
		\label{eq:local_geometry_inversion}
	\end{equation}
	Here $D_*$ denotes $D_{V,\mathrm{LO},*}$. For $r_*>0$, the
	leading-order values of $n_s$, $r$ and $\alpha_s$ determine
	$u_*$, $\kappa_*$ and $G_*$ at the field value where the pivot
	scale leaves the Hubble radius. The inversion is singular at
	$r_*=0$.
	
	To follow the field from horizon exit to the end of inflation,
	we use the potential slow-roll equation $\dd x/\dd N=2u$.
	Combining this equation with the definitions in
	Eq.~\eqref{eq:def} gives
	\begin{equation}
		\frac{\dd u}{\dd N}=-2u^2(u+\kappa),\qquad
		\frac{\dd\kappa}{\dd N}=-2uG.
		\label{eq:flow}
	\end{equation}
	Let $N_V$ be the number of e-folds from horizon exit to the end
	of inflation, and let $\Delta\phi$ be the magnitude of the
	change in the inflaton field over this interval. With our choice
	of field direction, $x_*>x_e$, and the two quantities are
	\begin{equation}
		N_V=\frac12\int_{x_e}^{x_*}\frac{\dd x}{u(x)},\qquad
		\Delta\phi=\mpl(x_*-x_e).
		\label{eq:background_integrals}
	\end{equation}
	We assume that $\epsilon_V(x_*)<1$ at horizon exit. In the
	potential slow-roll approximation, inflation ends when
	$\epsilon_V$ first reaches unity. We denote the field value at
	the end of inflation by $x_e$ and assume that the field reaches
	it after a finite number of e-folds. Since $\epsilon_V=2u^2$,
	the end condition is $u(x_e)=1/\sqrt{2}$.
	Eqs.~\eqref{eq:flow} and \eqref{eq:background_integrals}
	follow directly from the potential slow-roll equation. Slow roll
	can become inaccurate near the end of inflation
	\cite{Kaur:2023wos,Nandi:2024dil}. Sec.~\ref{sec:comparison}
	therefore also treats the exact background evolution using the
	Hamilton--Jacobi equations~\cite{Salopek:1990jq,Liddle:1994dx}.
	In that description, inflation ends when
	$\epsilon_H\equiv-\dot H/H^2$ first reaches unity.
	
	Eq.~\eqref{eq:background_integrals} shows why the values at
	horizon exit alone are insufficient to determine $N_V$ and
	$\Delta\phi$: we also need to know how $u(x)$ changes and where
	inflation ends. In the next section, we specify $G(x)$ and use
	the values of $u$ and $\kappa$ at horizon exit to reconstruct
	the shape of the potential.
	
	\section{Potential reconstruction and universality classes}
	\label{sec:universality}
	
	At leading order in slow roll, the primordial spectra determine
	$u_*$, $\kappa_*$ and $G_*$ when the pivot scale leaves the Hubble
	radius. To reconstruct the potential over a range of field values,
	we must also specify how $G$ varies with $x$. We first show how to
	carry out this reconstruction and then identify four simple forms
	of $U$ that include several familiar inflationary potentials.
	This complements reconstruction from
	the spectral tilt or an assumed slow-roll evolution~\cite{Lidsey:1995np,Chiba:2015zpa,Lin:2015fqa,Binetruy:2014zya,Yi:2025dms}.
	Throughout this section we use the potential slow-roll formulation
	of Sec.~\ref{sec:geometry} and LO spectra.
	
	\subsection{Reconstruction of inflationary potentials}
	\label{subsec:reconstruct_kappa}
	
	Given a continuous function $G(x)$, successive integrations of
	Eq.~\eqref{eq:def} give
	\begin{equation}
		\begin{aligned}
			\kappa(x)&=\kappa_*+\int_x^{x_*}G(s)\,\dd s,\\
			U'(x)&=U'_*\exp\left[-\int_{x_*}^{x}\kappa(s)\,\dd s\right],\\
			U(x)&=U_*+\int_{x_*}^{x}U'(s)\,\dd s.
		\end{aligned}
		\label{eq:general_reconstruction}
	\end{equation}
	Starting from $\kappa_*$, the first integral gives $\kappa(x)$.
	The second then gives $U'(x)$, and the third gives $U(x)$.
	Since $U'_* = u_* U_*$, specifying $G(x)$, $u_*$ and $\kappa_*$
	determines $U(x)/U_*$ wherever $U$ and $U'$ remain positive.
	The potential is therefore fixed on this interval up to the
	overall factor $V_0U_*^2$.
	
	For Starobinsky inflation, $U=1-e^{-\sqrt{2/3}x}$ ($x>0$),
	$\kappa$ is constant and $G=0$. To generalize this case while
	allowing a simple analytical reconstruction, we introduce the
	normalized curvature, defined wherever $\kappa\ne0$,
	\begin{equation}
		c\equiv\frac{G}{\kappa^2}=\left(\frac{1}{\kappa}\right)',
		\qquad c_*=\frac{2D_{V,\LO,*}}{(\delta_{\LO,*}-r_{\LO,*}/4)^2}.
		\label{eq:normalizedc}
	\end{equation}
	The pivot relation follows from Eq.~\eqref{eq:local_geometry_inversion}
	for $r_{\LO,*}>0$ and $\delta_{\LO,*}\ne r_{\LO,*}/4$.
	The latter condition is equivalent to $\kappa_*\ne0$ on
	the rolling branch.
	For constant $c=c_0\ne0$, integration gives
	$\kappa=[c_0(x-x_0)]^{-1}$ and hence
	$U'\propto |x-x_0|^{-1/c_0}$. For $c_0=0$, $\kappa$ is a nonzero
	constant. A further integration gives
	\begin{equation}
		U(x)=\begin{cases}
			A+B e^{-\kappa_0 x}, & c_0=0,\\
			A+B|x-x_0|^p, & c_0\ne0,1,\\
			A+B\ln|x-x_0|, & c_0=1,\\
			A+Bx, & \kappa\equiv0,
		\end{cases}
		\label{eq:reconstructed_potentials}
	\end{equation}
	where $p=1-1/c_0$, $A,B,x_0$ are integration constants, $B\ne0$,
	and $\kappa_0\ne0$ in the exponential case. The last solution is
	obtained separately since $c$ is undefined when $\kappa=0$.
	The power-law and logarithmic solutions apply on either side of
	$x_0$, excluding $x=x_0$.
	
	Eq.~\eqref{eq:reconstructed_potentials} shows why four
	forms suffice for this construction. Wherever $\kappa\ne0$,
	constant normalized curvature gives an exponential, a power law
	or a logarithm for $U$. If $\kappa$ vanishes throughout the
	interval, $U'$ is constant and $U=A+Bx$. These four forms
	exhaust the solutions under these assumptions. More general
	potentials follow from the same reconstruction by allowing
	$G$ to vary as a prescribed function of the field.
	
	These families include the $n=1$ E-model $\alpha$-attractors,
	with $A=1$, $B=-1$ and $\kappa_0=\sqrt{2/(3\alpha)}$ for
	$\alpha>0$ (Starobinsky inflation for $\alpha=1$)
	~\cite{Starobinsky:1980te,Kallosh:2013yoa},
	inverse-power plateaus~\cite{Kallosh:2022feu,Kallosh:2026qrc,Kallosh:2026tke,Yi:2025dms},
	hilltop and monomial potentials~\cite{Linde:1983gd,Boubekeur:2005zm},
	and logarithmic-square potentials.

	\begin{figure}[!htbp]
		\centering
		\includegraphics[width=0.85\textwidth]{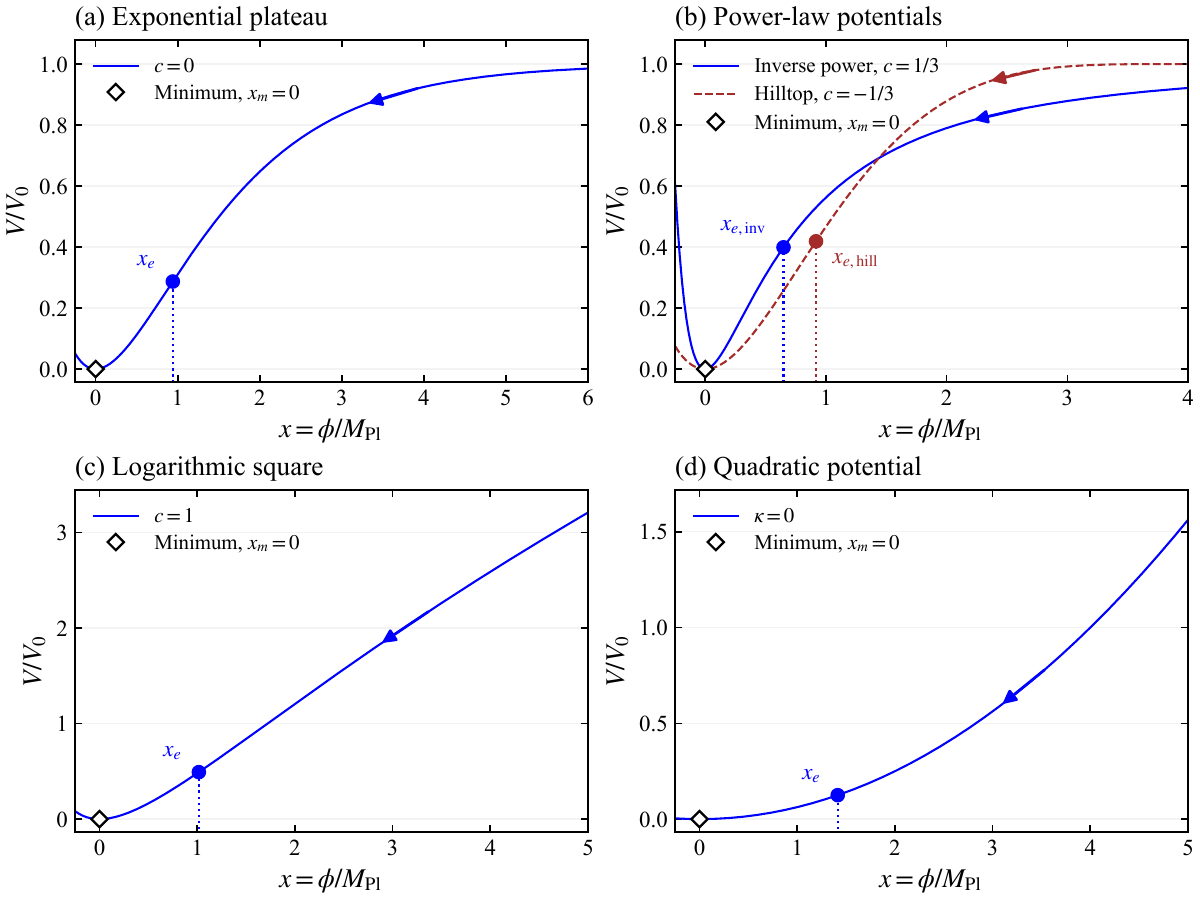}
		\caption{Representative potentials reconstructed from
			Eq.~\eqref{eq:reconstructed_potentials}, with a common minimum at
			$x=0$. (a) Exponential plateau, $U=1-e^{-\sqrt{2/3}x}$.
			(b) Inverse-power plateau, $U=1-(1+x)^{-2}$, and completed
			hilltop, $U=1-(1-x/4)^4$ ($0<x<4$), with $c=1/3$ and
			$-1/3$, respectively. (c) Logarithmic-square potential,
			$U=\ln(1+x)$. (d) Quadratic potential, $U=x/4$.
			Filled circles mark the end of inflation, where $\epsilon_V=1$
			on each initially inflating branch; open diamonds mark the minima.
			Dotted vertical lines indicate the endpoint field values.
			Arrows indicate the direction of roll. The short continuation
			to $x<0$ illustrates the potential near the minimum, not an
			extension of the inflationary branch.}
		\label{fig:potential_families}
	\end{figure}
	
	\subsection{Potential minima and the end of inflation}
	\label{subsec:potential_structures}
	
	Let $x_m$ be a point at which the reconstructed expression for
	$U$ vanishes and $U'(x_m)\ne0$. To examine the potential near
	$x_m$, we continue this expression smoothly through zero. It
	can then change sign, while $V=V_0U^2$ remains smooth and
	non-negative. Its derivatives are
	$V'=2V_0UU'$ and $V''=2V_0[(U')^2+UU'']$.
	At a regular point where $U'\ne0$, the condition $V'(x_m)=0$
	therefore reduces to $U(x_m)=0$, which gives
	\begin{equation}
		x_m=\begin{cases}
			\displaystyle\frac{1}{\kappa_0}\ln(-B/A), & \text{exponential},\\[5pt]
			x_0\pm(-A/B)^{1/p}, & \text{power law},\\[3pt]
			x_0\pm e^{-A/B}, & \text{logarithmic},\\[3pt]
			-A/B, & \text{linear}.
		\end{cases}
		\label{eq:potential_minima}
	\end{equation}
	The first two solutions require $AB<0$, whereas the logarithmic
	and linear solutions exist for any $A$ and $B\ne0$. The two signs
	refer to the branches on either side of $x_0$. At each of these
	stationary points, $V(x_m)=0$ and
	$V''(x_m)=2V_0[U'(x_m)]^2>0$. Since $V\ge0$, these are global
	minima. Expanding about any such minimum gives
	\begin{equation}
		V(x)=V_0[U'(x_m)]^2(x-x_m)^2
		+O((x-x_m)^3).
		\label{eq:quadratic_minimum}
	\end{equation}
	All four families therefore admit quadratic minima at regular
	zeros of $U$. For the power-law family with $p>0$, one may also
	extend $V$ continuously to $x=x_0$ using the same $A$ and $B$
	on both sides. For $A\ne0$, the leading change from
	$V(x_0)=V_0A^2$ is $2V_0AB|x-x_0|^p$, so $x_0$ is a local
	minimum for $AB>0$ and a local maximum for $AB<0$. The extension
	has a cusp for $0<p<1$. For $A=0$, the potential is proportional
	to $|x-x_0|^{2p}$ and has a zero-energy minimum at $x_0$.
	The order of this minimum is set by $2p$.
	
	\begin{figure}[!htbp]
		\centering
		\includegraphics[width=0.85\textwidth]{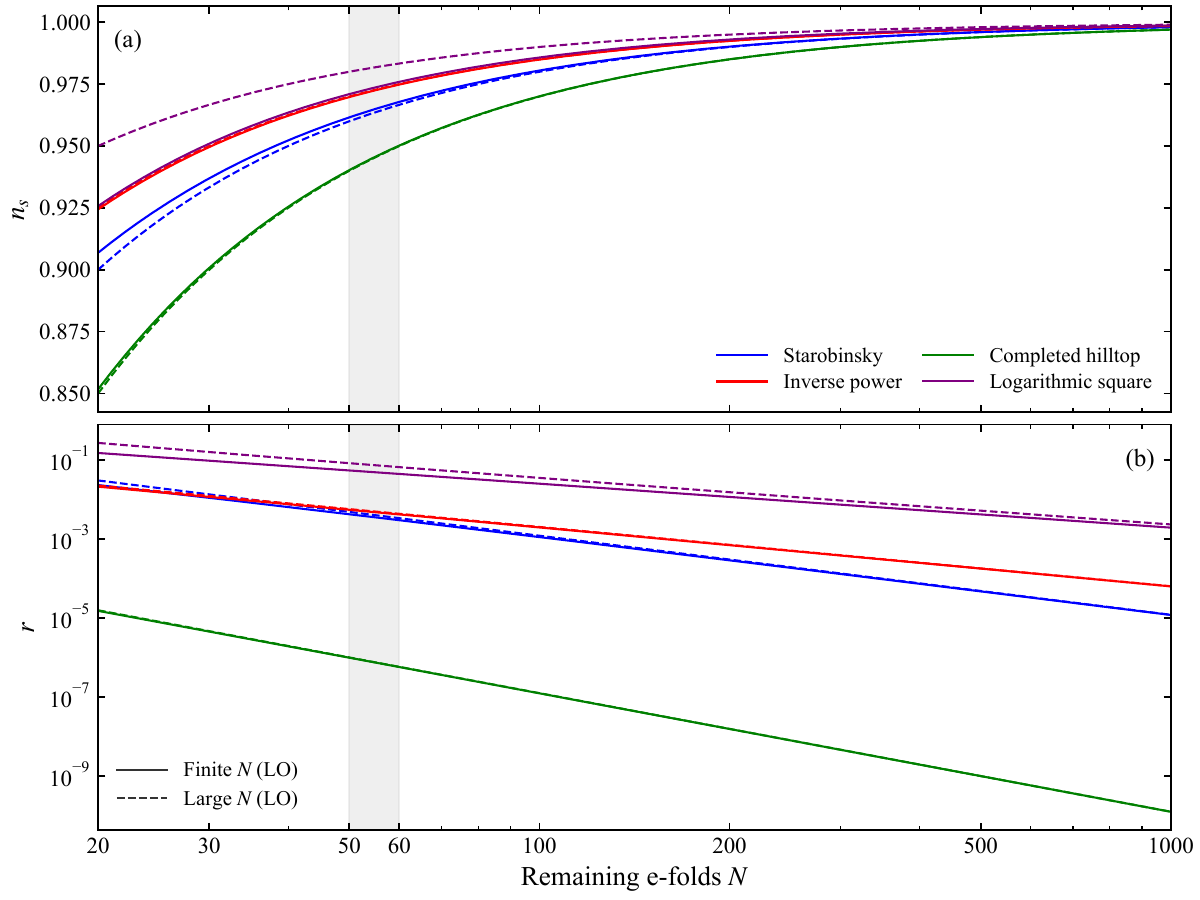}
		\caption{Scalar tilt (a) and tensor-to-scalar ratio (b) for the
			exponential plateau, inverse-power plateau, completed quartic
			hilltop, and logarithmic-square potential. For each solid curve, we use the potential slow-roll equations
			to find the field value $N$ e-folds before inflation ends at
			$\epsilon_V=1$, and evaluate $n_s$ and $r$ there. The dashed
			curves show the corresponding leading large-$N$ predictions. The shaded band
			marks $50\leq N\leq60$ for orientation. Both sets of curves use
			the leading-order spectra.}
		\label{fig:finite_N_universality}
	\end{figure}
	
	We next locate the end of inflation by imposing $\epsilon_V=1$.
	From Eq.~\eqref{eq:geometric_potential_hierarchy}, this requires
	$|U(x_e)|=\sqrt{2}|U'(x_e)|$. For the exponential, power-law,
	logarithmic and affine families, respectively, the conditions are
	\begin{equation}
		\begin{aligned}
			&x_e-x_m=\frac{\ln(1+\sqrt{2}\kappa_0)}{\kappa_0},&& \text{exponential,}\\
			&|x_e-x_0|\left|1-\left|\frac{x_m-x_0}{x_e-x_0}\right|^p\right|
			=\sqrt{2}|p|, && \text{power law,}\\
			|&x_e-x_0|\left|\ln\left|\frac{x_e-x_0}{x_m-x_0}\right|\right|
			=\sqrt{2}, && \text{logarithmic,}\\
			&x_e-x_m=\sqrt{2},&& \text{linear.}
		\end{aligned}
		\label{eq:potential_endpoints}
	\end{equation}
	for the regular minima in Eq.~\eqref{eq:potential_minima}
	and the field orientation of Sec.~\ref{sec:geometry}. If the end condition has more than one solution, $x_e$ is the
	first solution reached as the field moves from $x_*$ towards
	the minimum. The exponential solution
	requires $1+\sqrt{2}\kappa_0>0$, as is necessary for an initially
	inflating branch rolling towards its minimum.
	
	Fig.~\ref{fig:potential_families} shows representative potentials
	with the field origin set at $x_m=0$. The filled circles show where inflation ends according to
	$\epsilon_V=1$. Sec.~\ref{sec:comparison} also treats the
	exact background, for which inflation ends when $\epsilon_H=1$.

	\subsection{Connection with inflationary universality classes}
	\label{subsec:asymptotic_universality}
	
	Different potentials can share the same leading predictions at
	large $N$~\cite{Mukhanov:2013tua,Roest:2013fha,Garcia-Bellido:2014gna,Binetruy:2014zya,Galante:2014ifa,Broy:2015qna}.
	To understand this behavior in terms of the curvature, we use
	Eqs.~\eqref{eq:loobs} and \eqref{eq:flow} to obtain
	\begin{equation}
		\begin{aligned}
			\frac{\dd\ln r}{\dd N}&=-\delta+\frac{r}{8},\\
			\frac{\dd\delta}{\dd N}&=-\frac{1+c}{2}\delta^2
			+\frac{4c-1}{16}r\delta+\frac{1-2c}{64}r^2.
		\end{aligned}
		\label{eq:reducedstart}
	\end{equation}
	Here $\delta=1-n_s$. Eq.~\eqref{eq:reducedstart} follows
	from the potential slow-roll equations wherever $\kappa\ne0$,
	and $c$ may vary with the field. Since $N$ counts the e-folds
	remaining until the end of inflation, a mode that leaves the
	Hubble radius at $k=aH$ satisfies
	$\dd\ln k/\dd N=-(1-\epsilon_H)$, where
	$\epsilon_H=-\dot H/H^2$. Thus, to leading order,
	$\alpha_s=\dd\delta/\dd N$.
	
	Consider a red spectrum, $\delta>0$, and suppose that
	$r/\delta\to0$ and $c\to c_0>-1$ as $N\to\infty$.
	The terms proportional to $r\delta$ and $r^2$ in the second
	equation are then small compared with the $\delta^2$ term.
	It follows that $\dd(1/\delta)/\dd N\to(1+c_0)/2$.
	Thus $1/\delta$ grows linearly with $N$ at leading order,
	giving
	\begin{equation}
		\delta\sim\frac{\gamma}{N},\qquad
		\alpha_s\sim-\frac{\gamma}{N^2},\qquad
		\gamma=\frac{2}{1+c_0}.
		\label{eq:gamma}
	\end{equation}
	The first relation in Eq.~\eqref{eq:reducedstart} gives
	$r=N^{-\gamma+o(1)}$. For $-1<c_0<1$, one has $\gamma>1$,
	so $r/\delta=O(N^{-\nu})$ for any $0<\nu<\gamma-1$.
	If also $c-c_0=O(N^{-\beta})$ with $\beta>0$,
	Eq.~\eqref{eq:reducedstart} gives
	$\dd(1/\delta)/\dd N=1/\gamma+O(N^{-\mu})$ for any
	$0<\mu<\min(1,\beta,\nu)$. Integration then gives
	$\delta=\gamma/N+O(N^{-1-\mu})$. Since
	$r=O(N^{-1-\nu})$, the derivative
	$\dd\ln(rN^\gamma)/\dd N=-\delta+\gamma/N+r/8$
	is integrable at large $N$. It follows that
	$r\sim C_r/N^\gamma$ for some finite $C_r>0$.
	
	The exponential plateau ($c_0=0$) gives $\gamma=2$, whereas
	an inverse-power plateau $U=1-b|x-x_0|^{-q}$ with $b,q>0$
	has $c_0=1/(q+1)$ and $\gamma=2(q+1)/(q+2)<2$.
	A completed hilltop of the form $U=1-b|x-x_0|^p$ with $b>0$ and $p>2$
	has $c_0=-1/(p-1)$ and $\gamma=2(p-1)/(p-2)>2$.
	Thus, for these classes, positive limiting normalized curvature gives a
	smaller leading value of $1-n_s$ than the exponential plateau at
	the same large $N$~\cite{Roest:2013fha,Kallosh:2022feu,Yi:2025dms}.
	
	The assumptions $\delta>0$ and $r/\delta\to0$ require
	$-1\le c_0\le1$. If $c_0<-1$, then $\dd(1/\delta)/\dd N$
	tends to a negative constant, so $1/\delta$ cannot stay
	positive for arbitrarily large $N$. If $c_0>1$, then
	$\gamma<1$ and $r/\delta=N^{1-\gamma+o(1)}$, in contradiction
	with $r/\delta\to0$.
	
	The logarithmic-square potential illustrates the case $c_0=1$.
	Choose the field direction so that $z=x-x_0>1$. Then
	$U=\ln z$, $V=V_0(\ln z)^2$ and $u=1/(z\ln z)$.
	Inflation ends at $z=z_e$, where $\epsilon_V=2u^2=1$, so
	$z_e\ln z_e=\sqrt{2}$. The number of e-folds remaining when
	the field is at $z$ follows by integrating
	$\tfrac12 z\ln z$ from $z_e$ to $z$:
	\begin{equation}
		N=\frac{z^2(2\ln z-1)-z_e^2(2\ln z_e-1)}{8}.
		\label{eq:logarithmic_square_duration}
	\end{equation}
	For this potential, $\kappa=1/z$, so Eq.~\eqref{eq:loobs} gives
	\[
	1-n_s=\frac{8}{z^2(\ln z)^2}+\frac{4}{z^2\ln z}.
	\]
	At large $z$, Eq.~\eqref{eq:logarithmic_square_duration} gives
	$N\sim z^2\ln z/4$. Hence $1-n_s\sim1/N$ and
	$r\sim16/(N\ln N)$~\cite{Linder:2021dia}.
	To see how accurate this limit is, take $N=60$ as an example.
	Eq.~\eqref{eq:logarithmic_square_duration} gives
	$z\simeq11.21$, at which the two contributions to $1-n_s$
	are approximately $0.0109$ and $0.0132$. Both are important.
	Together they give $n_s\simeq0.9759$, while the leading
	large-$N$ estimate gives $1-1/60\simeq0.9833$.
	
	For an example at $c_0=-1$, the quadratic hilltop
	$U=1-b|x-x_0|^2$, with $0<8b\ll1$, gives
	$\delta\to8b$ and $r\propto e^{-8bN}$. These two examples
	illustrate different behaviors at the boundaries of the
	allowed interval. For a monomial $V\propto|x-x_0|^m$ with
	$m>0$, the ratio $r/\delta=8m/(m+2)$ remains finite and
	positive, placing it outside the $r/\delta\to0$ regime.
	
	Fig.~\ref{fig:finite_N_universality} shows how accurately the
	large-$N$ formulas predict $n_s$ and $r$ for each potential.
	For the logarithmic-square example, the corrections decrease
	only logarithmically and remain important even at $N=60$.
	In the next section, we compare models with the same leading-order
	$n_s$ and $r$ at horizon exit and derive bounds on the number
	of e-folds and on how much the field changes before inflation ends.

	\section{Geometrical bounds on inflationary evolution}
	\label{sec:comparison}
	
	Two potentials can give the same scalar spectral index $n_s$ and
	tensor-to-scalar ratio $r$ at the pivot, yet predict different
	numbers of e-folds before inflation ends. The inflaton field can
	also change by different amounts in the two models. In potential
	slow-roll, both quantities are determined by the fractional slope
	$u=U'/U$, where $V=V_0U^2$ and a prime denotes differentiation
	with respect to $x=\phi/M_{\rm Pl}$. We first show how the
	curvature $G=(\ln U')''$ allows us to compare these slopes between
	the pivot and the end of inflation.
	
	\subsection{Comparing two potentials}
	\label{subsec:general_comparison}
	
	Let $U(x)$ describe the model and $U_{\rm ref}(x)$ its reference.
	We choose the same pivot field value $x_*$ and impose
	\begin{equation}
		U_* = U_{{\rm ref},*}, \qquad
		u_* = u_{{\rm ref},*}, \qquad
		\kappa_* = \kappa_{{\rm ref},*},
		\label{eq:pivot_matching}
	\end{equation}
	where $\kappa=-(\ln U')'$. The first condition fixes the relative
	normalization. The other two give the same $n_s$ and $r$ at
	leading slow-roll order, as follows from Eq.~(\ref{eq:loobs}).
	
	Assume that both functions have continuous derivatives up to and
	including third order, and that each function and its first
	derivative are positive from the pivot to its own end of inflation.
	The field moves towards smaller $x$. At the pivot,
	$0<u_*<1/\sqrt{2}$. In the potential slow-roll description,
	inflation ends when $\epsilon_V=2u^2$ first reaches unity. We
	assume that both models reach this condition and denote their
	respective end values by $x_e$ and $x_{e,{\rm ref}}$. The field
	values shared by the two models therefore form the interval
	\[
	J=\bigl[\max(x_e,x_{e,{\rm ref}}),\,x_*\bigr].
	\]
	
	To compare the slopes, write
	$F(x)=\ln[U'(x)/U'_{\rm ref}(x)]$.
	Since $U'=uU$, the first two conditions in
	Eq.~\eqref{eq:pivot_matching} give $F(x_*)=0$.
	The third gives $F'(x_*)=0$. Integrating
	$F''=G-G_{\rm ref}$ twice then gives
	\begin{equation}
		\ln\!\frac{U'(x)}{U'_{\rm ref}(x)}
		=
		\int_x^{x_*}(s-x)
		\bigl[G(s)-G_{\rm ref}(s)\bigr]\,ds
		\equiv I(x).
		\label{eq:weighted}
	\end{equation}
	
	Suppose $I(x)\geq0$ throughout $J$. Eq.~\eqref{eq:weighted}
	gives $U'\geq U'_{\rm ref}$. Integrating towards smaller $x$ from
	the common value $U_*$ gives $U\leq U_{\rm ref}$. Together these
	inequalities give $u\geq u_{\rm ref}$.
	
	The ordering of the slopes also tells us which model reaches the
	end of inflation first as $x$ decreases. If $x_e<x_{e,{\rm ref}}$,
	the model would still be inflating at $x_{e,{\rm ref}}$, where it
	would have $u<1/\sqrt{2}$. At that same field value, however,
	$u\geq u_{\rm ref}=1/\sqrt{2}$. Hence $x_e\geq x_{e,{\rm ref}}$.
	The magnitude of the field change,
	$\Delta\phi=M_{\rm Pl}(x_*-x_e)$, is therefore at most as large
	as in the reference. For the number of e-folds, the slope and
	endpoint inequalities give, respectively,
	\[
	N_V
	=\int_{x_e}^{x_*}\frac{dx}{2u}
	\leq\int_{x_e}^{x_*}\frac{dx}{2u_{\rm ref}}
	\leq\int_{x_{e,{\rm ref}}}^{x_*}
	\frac{dx}{2u_{\rm ref}}
	=N_{V,{\rm ref}} .
	\]
	Thus
	\begin{equation}
		\begin{gathered}
			I(x)\geq0 \quad \text{for all }x\in J
			\\[2pt]
			\Longrightarrow\qquad
			N_V\leq N_{V,{\rm ref}},\qquad
			\Delta\phi\leq\Delta\phi_{\rm ref}.
		\end{gathered}
		\label{eq:general_ordering}
	\end{equation}
	If $I(x)\leq0$ throughout $J$, both inequalities reverse.
	Since the weight $s-x$ in Eq.~\eqref{eq:weighted} is nonnegative,
	$G\geq G_{\rm ref}$ throughout $J$ is sufficient for
	Eq.~\eqref{eq:general_ordering}. The integral also allows a
	comparison when $G-G_{\rm ref}$ changes sign, provided that
	$I(x)$ keeps the same sign throughout $J$.
	
	\begin{figure}[!htbp]
		\centering
		\includegraphics[width=.85\textwidth]
		{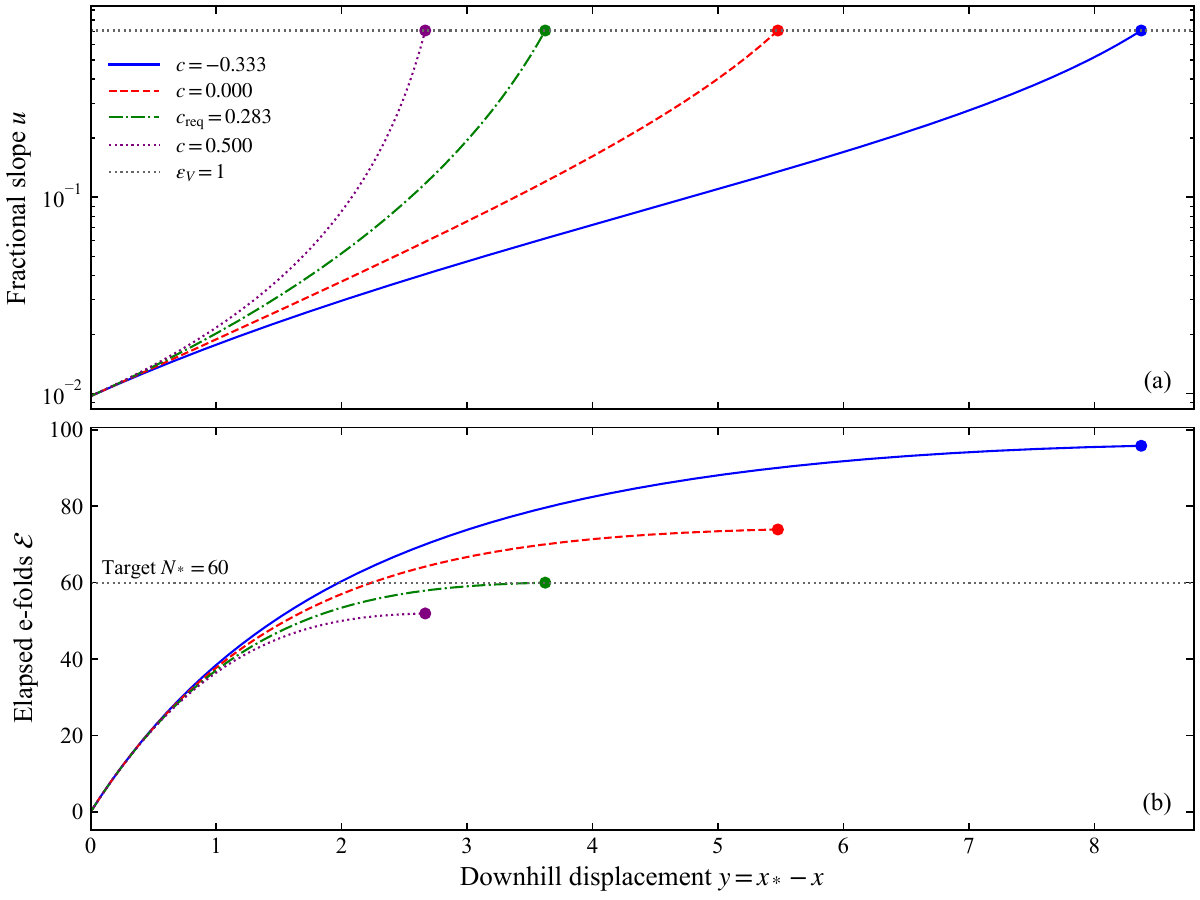}
		\caption{Potential slow-roll evolution for references with
			different constant values of $\bar c$ and the same leading-order
			pivot values $(n_{s,*},r_*)=(0.974,0.003)$. Panel (a) shows
			the fractional slope $u$ as the field moves a distance
			$y=x_*-x$ in the dimensionless coordinate $x$. Panel (b) shows
			the number of e-folds elapsed since the pivot. Each marker
			indicates the end of inflation for that reference,
			$\epsilon_V=1$. The horizontal line marks the illustrative
			choice of $60$ e-folds.}
		\label{fig:geometrical_comparison}
	\end{figure}
	
	\subsection{The zero-curvature reference}
	\label{subsec:log_linear_reference}
	
	For the model comparisons in Sec.~\ref{sec:models}, we choose a
	reference with $G_{\rm ref}=0$. Since $G_{\rm ref}=-\kappa'_{\rm ref}$,
	this choice keeps $\kappa_{\rm ref}$ equal to its pivot value.
	For $\kappa_*>0$, integration with the pivot conditions
	\eqref{eq:pivot_matching} gives
	\begin{equation}
		\frac{U_{\rm ref}(x)}{U_*}
		=
		1-\frac{u_*}{\kappa_*}
		\left[e^{\kappa_*(x_*-x)}-1\right].
		\label{eq:reference}
	\end{equation}
	The potential $V_{\rm ref}\propto U_{\rm ref}^2$ belongs to the
	exponential family that includes the Starobinsky potential.
	Each model selects its own member of this family through its
	pivot values $u_*$ and $\kappa_*$.
	
	Inflation ends in the reference when
	$U_{\rm ref}=\sqrt{2}\,U'_{\rm ref}$. Solving for the end value
	and integrating $1/(2u_{\rm ref})$ gives
	\begin{equation}
		\begin{aligned}
			\frac{\Delta\phi_{\rm ref}}{M_{\rm Pl}}
			&=
			\frac{1}{\kappa_*}
			\ln\!\left[
			\frac{\kappa_*+u_*}
			{u_*(1+\sqrt{2}\,\kappa_*)}
			\right],\\
			N_{V,{\rm ref}}
			&=
			\frac{1-\sqrt{2}\,u_*}{2u_*\kappa_*}
			-\frac{\Delta\phi_{\rm ref}}{2M_{\rm Pl}\kappa_*}.
		\end{aligned}
		\label{eq:nref}
	\end{equation}
	For this family the e-fold count agrees with Eqs.~(4.12)--(4.13)
	of Ref.~\cite{Garcia:2023tkk}.
	When $\kappa_*=0$, $U_{\rm ref}$ is linear in $x$. This case
	includes the quadratic potential and gives
	\begin{equation}
		\frac{\Delta\phi_{\rm ref}}{M_{\rm Pl}}
		=\frac{1}{u_*}-\sqrt{2},
		\qquad
		N_{V,{\rm ref}}=\frac{1}{4u_*^2}-\frac12 .
		\label{eq:affine_bounds}
	\end{equation}
	
	Sec.~\ref{sec:models} uses the plateau references with
	$\kappa_*>0$ and their linear limit at $\kappa_*=0$.
	For $\kappa_*=-a<0$, writing $y=x_*-x$ gives
	$U_{\rm ref}/U_*=1-(u_*/a)(1-e^{-ay})$. An initially inflating
	reference on this branch reaches the end of inflation if $u_*>a$:
	$U_{\rm ref}$ then has a zero at finite $y$, and
	$u_{\rm ref}$ reaches $1/\sqrt{2}$ before that zero.
	
	The choice $G_{\rm ref}=0$ gives a direct consequence of the
	comparison theorem. If $G\leq0$ throughout $J$, the model gives
	at least as many e-folds as its reference, and the inflaton field
	changes by at least as much. Thus either $N_V<N_{V,{\rm ref}}$
	or $\Delta\phi<\Delta\phi_{\rm ref}$ requires $G>0$ somewhere
	on $J$. A positive value at the pivot alone does not establish
	either inequality.

	\subsection{A reference with the same number of e-folds}
	\label{subsec:constant_c_comparison}
	
	We now ask whether a member of the constant-$c$ families of
	Sec.~\ref{sec:universality} can reproduce the number of e-folds of a model with
	varying $c(x)$. Assume $\kappa>0$ from the pivot to the end of
	inflation, so that $c(x)=G(x)/\kappa(x)^2$ is continuous there.
	For the reference, choose a constant value $c_{\rm ref}=\bar c$
	and keep the same pivot conditions. Integrating
	$(1/\kappa_{\bar c})'=\bar c$ gives
	\begin{equation}
		\kappa_{\bar c}(x)
		=\frac{\kappa_*}{1+\bar c\,\kappa_*(x-x_*)},
		\label{eq:kref}
	\end{equation}
	on the branch where the denominator is positive.
	
	Each such reference reaches the end condition
	$u_{\bar c}=1/\sqrt{2}$. To see why, follow the field towards
	smaller $x$. Since $\kappa_{\bar c}>0$, the derivative
	$U'_{\bar c}$ increases from its positive pivot value while
	$U_{\bar c}$ decreases. If the branch extends far enough,
	$U_{\bar c}$ must reach zero, and its fractional slope reaches
	$1/\sqrt{2}$ beforehand. If the denominator in
	Eq.~\eqref{eq:kref} reaches zero first, it does so for
	$\bar c>0$. In that case
	$U'_{\bar c}=U'_*
	[1+\bar c\,\kappa_*(x-x_*)]^{-1/\bar c}$ diverges, and the same
	end condition is again reached beforehand.
	
	To compare the model with this reference, suppose that
	$c(x)\leq\bar c$ over their shared field values. Integrating
	$(1/\kappa)'=c$ from the common pivot gives
	\begin{equation}
		\frac{1}{\kappa(x)}-\frac{1}{\kappa_{\bar c}(x)}
		=\int_x^{x_*}\bigl[\bar c-c(s)\bigr]\,ds
		\geq0 .
		\label{eq:normalized_ordering}
	\end{equation}
	Hence $\kappa\leq\kappa_{\bar c}$. Integrating
	$(\ln U')'=-\kappa$ towards smaller $x$ gives
	$U'\leq U'_{\bar c}$ and $U\geq U_{\bar c}$, so that
	$u\leq u_{\bar c}$. By the endpoint argument in
	Sec.~\ref{subsec:general_comparison}, the model gives at least
	as many e-folds as this reference. The inequalities reverse
	when $c(x)\geq\bar c$ throughout the shared interval.
	
	For two constant references, this comparison is strict away from
	the pivot: increasing $\bar c$ decreases the e-fold count
	$N_{V,\bar c}$. The count varies continuously with $\bar c$
	because the reference depends smoothly on $\bar c$ and crosses
	the end condition with
	$u'_{\bar c}=-u_{\bar c}(u_{\bar c}+\kappa_{\bar c})<0$.
	Let $c_{\min}$ and $c_{\max}$ be the smallest and largest values
	of $c(x)$ between the model's pivot and end of inflation. The
	corresponding references give
	$N_{V,c_{\max}}\leq N_V\leq N_{V,c_{\min}}$. There is therefore
	exactly one $c_{\rm req}\in[c_{\min},c_{\max}]$ such that
	\begin{equation}
		N_{V,c_{\rm req}}=N_V .
		\label{eq:extrema}
	\end{equation}
	This reference reproduces the model's number of e-folds.
	The change in the inflaton field can still differ.
	
	Fig.~\ref{fig:geometrical_comparison} illustrates how the choice
	of $\bar c$ affects the evolution at fixed leading-order pivot
	values $n_{s,*}=0.974$ and $r_*=0.003$. The zero-curvature
	reference gives $73.92$ e-folds. Choosing $60$ e-folds for this
	illustration selects $\bar c\simeq0.283$. In the model
	applications, the pivot is determined separately for each model.

	\begin{table}[!htbp]
		\centering
		\small
		\caption{Model families and parameter choices. The field is oriented
			as in Sec.~\ref{sec:geometry}. In the completed and ordinary
			hilltop rows, $x<0$ on the rolling branch. For the
			Coleman--Weinberg model, $z=-x/\mu\in(0,1)$. The Starobinsky
			shape also represents metric Higgs inflation in its limiting
			plateau approximation. The exponential is an analytic example
			with no intrinsic exit on the inflating power-law solution.}
		\label{tab:model_families}
		\begin{tabular}{lll}
			\toprule
			Family & $V/V_0$ & Parameters or branch\\
			\midrule
			Starobinsky / limiting metric Higgs
			& $(1-e^{-\lambda x})^2$ & $\lambda=\sqrt{2/3}$\\
			E-model & $(1-e^{-\lambda x})^{2n}$
			& $\lambda=\sqrt{2/3}$, $n=1/2,2$\\
			T-model & $\tanh^{2n}(\lambda_T x)$
			& $\lambda_T=1/\sqrt{6}$, $n=1,2$\\
			Inverse-power plateau & $(1-Ax^{-p})^2$ & $A=1$, $p=1,2,4$, $x>1$\\
			Polynomial plateau & $x^p/(x^p+\mu^p)$
			& $(p,\mu)=(2,1),(4,1),(4,0.1)$\\
			Completed hilltop & $(1-Ax^p)^2$ & $A=1$, $p=4$\\
			Hilltop & $1-Ax^p$ & $A=1$, $p=4$\\
			Mutated hilltop & $1-\sech(\lambda x)$ & $\lambda=1$\\
			Natural inflation & $1-\cos(x/f)$ & $f=5,10$\\
			Monomial & $x^p$ & $p=2/3,1,2,4$\\
			Logarithmic & $1+A\ln x$ & $A=0.1$\\
			Logarithmic square & $(\ln x)^2$ & $x>1$\\
			Coleman--Weinberg & $1+4z^4\ln z-z^4$ & $\mu=10$\\
			Inflection-point example & $1+Ax+Bx^3$ & $A=10^{-3}$, $B=0.1$\\
			Pure exponential & $e^{\lambda x}$ & $0<\lambda<\sqrt{2}$\\
			\bottomrule
		\end{tabular}
	\end{table}
	
	\subsection{Comparison using the exact Hubble background}
	\label{subsec:exact_comparison}
	
	For a canonical inflaton moving monotonically towards smaller
	$x$, the Hubble parameter along the background solution can be
	written as $H(x)$. The exact relation $\dot H=-\dot x^2/2$,
	together with $\dot H=H'\dot x$, gives $\dot x=-2H'$.
	Let $N=\ln(a_e/a)$ be the number of e-folds remaining until the
	end of inflation, where $a_e$ is the scale factor at the end.
	Since $\dot N=-H$, defining $u_H=H'/H$ gives
	\begin{equation}
		\frac{dx}{dN}=2u_H, \qquad
		\epsilon_H\equiv-\frac{\dot H}{H^2}=2u_H^2 .
		\label{eq:exact_comparison_flow}
	\end{equation}
	Inflation ends when $\epsilon_H$ first reaches unity. Thus the
	exact background has the same field evolution and end condition
	in terms of $u_H$ that the potential slow-roll equations have
	in terms of $u$.
	
	The proof in Sec.~\ref{subsec:general_comparison} therefore
	applies with $H$ in place of $U$, under the same positivity,
	differentiability and endpoint assumptions. We define
	$\kappa_H=-(\ln H')'$ and $G_H=-\kappa_H'$, and match
	$H_*$, $u_{H,*}$ and $\kappa_{H,*}$ to construct the Hubble
	reference for each model. Setting $G_{H,{\rm ref}}=0$ gives
	the reference used for the exact comparison in
	Sec.~\ref{sec:models}. The constant-$c$ result also applies
	when $\kappa_H>0$ throughout, with $c_H=G_H/\kappa_H^2$.
	The potential and Hubble comparisons each use their own pivot
	slopes and their own end condition.

	\section{Model applications and higher-order verification}
	\label{sec:models}
	
	We take the reduced potential slow-roll system as the starting
	point for applying the geometrical bounds to inflationary models.
	We then repeat the comparison on the exact Hubble backgrounds
	and evaluate the higher-order spectral corrections at the same
	pivot field values. Each formulation uses its own end condition.
	
	\subsection{Pivots for instantaneous thermalization}
	\label{subsec:vi_numerics}
	
	We use 24 parameter choices spanning plateau, attractor, hilltop,
	periodic, monomial, logarithmic and inflection-point potentials.
	These include Starobinsky inflation and the limiting form of metric
	Higgs inflation~\cite{Starobinsky:1980te,Bezrukov:2007ep,Galante:2014ifa},
	E- and T-models~\cite{Kallosh:2013hoa,Kallosh:2013yoa,Kallosh:2014rga},
	polynomial plateaus~\cite{Kallosh:2018zsi,Kallosh:2022feu},
	hilltop models~\cite{Boubekeur:2005zm,Pal:2009sd}, natural
	inflation~\cite{Freese:1990rb}, and monomials
	\cite{Linde:1983gd,Silverstein:2008sg,McAllister:2008hb}. We
	also consider logarithmic and Coleman--Weinberg forms
	\cite{Binetruy:1996xj,Shafi:2006cs,Coleman:1973jx}.
	The inflection-point example is a local cubic potential
	\cite{Allahverdi:2008bt}. We omit the pure exponential, which
	has no intrinsic exit on its inflating power-law solution
	\cite{Lucchin:1984yf}. We orient the field coordinate as in
	Sec.~\ref{sec:geometry} so that the field decreases on the rolling
	branch.
	
	\begin{table}[!htbp]
		\centering
		\small
		\renewcommand{\arraystretch}{0.86}
		\setlength{\tabcolsep}{4pt}
		\caption{Potential slow-roll and exact Hubble comparisons from
			the same starting field value $x_*$. Each model is compared
			with its own matched zero-curvature reference in each
			formulation. We report $\delta\phi_V=(\Delta\phi_V-
			\Delta\phi_{V,\eref})/\mpl$ and
			$\delta\phi_H=(\Delta\phi_H-\Delta\phi_{H,\eref})/\mpl$.
			The reference durations are $N_{V,\eref}$ and $N_{H,\eref}$.
			The entries for $I$ give its sampled sign within the common
			interval for the corresponding pair. The symbols $\pm$ and
			$0$ mean both signs and zero within numerical tolerance.
			A dash indicates that the reference was outside the class
			used in Sec.~\ref{subsec:log_linear_reference}.}
		\label{tab:vi_comparison}\label{tab:vi_hubble_comparison}
		\begin{tabular}{lrrccrrcc}
			\toprule
			& \multicolumn{4}{c}{Potential slow-roll}
			& \multicolumn{4}{c}{Exact Hubble}\\
			\cmidrule(lr){2-5}\cmidrule(lr){6-9}
			Model & $N_V$ & $N_{V,\eref}$ & $\delta\phi_V$ & $I_V$
			& $N_*$ & $N_{H,\eref}$ & $\delta\phi_H$ & $I_H$\\
			\midrule
			Starobinsky / limiting Higgs & 54.225 & 54.225 & 0.000 & $0$ & 55.719 & 54.856 & 0.296 & $-$\\
			E-model, $n=1/2$ & 54.192 & 55.690 & -0.404 & $+$ & 55.627 & 56.327 & -0.162 & $+$\\
			E-model, $n=2$ & 54.253 & 53.349 & 0.290 & $-$ & 55.787 & 53.978 & 0.625 & $-$\\
			T-model, $n=1$ & 54.289 & 52.577 & 0.513 & $-$ & 55.829 & 53.203 & 0.853 & $-$\\
			T-model, $n=2$ & 54.295 & 52.391 & 0.642 & $-$ & 55.868 & 53.017 & 1.015 & $-$\\
			Inverse power, $p=1$ & 54.833 & 70.768 & -2.943 & $+$ & 56.084 & 71.460 & -2.695 & $+$\\
			Inverse power, $p=2$ & 54.337 & 68.350 & -2.097 & $+$ & 55.688 & 69.065 & -1.870 & $+$\\
			Inverse power, $p=4$ & 53.715 & 63.507 & -1.039 & $+$ & 55.196 & 64.216 & -0.844 & $+$\\
			Polynomial, $(2,1)$ & 54.209 & 67.434 & -1.778 & $+$ & 55.626 & 68.153 & -1.522 & $+$\\
			Polynomial, $(4,1)$ & 53.608 & 62.716 & -0.840 & $+$ & 55.170 & 63.425 & -0.594 & $+$\\
			Polynomial, $(4,0.1)$ & 52.727 & 63.120 & -0.384 & $+$ & 54.265 & 63.841 & -0.309 & $+$\\
			Completed hilltop & 51.023 & 34.159 & 0.413 & $-$ & 53.366 & 34.704 & 0.607 & $-$\\
			Hilltop & 51.260 & 34.388 & 0.479 & $-$ & 53.538 & 34.933 & 0.666 & $-$\\
			Mutated hilltop & 54.030 & 54.653 & -0.077 & $+$ & 55.572 & 55.293 & 0.223 & $\pm$\\
			Natural, $f=5$ & 55.715 & 36.337 & 4.454 & $-$ & 56.970 & 36.692 & 4.831 & $-$\\
			Natural, $f=10$ & 56.303 & 50.973 & 1.341 & $-$ & 57.393 & 51.385 & 1.692 & $-$\\
			Monomial, $p=2/3$ & 55.501 & 74.801 & -4.711 & $+$ & 56.532 & 75.422 & -4.515 & $+$\\
			Monomial, $p=1$ & 55.797 & 68.314 & -3.428 & $+$ & 56.836 & 68.870 & -3.180 & $+$\\
			Monomial, $p=2$ & 56.493 & 56.493 & 0.000 & $0$ & 57.535 & -- & -- & --\\
			Monomial, $p=4$ & 57.548 & -- & -- & -- & 58.576 & -- & -- & --\\
			Logarithmic & 54.585 & 94.090 & -5.506 & $+$ & 55.602 & 94.938 & -5.471 & $+$\\
			Logarithmic square & 55.546 & 68.496 & -3.076 & $+$ & 56.678 & 69.098 & -2.796 & $+$\\
			Coleman--Weinberg & 54.489 & 35.199 & 3.430 & $-$ & 56.046 & 35.690 & 3.790 & $-$\\
			Inflection point & 52.043 & 39.851 & 1.176 & $\pm$ & 54.222 & 40.656 & 1.429 & $\pm$\\
			\bottomrule
		\end{tabular}
	\end{table}
	
	\begin{figure}[!htbp]
		\centering
		\includegraphics[width=0.74\textwidth]{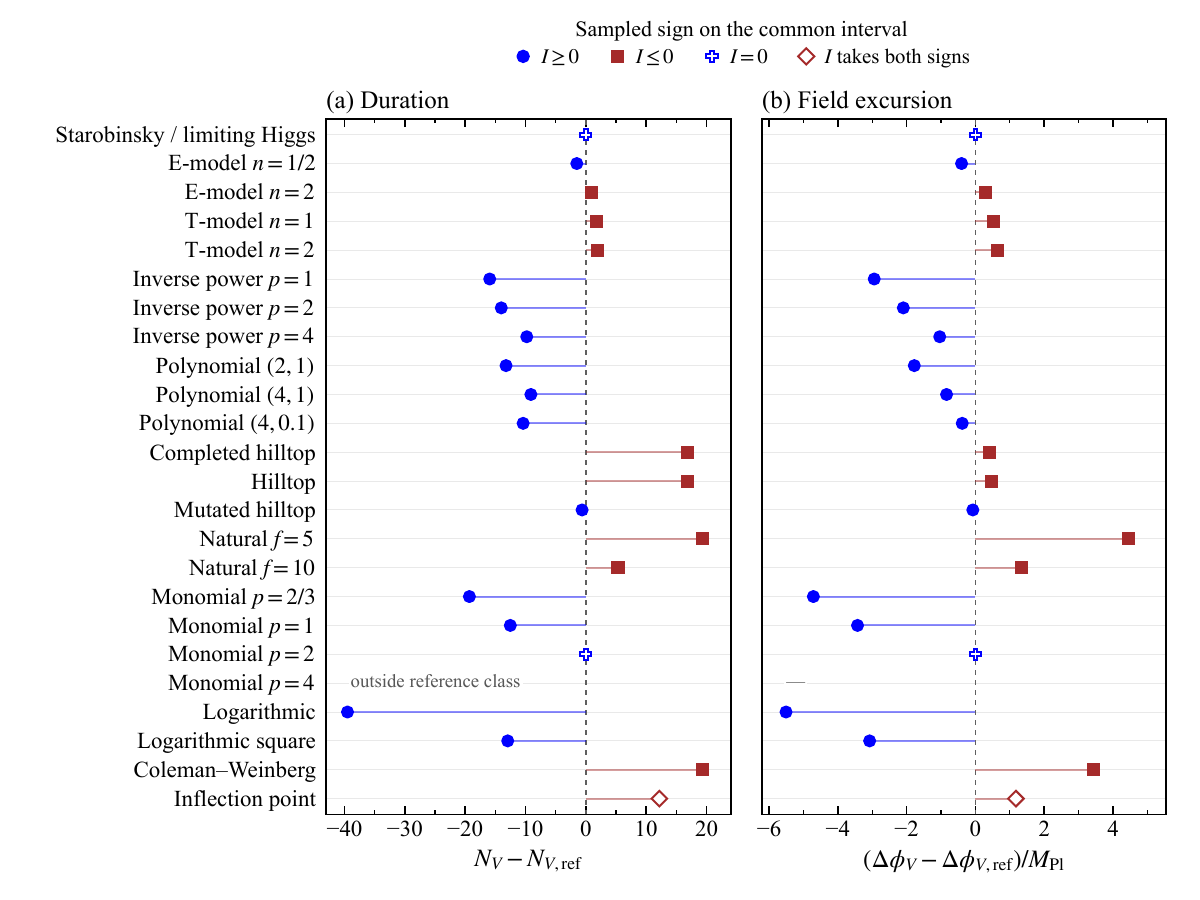}
		\caption{Potential slow-roll duration (a) and field-excursion (b)
			differences, model minus reference, for the benchmarks in
			Table~\ref{tab:vi_comparison}. Each zero-curvature reference
			matches $U_*$, $u_*$ and $\kappa_*$ at its model's pivot. Each
			trajectory ends at its own first $\epsilon_V=1$ crossing. The
			markers show the sampled sign of $I$ on the common rolling
			interval. The differences vanish for Starobinsky/limiting Higgs
			and for the quadratic monomial, which uses the affine reference.
			The quartic monomial lies outside the reference class used here.}
		\label{fig:potential_benchmark_comparison}
	\end{figure}

	Writing $s=\ln a$, $v=-\dd x/\dd s$, $L=V'/V$ and
	$e=-\dot H/H^2$, the exact background equations
	\eqref{eq:friedmann} give
	\begin{align}
		\frac{\dd x}{\dd s}&=-v,&
		\frac{\dd v}{\dd s}&=(3-e)(L-v),\notag\\
		e&=\frac{v^2}{2},&
		H^2&=\frac{V}{\mpl^2(3-e)}.
		\label{eq:vi_background}
	\end{align}
	The Hamilton--Jacobi description of this background follows
	Refs.~\cite{Salopek:1990jq,Liddle:1994dx}. We integrate to the first
	attainment of $e=1$ and denote the
	scale factor and Hubble parameter there by $a_e$ and $H_e$.
	For each model we locate the exit of $k_*=0.05\,\mathrm{Mpc}^{-1}$
	assuming instantaneous thermalization and subsequent adiabatic
	expansion~\cite{Liddle:2003as,Cook:2015vqa}. With the present scale
	factor set to unity, the conditions are
	\begin{align}
		T_{\rm inst}&=\left(\frac{90\mpl^2H_e^2}
		{\pi^2g_{\rm inst}}\right)^{1/4},\notag\\
		a_e&=\frac{T_0}{T_{\rm inst}}
		\left(\frac{g_{s0}}{g_{s,\rm inst}}\right)^{1/3},\notag\\
		k_*&=a_e e^{-N_*} H_*.
		\label{eq:vi_instantaneous_pivot}
	\end{align}
	Here $T_0=2.7255\,\mathrm{K}$ is the present photon temperature.
	The energy and entropy degrees of freedom at thermalization are
	$g_{\rm inst}=g_{s,\rm inst}=106.75$, and the present entropy
	degrees of freedom are $g_{s0}=3.909$.
	
	We start the background integration with $v=V'/V$ at a field value
	105 potential slow-roll e-folds before the end. As a check, we also
	integrate using the field as the independent variable, starting
	115 potential slow-roll e-folds before the end. Thermal matching fixes
	the model's pivot. Each reference is then matched to the model at
	that field value.
	
	We solve Eq.~\eqref{eq:vi_instantaneous_pivot} together with the
	scalar amplitude condition $A_s=2.1\times10^{-9}$. We use
	$q=\dd\ln e/\dd s$ and $C=\gamma_{\rm E}+\ln 2-2$, with
	$\gamma_{\rm E}$ the Euler--Mascheroni constant. The first-order
	correction in the scalar amplitude gives
	\begin{equation}
		A_s=\frac{H_*^2}{8\pi^2\mpl^2 e_*}
		\left[1-2(C+1)e_*-Cq_*\right].
		\label{eq:vi_pivot_amplitude}
	\end{equation}
	This fixes $V_0$ at the matched pivot
	\cite{Stewart:1993bc,Auclair:2022yxs}. The shape parameters are
	held fixed, so $N_*$, $n_s$ and $r$ follow from the model and the
	thermal assumption. Across the 24 cases, $N_*$ ranges from
	$53.366$ to $58.576$. Table~\ref{tab:model_families} specifies the
	models. Table~\ref{tab:vi_comparison} gives the geometrical
	comparisons and Table~\ref{tab:vi_potential} gives the spectra.

	\subsection{Potential slow-roll comparison}
	\label{subsec:vi_potential_comparison}
	
	For the primary comparison, we evaluate $u$, $\kappa$ and $G$
	from the potential at the pivot field value $x_*$ determined in
	Sec.~\ref{subsec:vi_numerics}. In potential slow-roll, inflation ends when
	$\epsilon_V$ first reaches unity. We use $N_V$ for the number of
	e-folds from $x_*$ to that point and $N_*$ for the exact background.
	The reference is built from $U_*$, $u_*$ and $\kappa_*$ of that
	model as in Sec.~\ref{subsec:log_linear_reference}. Its own
	end condition defines $N_{V,\eref}$ and its field excursion.
	Table~\ref{tab:vi_comparison} gives the numerical results, and
	Fig.~\ref{fig:potential_benchmark_comparison} shows the differences
	between each model and its own reference. We use the analytic
	affine limit for the quadratic potential. The quartic monomial
	lies outside the reference class used here because $\kappa_*<0$.

	\begin{figure}[!htbp]
		\centering
		\includegraphics[width=0.74\textwidth]{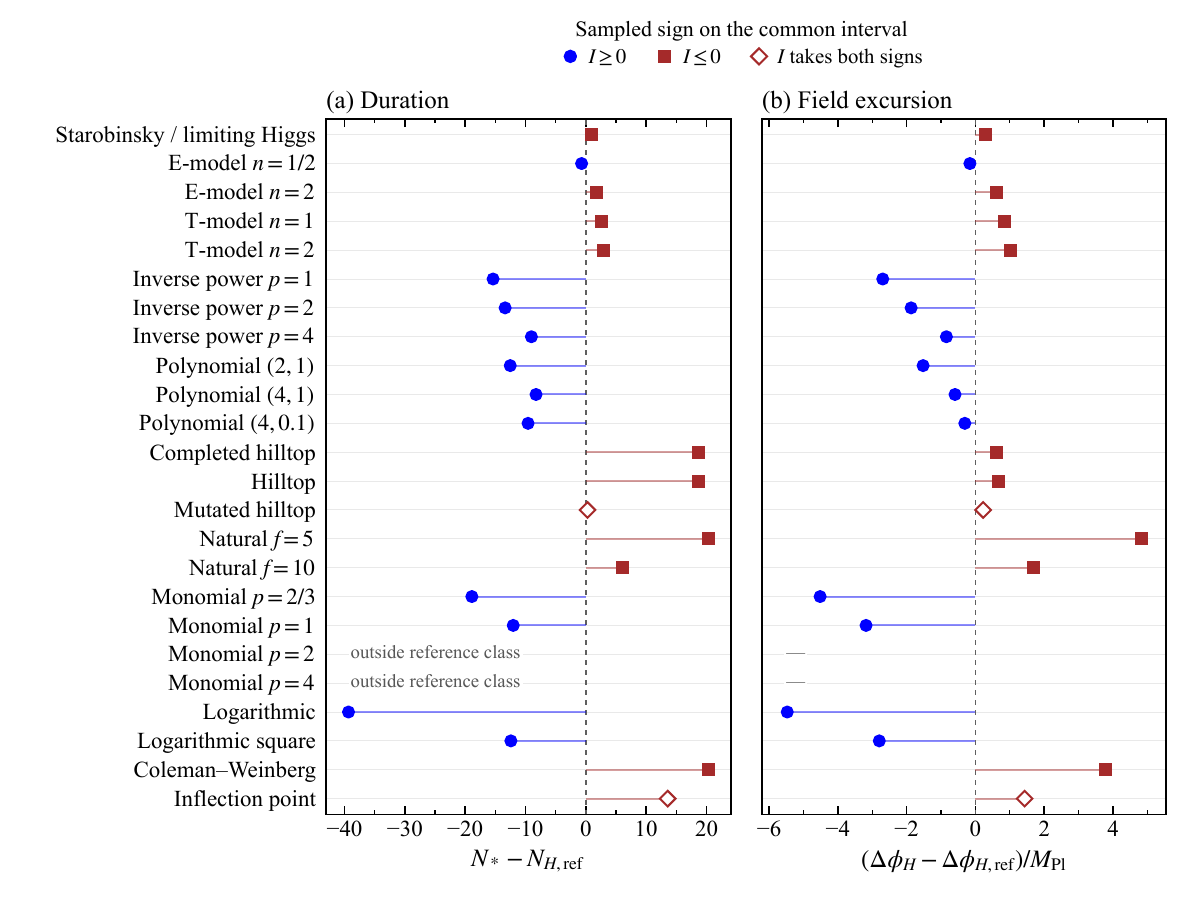}
		\caption{Exact-background duration (a) and field-excursion (b)
			differences for the 22 benchmarks with a matched zero-curvature
			Hubble reference satisfying $\kappa_{H,*}>0$. Each benchmark is paired with its own
			reference, fixed by $H_*$, $u_{H,*}$ and $\kappa_{H,*}$ at the
			benchmark pivot. The markers encode the sampled sign of $I$
			on that pair's common rolling interval. For the two benchmarks
			where $I$ takes both signs, the plotted differences come from
			direct integration and the sufficient sign criterion leaves
			the ordering undecided.}
		\label{fig:hubble_benchmark_comparison}
	\end{figure}
	
	\begin{table}[!htbp]
		\centering
		\small
		\renewcommand{\arraystretch}{0.86}
		\setlength{\tabcolsep}{2pt}
		\caption{Predictions for all 24 finite-exit benchmarks under
			instantaneous thermalization. The parameter choices are listed in
			Table~\ref{tab:model_families}. The polynomial rows specify $(p,\mu)$.
			The potential LO and Hubble NLO spectra, and the three entries
			for $D$, are all evaluated at the same field value $x_*$ for each
			model. The first spectral pair uses the potential geometry.
			The second uses the exact Hubble background.}
		\label{tab:vi_potential}\label{tab:vii_nlo}\label{tab:obs_instant}
		\begin{tabular}{lrrrrrrr}
			\toprule
			& \multicolumn{2}{c}{Potential LO}
			& \multicolumn{2}{c}{Hubble NLO}
			& \multicolumn{3}{c}{$10^6D$}\\
			\cmidrule(lr){2-3}\cmidrule(lr){4-5}\cmidrule(lr){6-8}
			Model & $n_s$ & $10^3r$ & $n_s$ & $10^3r$
			& $V$, LO & $H$, LO & NLO\\
			\midrule
			Starobinsky / limiting Higgs & 0.96449 & 3.594 & 0.96533 & 3.463 & 0.000 & -3.441 & -2.781\\
			E-model, $n=1/2$ & 0.96538 & 3.3397 & 0.96619 & 3.2208 & 7.138 & 3.711 & 4.048\\
			E-model, $n=2$ & 0.96393 & 3.752 & 0.96479 & 3.6132 & -4.174 & -7.633 & -6.775\\
			T-model, $n=1$ & 0.96343 & 3.9058 & 0.96430 & 3.7593 & -8.690 & -12.141 & -11.072\\
			T-model, $n=2$ & 0.96330 & 3.9329 & 0.96418 & 3.7849 & -8.870 & -12.352 & -11.264\\
			Inverse power, $p=1$ & 0.97416 & 13.876 & 0.97469 & 13.526 & 125.076 & 120.936 & 119.263\\
			Inverse power, $p=2$ & 0.97219 & 4.8054 & 0.97282 & 4.669 & 118.029 & 113.463 & 111.112\\
			Inverse power, $p=4$ & 0.96909 & 1.0367 & 0.96983 & 1.0035 & 93.958 & 89.161 & 86.975\\
			Polynomial, $(2,1)$ & 0.97159 & 3.6847 & 0.97225 & 3.5773 & 119.606 & 114.842 & 112.342\\
			Polynomial, $(4,1)$ & 0.96863 & 0.85628 & 0.96939 & 0.82841 & 94.084 & 89.159 & 86.955\\
			Polynomial, $(4,0.1)$ & 0.96839 & 0.040145 & 0.96917 & 0.038824 & 99.736 & 94.552 & 92.024\\
			Completed hilltop & 0.94147 & 0.00092847 & 0.94318 & 0.0008726 & -571.037 & -563.447 & -547.665\\
			Hilltop & 0.94186 & 0.0018195 & 0.94356 & 0.0017107 & -563.330 & -555.894 & -540.427\\
			Mutated hilltop & 0.96447 & 2.4001 & 0.96532 & 2.3122 & 4.762 & 1.146 & 1.468\\
			Natural, $f=5$ & 0.95056 & 37.769 & 0.95100 & 36.013 & -894.422 & -882.233 & -878.607\\
			Natural, $f=10$ & 0.96385 & 104.61 & 0.96404 & 102.08 & -115.380 & -115.684 & -113.364\\
			Monomial, $p=2/3$ & 0.97605 & 47.903 & 0.97637 & 47.001 & 107.565 & 104.607 & 104.727\\
			Monomial, $p=1$ & 0.97324 & 71.368 & 0.97351 & 70.033 & 79.585 & 77.069 & 78.370\\
			Monomial, $p=2$ & 0.96491 & 140.37 & 0.96500 & 137.78 & 0.000 & -1.298 & -1.321\\
			Monomial, $p=4$ & 0.94876 & 273.28 & 0.94829 & 268.38 & -145.863 & -145.028 & -175.821\\
			Logarithmic & 0.98016 & 6.2669 & 0.98058 & 6.1418 & 160.410 & 156.441 & 152.847\\
			Logarithmic square & 0.97394 & 47.534 & 0.97431 & 46.532 & 100.517 & 97.392 & 98.172\\
			Coleman--Weinberg & 0.94517 & 4.5417 & 0.94645 & 4.2874 & -688.679 & -676.581 & -660.520\\
			Inflection point & 0.94988 & 0.018562 & 0.95216 & 0.017608 & 572.299 & 563.707 & 596.541\\
			\bottomrule
		\end{tabular}
	\end{table}
	
	The Starobinsky form and the limiting metric Higgs plateau have
	$G=0$ in the potential formulation and saturate the zero-curvature
	comparison. In the inverse-power example with $p=2$, the reduced
	trajectory takes $54.337$ e-folds and the reference $68.350$.
	The completed hilltop gives the reverse ordering.
	
	The polynomial plateau $(p,\mu)=(2,1)$ shows why the integral in
	Eq.~\eqref{eq:weighted} is useful. Here
	$U=x/\sqrt{1+x^2}$ and $G=3(x^2-1)/(1+x^2)^2$.
	The curvature changes sign between $x_e\simeq0.8340$ and
	$x_*\simeq4.4602$. For the matched reference,
	\[
	I(x)=\frac32\ln\frac{1+x_*^2}{1+x^2}
	-\frac{3x_*}{1+x_*^2}(x_*-x).
	\]
	On $[1,x_*]$, $I''=G\geq0$ and $I(x_*)=I'(x_*)=0$,
	so $I\geq0$. On $[x_e,1]$, $I$ is concave and hence lies above
	the line joining its endpoint values. Since $I(1)\geq0$ and
	$I(x_e)\simeq1.445$, it remains nonnegative there as well.
	Thus the theorem predicts fewer e-folds and a smaller field change
	for the model. Table~\ref{tab:vi_comparison} gives $54.209$ versus
	$67.434$ e-folds and a field change smaller by $1.778\,\mpl$.
	
	The potential calculation gives 23 references, of which 22 have
	a one-signed or vanishing sampled $I$. The directly integrated
	durations and excursions follow the corresponding orderings.
	For the 22 cases with positive $\kappa$ on the sampled full
	interval we also compute the constant $c$ of the matched reference
	with duration $N_V$. Its value lies between the sampled extrema
	of $c$, as in Eq.~\eqref{eq:extrema}. In particular, we recover
	$c=1/3$ for the $p=2$ inverse-power plateau and $c=1$ for the
	logarithmic-square potential. We sample the potential intervals
	with 2001 and 8001 points and obtain the same sign classifications.

	\subsection{Exact Hubble comparison}
	\label{subsec:vi_hubble_comparison}

	We repeat the comparison on the exact trajectories, matching
	$H_*$, $u_{H,*}$ and $\kappa_{H,*}$ for each model as in
	Sec.~\ref{subsec:exact_comparison}. Each Hubble reference ends at
	its own first crossing of $\epsilon_H=1$. Its duration and field
	excursion are compared with those of the model in
	Table~\ref{tab:vi_comparison} and
	Fig.~\ref{fig:hubble_benchmark_comparison}.
	
	The exact Starobinsky trajectory has negative sampled $G_H$ on
	the common interval, and its duration exceeds that of its Hubble
	reference. For the inverse-power and logarithmic-square examples,
	the sampled Hubble curvatures take both signs, while the sampled
	weighted integrals remain nonnegative and both trajectories are
	shorter than their references. The mutated hilltop illustrates
	the change in the sufficient condition when we use the exact
	background. Its sampled $I$ is nonnegative in the potential
	comparison and takes both signs in the Hubble comparison.
	The direct Hubble calculation gives $N_*=55.572$ and
	$N_{H,\eref}=55.293$ for that model.
	
	For the Hubble comparison we find 22 matched zero-curvature
	references with $\kappa_{H,*}>0$. In the 20 cases with a one-signed
	sampled $I$, the integrated durations and excursions follow the
	corresponding orderings. In the 18 cases with $\kappa_H>0$ on the
	sampled full interval, the constant $c_H$ of the reference with the
	same duration lies between the sampled extrema of $c_H$. For
	the $p=2$ inverse-power model the constant is $0.312$, with
	sampled extrema $-0.949$ and $0.327$. These checks use 2001
	samples per Hubble trajectory.

	\subsection{Higher-order spectral corrections at the same pivot}
	\label{sec:nlo}\label{sec:higherorder}
	
	We evaluate the two leading diagnostics
	$D_{V,\LO}=8u^2G$ and $D_{H,\LO}=8u_H^2G_H$ at the same field
	value $x_*$ of the exact trajectory. Their difference measures
	the change from potential to Hubble geometry at that field
	value. To assess the spectral correction on the exact background,
	we define $q_1=\dd q/\dd s$ and $q_2=\dd^2q/\dd s^2$.
	In the ordered slow-roll expansion $e,q=O(\sigma)$,
	$q_1=O(\sigma^2)$ and $q_2=O(\sigma^3)$, the calculation
	retains second-order terms in $n_s-1$ and $r$ and third-order terms
	in $\alpha_s$ and $D$
	\cite{Stewart:1993bc,Gong:2001he,Auclair:2022yxs}.
	Re-expanding Eq.~\eqref{eq:D} to that order gives
	\begin{align}
		D_{H,\LO}&=q_1-eq-\tfrac12 q^2,\notag\\
		D_{\NLO}&=(1+4e)D_{H,\LO}
		+C\frac{\dd D_{H,\LO}}{\dd s}\notag\\
		&\quad+2eq^2-e^2q-6e^3.
		\label{eq:vii_compactD}
	\end{align}
	Thus $D=D_{\NLO}+O(\sigma^4)$ within this expansion.
	Appendix~\ref{app:nlo} gives the derivation and the background
	expressions for $q_1$ and $q_2$.

	In Table~\ref{tab:vii_nlo}, Starobinsky and quadratic inflation
	have $D_{V,\LO}=0$ and nonzero Hubble diagnostics. For the
	inverse-power plateau with $p=2$, the three diagnostics are
	$(118.029,113.463,111.112)\times10^{-6}$.
	The median relative change from Hubble LO to NLO is $2.46\%$
	across the 24 benchmarks. The largest relative change, $28.1\%$,
	occurs for the mutated hilltop, where
	$D_{H,\LO}\simeq1.15\times10^{-6}$. The largest absolute change
	is $3.28\times10^{-5}$ and occurs for the inflection-point example.
	The signs of all 24 nonzero Hubble LO diagnostics persist at
	the retained order. Integrating independently using the field
	as the evolution variable changes the diagnostics by less than
	$7\times10^{-11}$ in absolute value. This tests the background
	integration. The size of the omitted spectral terms is a separate
	uncertainty, especially near a zero of $D_{H,\LO}$.
	For the mutated hilltop we also evolved the scalar and tensor modes
	on the exact background at the same pivot. We obtained the tilt and
	running from the scalar spectrum at five nearby wavenumbers.
	Varying the initial $k/(aH)$ from 70 to 140 and the spacing in
	$\ln k$ between 0.04 and 0.06 gave $D\simeq1.14\times10^{-6}$.
	The sign agrees with the slow-roll result. The NLO value,
	$1.47\times10^{-6}$, is about $29\%$ larger.

	\section{Observational implications}
	\label{sec:observations}
	
	The instantaneous-thermalization predictions in
	Table~\ref{tab:vi_potential} can be compared with the measured
	tilt at $k_*=0.05\,\mathrm{Mpc}^{-1}$. In the baseline
	cosmological model, the combination of ACT DR6, Planck, CMB
	lensing and DESI DR1 BAO gives $n_s=0.974\pm0.003$
	\cite{AtacamaCosmologyTelescope:2025blo}. Using the quoted ACT $1\sigma$ tilt interval
	$0.971\leq n_s\leq0.977$ and the separate tensor bound
	$r_{0.05}<0.036$, three of the 24 benchmarks pass both cuts:
	the inverse-power plateaus with $p=1,2$ and the polynomial
	plateau with $(p,\mu)=(2,1)$. The same three benchmarks pass
	using either the leading-order potential predictions or the
	next-to-leading-order Hubble predictions in Table~\ref{tab:vi_potential}.
	The $p=2$ inverse-power plateau and the logarithmic-square example give $n_s=0.97282$ and
	$0.97431$, respectively. Their tensor predictions differ by a factor
	of about ten, with $r=0.00467$ and $0.04653$. The latter exceeds the
	published $95\%$ upper limit $r_{0.05}<0.036$ from the
	BICEP/Keck analysis combined with Planck and WMAP
	\cite{BICEP:2021xfz}. This comparison uses constraints from
	different data combinations. An assessment of joint agreement
	requires the likelihood for a common data combination.
	
	The running provides additional information about the pivot.
	At leading order, Eq.~\eqref{eq:local_geometry_inversion}
	relates the local curvature to $D$, which depends on $n_s$, $r$
	and $\alpha_s$. The ACT DR6 extended-model analysis reports
	$\alpha_s=0.0062\pm0.0052$ for the Planck--ACT combination
	including CMB lensing and DESI DR1 BAO
	\cite{AtacamaCosmologyTelescope:2025nti}. The marginal uncertainty
	in the running exceeds the magnitudes of $D$ in
	Table~\ref{tab:vii_nlo}. A determination of the local curvature
	sign requires the joint posterior of $n_s$, $r$ and $\alpha_s$ and
	control of the higher-order terms in Eq.~\eqref{eq:vii_compactD}.
	
	Measurements at the pivot determine the starting values for the
	comparison. To apply the bounds, we also need to know how the
	potential changes from the pivot to the end of inflation.
	Here we fixed the pivot assuming instantaneous thermalization.
	In a companion paper currently in preparation \cite{Nandi:PaperII}, we examine how the expansion during reheating
	changes the field value at which the observed scale leaves the
	Hubble radius.

	\section{Conclusions}
	\label{sec:conclusions}
	
	We have formulated the geometry of canonical single-field
	inflation in terms of the square root of the potential. The
	scalar tilt and tensor amplitude determine the local fractional
	and logarithmic slopes at leading order, while the scalar running
	supplies curvature information through $D_{V,\LO}=r_{\LO}G/4$.
	Families obtained by prescribing constant normalized curvature
	recover established large-$N$ limits. Their finite-duration
	solutions show how departures from these limits depend on the
	potential.
	
	We have shown when two models with the same leading-order scalar
	tilt and tensor-to-scalar ratio can be ordered by the number of
	e-folds and by how far the inflaton moves. The ordering follows
	when the weighted curvature difference keeps one sign over the
	field values shared by the models. Each model can end inflation
	at a different field value. When $\kappa>0$ throughout, exactly
	one reference with constant $c$ gives the same number of e-folds
	as the model. Both results also apply to exact monotonic
	backgrounds when the comparison is made using the Hubble parameter.
	
	The comparison of 24 benchmarks starts at model-specific pivot
	field values fixed by instantaneous thermalization. The potential
	and Hubble results show how using an exact background can change
	the reference ordering or the applicability of the sufficient
	condition. The same-pivot spectral calculation separates this
	effect from the next-to-leading-order correction. The 24 nonzero
	Hubble leading-order diagnostic signs persist at the retained
	order. An observational inference of local curvature requires
	joint spectral constraints and control of the higher-order
	corrections. In this paper we assumed that the Universe became radiation dominated
	immediately after inflation. In a separate companion paper currently in preparation \cite{Nandi:PaperII}, we will
	examine how the expansion during reheating changes the field value
	at which the observed pivot scale leaves the Hubble radius and the
	number of e-folds that remain before inflation ends. A further
	question is whether joint measurements of the scalar tilt, the
	tensor-to-scalar ratio and the running can determine the sign of
	the curvature of the logarithmic slope at the pivot. This would
	test one part of the geometrical description developed here.

	\appendix
	
	\section{Higher-order spectral diagnostic}
	\label{app:nlo}
	
	For completeness, we derive the higher-order expression
	for the spectral diagnostic in
	Eq.~\eqref{eq:vii_compactD}.
	Using the Hubble-flow variables defined in
	Sec.~\ref{sec:nlo}, the leading-order spectral
	quantities are
	\begin{align}
		\delta_{\mathrm{LO}} &= 2e+q,\\
		r_{\mathrm{LO}} &= 16e,\\
		\alpha_{s,\mathrm{LO}} &= -2eq-q_1.
	\end{align}
	The next-to-leading-order contributions to the
	scalar tilt and tensor-to-scalar ratio are
	\cite{Stewart:1993bc,Gong:2001he,Auclair:2022yxs}
	\begin{align}
		\delta_{\mathrm{NLO}}
		&=\delta_{\mathrm{LO}}+\delta_2,\\
		r_{\mathrm{NLO}}
		&=r_{\mathrm{LO}}+r_2,
	\end{align}
	where
	\begin{align}
		\delta_2
		&=2e^2+(2C+3)eq+Cq_1,\\
		r_2
		&=Cr_{\mathrm{LO}}q.
		\label{eq:second_order_spectra}
	\end{align}
	
	Since
	\begin{equation}
		\frac{\mathrm{d}}{\mathrm{d}\ln k}
		=\frac{1}{1-e}\frac{\mathrm{d}}{\mathrm{d}s},
	\end{equation}
	the scalar running through third slow-roll order is
	\begin{equation}
		\alpha_{s,\mathrm{NLO}}
		=\alpha_{s,\mathrm{LO}}+\alpha_3,
	\end{equation}
	with
	\begin{align}
		\alpha_3={}&
		e\alpha_{s,\mathrm{LO}}
		-4e^2q
		\notag\\
		&-(2C+3)e(q^2+q_1)-Cq_2.
		\label{eq:third_order_running}
	\end{align}
	
	Substituting these expressions into the definition of
	$D$ in Eq.~\eqref{eq:D}, and consistently retaining
	terms through third slow-roll order, gives
	\begin{align}
		D_{\mathrm{NLO}}-D_{H,\mathrm{LO}}
		={}&
		-\left(
		\delta_{\mathrm{LO}}
		+\frac{r_{\mathrm{LO}}}{16}
		\right)\delta_2
		\notag\\
		&+
		\left(
		-\frac{\delta_{\mathrm{LO}}}{16}
		+\frac{r_{\mathrm{LO}}}{32}
		\right)r_2
		-\alpha_3.
		\label{eq:D_expansion}
	\end{align}
	Using
	\begin{equation}
		D_{H,\mathrm{LO}}
		=q_1-eq-\frac{q^2}{2},
	\end{equation}
	together with
	$\mathrm{d}e/\mathrm{d}s=eq$,
	we obtain Eq.~\eqref{eq:vii_compactD}.
	
	For the numerical implementation, define
	\begin{equation}
		f=\frac{\mathrm{d}v}{\mathrm{d}s}
		=B(L-v),
		\qquad
		B=3-\frac{v^2}{2},
	\end{equation}
	where $L=V'/V$ and $v=-\mathrm{d}x/\mathrm{d}s$
	are defined in Sec.~\ref{subsec:vi_numerics}.
	Writing subscripts $s$ for derivatives with respect
	to $s$, differentiation gives
	\begin{align}
		f_s={}&-vf(L-v)+B(-vL'-f),\\
		f_{ss}={}&-(f^2+vf_s)(L-v)
		\notag\\
		&-2vf(-vL'-f)
		\notag\\
		&+B(-fL'+v^2L''-f_s).
	\end{align}
	The Hubble-flow derivatives required for the
	higher-order spectral diagnostic are then
	\begin{align}
		q&=\frac{2f}{v},\\
		q_1&=2\left[
		\frac{f_s}{v}
		-\left(\frac{f}{v}\right)^2
		\right],\\
		q_2&=2\left[
		\frac{f_{ss}}{v}
		-\frac{3ff_s}{v^2}
		+2\left(\frac{f}{v}\right)^3
		\right].
	\end{align}
	These expressions are valid on regular monotonic
	branches with $v\ne0$ and avoid numerical
	differentiation of the integrated background.


\begin{thebibliography}{142}%
		\makeatletter
		\providecommand \@ifxundefined [1]{%
			\@ifx{#1\undefined}
		}%
		\providecommand \@ifnum [1]{%
			\ifnum #1\expandafter \@firstoftwo
			\else \expandafter \@secondoftwo
			\fi
		}%
		\providecommand \@ifx [1]{%
			\ifx #1\expandafter \@firstoftwo
			\else \expandafter \@secondoftwo
			\fi
		}%
		\providecommand \natexlab [1]{#1}%
		\providecommand \enquote  [1]{``#1''}%
		\providecommand \bibnamefont  [1]{#1}%
		\providecommand \bibfnamefont [1]{#1}%
		\providecommand \citenamefont [1]{#1}%
		\providecommand \href@noop [0]{\@secondoftwo}%
		\providecommand \href [0]{\begingroup \@sanitize@url \@href}%
		\providecommand \@href[1]{\@@startlink{#1}\@@href}%
		\providecommand \@@href[1]{\endgroup#1\@@endlink}%
		\providecommand \@sanitize@url [0]{\catcode `\\12\catcode `\$12\catcode
			`\&12\catcode `\#12\catcode `\^12\catcode `\_12\catcode `\%12\relax}%
		\providecommand \@@startlink[1]{}%
		\providecommand \@@endlink[0]{}%
		\providecommand \url  [0]{\begingroup\@sanitize@url \@url }%
		\providecommand \@url [1]{\endgroup\@href {#1}{\urlprefix }}%
		\providecommand \urlprefix  [0]{URL }%
		\providecommand \Eprint [0]{\href }%
		\providecommand \doibase [0]{https://doi.org/}%
		\providecommand \selectlanguage [0]{\@gobble}%
		\providecommand \bibinfo  [0]{\@secondoftwo}%
		\providecommand \bibfield  [0]{\@secondoftwo}%
		\providecommand \translation [1]{[#1]}%
		\providecommand \BibitemOpen [0]{}%
		\providecommand \bibitemStop [0]{}%
		\providecommand \bibitemNoStop [0]{.\EOS\space}%
		\providecommand \EOS [0]{\spacefactor3000\relax}%
		\providecommand \BibitemShut  [1]{\csname bibitem#1\endcsname}%
		\let\auto@bib@innerbib\@empty
		\bibitem [{\citenamefont {Starobinsky}(1980)}]{Starobinsky:1980te}%
		\BibitemOpen
		\bibfield  {author} {\bibinfo {author} {\bibfnamefont {A.~A.}\ \bibnamefont
				{Starobinsky}},\ }\href {https://doi.org/10.1016/0370-2693(80)90670-X}
		{\bibfield  {journal} {\bibinfo  {journal} {Phys. Lett. B}\ }\textbf
			{\bibinfo {volume} {91}},\ \bibinfo {pages} {99} (\bibinfo {year}
			{1980})}\BibitemShut {NoStop}%
		\bibitem [{\citenamefont {Guth}(1981)}]{Guth:1980zm}%
		\BibitemOpen
		\bibfield  {author} {\bibinfo {author} {\bibfnamefont {A.~H.}\ \bibnamefont
				{Guth}},\ }\href {https://doi.org/10.1103/PhysRevD.23.347} {\bibfield
			{journal} {\bibinfo  {journal} {Phys. Rev. D}\ }\textbf {\bibinfo {volume}
				{23}},\ \bibinfo {pages} {347} (\bibinfo {year} {1981})}\BibitemShut
		{NoStop}%
		\bibitem [{\citenamefont {Sato}(1981)}]{Sato:1980yn}%
		\BibitemOpen
		\bibfield  {author} {\bibinfo {author} {\bibfnamefont {K.}~\bibnamefont
				{Sato}},\ }\href@noop {} {\bibfield  {journal} {\bibinfo  {journal} {Mon.
					Not. Roy. Astron. Soc.}\ }\textbf {\bibinfo {volume} {195}},\ \bibinfo
			{pages} {467} (\bibinfo {year} {1981})}\BibitemShut {NoStop}%
		\bibitem [{\citenamefont {Linde}(1982)}]{Linde:1981mu}%
		\BibitemOpen
		\bibfield  {author} {\bibinfo {author} {\bibfnamefont {A.~D.}\ \bibnamefont
				{Linde}},\ }\href {https://doi.org/10.1016/0370-2693(82)91219-9} {\bibfield
			{journal} {\bibinfo  {journal} {Phys. Lett. B}\ }\textbf {\bibinfo {volume}
				{108}},\ \bibinfo {pages} {389} (\bibinfo {year} {1982})}\BibitemShut
		{NoStop}%
		\bibitem [{\citenamefont {Albrecht}\ and\ \citenamefont
			{Steinhardt}(1982)}]{Albrecht:1982wi}%
		\BibitemOpen
		\bibfield  {author} {\bibinfo {author} {\bibfnamefont {A.}~\bibnamefont
				{Albrecht}}\ and\ \bibinfo {author} {\bibfnamefont {P.~J.}\ \bibnamefont
				{Steinhardt}},\ }\href {https://doi.org/10.1103/PhysRevLett.48.1220}
		{\bibfield  {journal} {\bibinfo  {journal} {Phys. Rev. Lett.}\ }\textbf
			{\bibinfo {volume} {48}},\ \bibinfo {pages} {1220} (\bibinfo {year}
			{1982})}\BibitemShut {NoStop}%
		\bibitem [{\citenamefont {Starobinsky}(1979)}]{Starobinsky:1979ty}%
		\BibitemOpen
		\bibfield  {author} {\bibinfo {author} {\bibfnamefont {A.~A.}\ \bibnamefont
				{Starobinsky}},\ }\href@noop {} {\bibfield  {journal} {\bibinfo  {journal}
				{JETP Lett.}\ }\textbf {\bibinfo {volume} {30}},\ \bibinfo {pages} {682}
			(\bibinfo {year} {1979})}\BibitemShut {NoStop}%
		\bibitem [{\citenamefont {Mukhanov}\ and\ \citenamefont
			{Chibisov}(1981)}]{Mukhanov:1981xt}%
		\BibitemOpen
		\bibfield  {author} {\bibinfo {author} {\bibfnamefont {V.~F.}\ \bibnamefont
				{Mukhanov}}\ and\ \bibinfo {author} {\bibfnamefont {G.~V.}\ \bibnamefont
				{Chibisov}},\ }\href@noop {} {\bibfield  {journal} {\bibinfo  {journal} {JETP
					Lett.}\ }\textbf {\bibinfo {volume} {33}},\ \bibinfo {pages} {532} (\bibinfo
			{year} {1981})}\BibitemShut {NoStop}%
		\bibitem [{\citenamefont {Hawking}(1982)}]{Hawking:1982cz}%
		\BibitemOpen
		\bibfield  {author} {\bibinfo {author} {\bibfnamefont {S.~W.}\ \bibnamefont
				{Hawking}},\ }\href {https://doi.org/10.1016/0370-2693(82)90373-2} {\bibfield
			{journal} {\bibinfo  {journal} {Phys. Lett. B}\ }\textbf {\bibinfo {volume}
				{115}},\ \bibinfo {pages} {295} (\bibinfo {year} {1982})}\BibitemShut
		{NoStop}%
		\bibitem [{\citenamefont {Guth}\ and\ \citenamefont {Pi}(1982)}]{Guth:1982ec}%
		\BibitemOpen
		\bibfield  {author} {\bibinfo {author} {\bibfnamefont {A.~H.}\ \bibnamefont
				{Guth}}\ and\ \bibinfo {author} {\bibfnamefont {S.~Y.}\ \bibnamefont {Pi}},\
		}\href {https://doi.org/10.1103/PhysRevLett.49.1110} {\bibfield  {journal}
			{\bibinfo  {journal} {Phys. Rev. Lett.}\ }\textbf {\bibinfo {volume} {49}},\
			\bibinfo {pages} {1110} (\bibinfo {year} {1982})}\BibitemShut {NoStop}%
		\bibitem [{\citenamefont {Starobinsky}(1982)}]{Starobinsky:1982ee}%
		\BibitemOpen
		\bibfield  {author} {\bibinfo {author} {\bibfnamefont {A.~A.}\ \bibnamefont
				{Starobinsky}},\ }\href {https://doi.org/10.1016/0370-2693(82)90541-X}
		{\bibfield  {journal} {\bibinfo  {journal} {Phys. Lett. B}\ }\textbf
			{\bibinfo {volume} {117}},\ \bibinfo {pages} {175} (\bibinfo {year}
			{1982})}\BibitemShut {NoStop}%
		\bibitem [{\citenamefont {Bardeen}\ \emph {et~al.}(1983)\citenamefont
			{Bardeen}, \citenamefont {Steinhardt},\ and\ \citenamefont
			{Turner}}]{Bardeen:1983qw}%
		\BibitemOpen
		\bibfield  {author} {\bibinfo {author} {\bibfnamefont {J.~M.}\ \bibnamefont
				{Bardeen}}, \bibinfo {author} {\bibfnamefont {P.~J.}\ \bibnamefont
				{Steinhardt}},\ and\ \bibinfo {author} {\bibfnamefont {M.~S.}\ \bibnamefont
				{Turner}},\ }\href {https://doi.org/10.1103/PhysRevD.28.679} {\bibfield
			{journal} {\bibinfo  {journal} {Phys. Rev. D}\ }\textbf {\bibinfo {volume}
				{28}},\ \bibinfo {pages} {679} (\bibinfo {year} {1983})}\BibitemShut
		{NoStop}%
		\bibitem [{\citenamefont {Sasaki}(1986)}]{Sasaki:1986hm}%
		\BibitemOpen
		\bibfield  {author} {\bibinfo {author} {\bibfnamefont {M.}~\bibnamefont
				{Sasaki}},\ }\href {https://doi.org/10.1143/PTP.76.1036} {\bibfield
			{journal} {\bibinfo  {journal} {Prog. Theor. Phys.}\ }\textbf {\bibinfo
				{volume} {76}},\ \bibinfo {pages} {1036} (\bibinfo {year}
			{1986})}\BibitemShut {NoStop}%
		\bibitem [{\citenamefont {Mukhanov}\ \emph {et~al.}(1992)\citenamefont
			{Mukhanov}, \citenamefont {Feldman},\ and\ \citenamefont
			{Brandenberger}}]{Mukhanov:1990me}%
		\BibitemOpen
		\bibfield  {author} {\bibinfo {author} {\bibfnamefont {V.~F.}\ \bibnamefont
				{Mukhanov}}, \bibinfo {author} {\bibfnamefont {H.~A.}\ \bibnamefont
				{Feldman}},\ and\ \bibinfo {author} {\bibfnamefont {R.~H.}\ \bibnamefont
				{Brandenberger}},\ }\href {https://doi.org/10.1016/0370-1573(92)90044-Z}
		{\bibfield  {journal} {\bibinfo  {journal} {Phys. Rept.}\ }\textbf {\bibinfo
				{volume} {215}},\ \bibinfo {pages} {203} (\bibinfo {year}
			{1992})}\BibitemShut {NoStop}%
		\bibitem [{\citenamefont {Lyth}\ and\ \citenamefont
			{Riotto}(1999)}]{Lyth:1998xn}%
		\BibitemOpen
		\bibfield  {author} {\bibinfo {author} {\bibfnamefont {D.~H.}\ \bibnamefont
				{Lyth}}\ and\ \bibinfo {author} {\bibfnamefont {A.}~\bibnamefont {Riotto}},\
		}\href {https://doi.org/10.1016/S0370-1573(98)00128-8} {\bibfield  {journal}
			{\bibinfo  {journal} {Phys. Rept.}\ }\textbf {\bibinfo {volume} {314}},\
			\bibinfo {pages} {1} (\bibinfo {year} {1999})},\ \Eprint
		{https://arxiv.org/abs/hep-ph/9807278} {arXiv:hep-ph/9807278} \BibitemShut
		{NoStop}%
		\bibitem [{\citenamefont {Linde}(2008)}]{Linde:2007fr}%
		\BibitemOpen
		\bibfield  {author} {\bibinfo {author} {\bibfnamefont {A.~D.}\ \bibnamefont
				{Linde}},\ }\href {https://doi.org/10.1007/978-3-540-74353-8_1} {\bibfield
			{journal} {\bibinfo  {journal} {Lect. Notes Phys.}\ }\textbf {\bibinfo
				{volume} {738}},\ \bibinfo {pages} {1} (\bibinfo {year} {2008})},\ \Eprint
		{https://arxiv.org/abs/0705.0164} {arXiv:0705.0164 [hep-th]} \BibitemShut
		{NoStop}%
		\bibitem [{\citenamefont {Bassett}\ \emph {et~al.}(2006)\citenamefont
			{Bassett}, \citenamefont {Tsujikawa},\ and\ \citenamefont
			{Wands}}]{Bassett:2005xm}%
		\BibitemOpen
		\bibfield  {author} {\bibinfo {author} {\bibfnamefont {B.~A.}\ \bibnamefont
				{Bassett}}, \bibinfo {author} {\bibfnamefont {S.}~\bibnamefont {Tsujikawa}},\
			and\ \bibinfo {author} {\bibfnamefont {D.}~\bibnamefont {Wands}},\ }\href
		{https://doi.org/10.1103/RevModPhys.78.537} {\bibfield  {journal} {\bibinfo
				{journal} {Rev. Mod. Phys.}\ }\textbf {\bibinfo {volume} {78}},\ \bibinfo
			{pages} {537} (\bibinfo {year} {2006})},\ \Eprint
		{https://arxiv.org/abs/astro-ph/0507632} {arXiv:astro-ph/0507632}
		\BibitemShut {NoStop}%
		\bibitem [{\citenamefont {Baumann}(2011)}]{Baumann:2009ds}%
		\BibitemOpen
		\bibfield  {author} {\bibinfo {author} {\bibfnamefont {D.}~\bibnamefont
				{Baumann}},\ }in\ \href {https://doi.org/10.1142/9789814327183_0010} {\emph
			{\bibinfo {booktitle} {{Theoretical Advanced Study Institute in Elementary
						Particle Physics}: {Physics of the Large and the Small}}}}\ (\bibinfo {year}
		{2011})\ pp.\ \bibinfo {pages} {523--686},\ \Eprint
		{https://arxiv.org/abs/0907.5424} {arXiv:0907.5424 [hep-th]} \BibitemShut
		{NoStop}%
		\bibitem [{\citenamefont {Mazumdar}\ and\ \citenamefont
			{Rocher}(2011)}]{Mazumdar:2010sa}%
		\BibitemOpen
		\bibfield  {author} {\bibinfo {author} {\bibfnamefont {A.}~\bibnamefont
				{Mazumdar}}\ and\ \bibinfo {author} {\bibfnamefont {J.}~\bibnamefont
				{Rocher}},\ }\href {https://doi.org/10.1016/j.physrep.2010.08.001} {\bibfield
			{journal} {\bibinfo  {journal} {Phys. Rept.}\ }\textbf {\bibinfo {volume}
				{497}},\ \bibinfo {pages} {85} (\bibinfo {year} {2011})},\ \Eprint
		{https://arxiv.org/abs/1001.0993} {arXiv:1001.0993 [hep-ph]} \BibitemShut
		{NoStop}%
		\bibitem [{\citenamefont {Martin}\ \emph
			{et~al.}(2014{\natexlab{a}})\citenamefont {Martin}, \citenamefont
			{Ringeval},\ and\ \citenamefont {Vennin}}]{Martin:2013tda}%
		\BibitemOpen
		\bibfield  {author} {\bibinfo {author} {\bibfnamefont {J.}~\bibnamefont
				{Martin}}, \bibinfo {author} {\bibfnamefont {C.}~\bibnamefont {Ringeval}},\
			and\ \bibinfo {author} {\bibfnamefont {V.}~\bibnamefont {Vennin}},\ }\href
		{https://doi.org/10.1016/j.dark.2024.101653} {\bibfield  {journal} {\bibinfo
				{journal} {Phys. Dark Univ.}\ }\textbf {\bibinfo {volume} {5-6}},\ \bibinfo
			{pages} {75} (\bibinfo {year} {2014}{\natexlab{a}})},\ \Eprint
		{https://arxiv.org/abs/1303.3787} {arXiv:1303.3787 [astro-ph.CO]}
		\BibitemShut {NoStop}%
		\bibitem [{\citenamefont {Martin}\ \emph
			{et~al.}(2014{\natexlab{b}})\citenamefont {Martin}, \citenamefont {Ringeval},
			\citenamefont {Trotta},\ and\ \citenamefont {Vennin}}]{Martin:2013nzq}%
		\BibitemOpen
		\bibfield  {author} {\bibinfo {author} {\bibfnamefont {J.}~\bibnamefont
				{Martin}}, \bibinfo {author} {\bibfnamefont {C.}~\bibnamefont {Ringeval}},
			\bibinfo {author} {\bibfnamefont {R.}~\bibnamefont {Trotta}},\ and\ \bibinfo
			{author} {\bibfnamefont {V.}~\bibnamefont {Vennin}},\ }\href
		{https://doi.org/10.1088/1475-7516/2014/03/039} {\bibfield  {journal}
			{\bibinfo  {journal} {JCAP}\ }\textbf {\bibinfo {volume} {03}},\ \bibinfo
			{pages} {039}},\ \Eprint {https://arxiv.org/abs/1312.3529} {arXiv:1312.3529
			[astro-ph.CO]} \BibitemShut {NoStop}%
		\bibitem [{\citenamefont {Chowdhury}\ \emph {et~al.}(2019)\citenamefont
			{Chowdhury}, \citenamefont {Martin}, \citenamefont {Ringeval},\ and\
			\citenamefont {Vennin}}]{Chowdhury:2019otk}%
		\BibitemOpen
		\bibfield  {author} {\bibinfo {author} {\bibfnamefont {D.}~\bibnamefont
				{Chowdhury}}, \bibinfo {author} {\bibfnamefont {J.}~\bibnamefont {Martin}},
			\bibinfo {author} {\bibfnamefont {C.}~\bibnamefont {Ringeval}},\ and\
			\bibinfo {author} {\bibfnamefont {V.}~\bibnamefont {Vennin}},\ }\href
		{https://doi.org/10.1103/PhysRevD.100.083537} {\bibfield  {journal} {\bibinfo
				{journal} {Phys. Rev. D}\ }\textbf {\bibinfo {volume} {100}},\ \bibinfo
			{pages} {083537} (\bibinfo {year} {2019})},\ \Eprint
		{https://arxiv.org/abs/1902.03951} {arXiv:1902.03951 [astro-ph.CO]}
		\BibitemShut {NoStop}%
		\bibitem [{\citenamefont {Martin}\ \emph
			{et~al.}(2024{\natexlab{a}})\citenamefont {Martin}, \citenamefont
			{Ringeval},\ and\ \citenamefont {Vennin}}]{Martin:2024qnn}%
		\BibitemOpen
		\bibfield  {author} {\bibinfo {author} {\bibfnamefont {J.}~\bibnamefont
				{Martin}}, \bibinfo {author} {\bibfnamefont {C.}~\bibnamefont {Ringeval}},\
			and\ \bibinfo {author} {\bibfnamefont {V.}~\bibnamefont {Vennin}},\ }\href
		{https://doi.org/10.1088/1475-7516/2024/07/087} {\bibfield  {journal}
			{\bibinfo  {journal} {JCAP}\ }\textbf {\bibinfo {volume} {07}},\ \bibinfo
			{pages} {087}},\ \Eprint {https://arxiv.org/abs/2404.10647} {arXiv:2404.10647
			[astro-ph.CO]} \BibitemShut {NoStop}%
		\bibitem [{\citenamefont {Bezrukov}\ and\ \citenamefont
			{Shaposhnikov}(2008)}]{Bezrukov:2007ep}%
		\BibitemOpen
		\bibfield  {author} {\bibinfo {author} {\bibfnamefont {F.~L.}\ \bibnamefont
				{Bezrukov}}\ and\ \bibinfo {author} {\bibfnamefont {M.}~\bibnamefont
				{Shaposhnikov}},\ }\href {https://doi.org/10.1016/j.physletb.2007.11.072}
		{\bibfield  {journal} {\bibinfo  {journal} {Phys. Lett. B}\ }\textbf
			{\bibinfo {volume} {659}},\ \bibinfo {pages} {703} (\bibinfo {year}
			{2008})},\ \Eprint {https://arxiv.org/abs/0710.3755} {arXiv:0710.3755
			[hep-th]} \BibitemShut {NoStop}%
		\bibitem [{\citenamefont {Kallosh}\ and\ \citenamefont
			{Linde}(2013)}]{Kallosh:2013hoa}%
		\BibitemOpen
		\bibfield  {author} {\bibinfo {author} {\bibfnamefont {R.}~\bibnamefont
				{Kallosh}}\ and\ \bibinfo {author} {\bibfnamefont {A.}~\bibnamefont
				{Linde}},\ }\href {https://doi.org/10.1088/1475-7516/2013/07/002} {\bibfield
			{journal} {\bibinfo  {journal} {JCAP}\ }\textbf {\bibinfo {volume} {07}},\
			\bibinfo {pages} {002}},\ \Eprint {https://arxiv.org/abs/1306.5220}
		{arXiv:1306.5220 [hep-th]} \BibitemShut {NoStop}%
		\bibitem [{\citenamefont {Kallosh}\ \emph {et~al.}(2013)\citenamefont
			{Kallosh}, \citenamefont {Linde},\ and\ \citenamefont
			{Roest}}]{Kallosh:2013yoa}%
		\BibitemOpen
		\bibfield  {author} {\bibinfo {author} {\bibfnamefont {R.}~\bibnamefont
				{Kallosh}}, \bibinfo {author} {\bibfnamefont {A.}~\bibnamefont {Linde}},\
			and\ \bibinfo {author} {\bibfnamefont {D.}~\bibnamefont {Roest}},\ }\href
		{https://doi.org/10.1007/JHEP11(2013)198} {\bibfield  {journal} {\bibinfo
				{journal} {JHEP}\ }\textbf {\bibinfo {volume} {11}},\ \bibinfo {pages}
			{198}},\ \Eprint {https://arxiv.org/abs/1311.0472} {arXiv:1311.0472 [hep-th]}
		\BibitemShut {NoStop}%
		\bibitem [{\citenamefont {Galante}\ \emph {et~al.}(2015)\citenamefont
			{Galante}, \citenamefont {Kallosh}, \citenamefont {Linde},\ and\
			\citenamefont {Roest}}]{Galante:2014ifa}%
		\BibitemOpen
		\bibfield  {author} {\bibinfo {author} {\bibfnamefont {M.}~\bibnamefont
				{Galante}}, \bibinfo {author} {\bibfnamefont {R.}~\bibnamefont {Kallosh}},
			\bibinfo {author} {\bibfnamefont {A.}~\bibnamefont {Linde}},\ and\ \bibinfo
			{author} {\bibfnamefont {D.}~\bibnamefont {Roest}},\ }\href
		{https://doi.org/10.1103/PhysRevLett.114.141302} {\bibfield  {journal}
			{\bibinfo  {journal} {Phys. Rev. Lett.}\ }\textbf {\bibinfo {volume} {114}},\
			\bibinfo {pages} {141302} (\bibinfo {year} {2015})},\ \Eprint
		{https://arxiv.org/abs/1412.3797} {arXiv:1412.3797 [hep-th]} \BibitemShut
		{NoStop}%
		\bibitem [{\citenamefont {Akrami}\ \emph {et~al.}(2020)\citenamefont {Akrami}
			\emph {et~al.}}]{Planck:2018jri}%
		\BibitemOpen
		\bibfield  {author} {\bibinfo {author} {\bibfnamefont {Y.}~\bibnamefont
				{Akrami}} \emph {et~al.} (\bibinfo {collaboration} {Planck}),\ }\href
		{https://doi.org/10.1051/0004-6361/201833887} {\bibfield  {journal} {\bibinfo
				{journal} {Astron. Astrophys.}\ }\textbf {\bibinfo {volume} {641}},\
			\bibinfo {pages} {A10} (\bibinfo {year} {2020})},\ \Eprint
		{https://arxiv.org/abs/1807.06211} {arXiv:1807.06211 [astro-ph.CO]}
		\BibitemShut {NoStop}%
		\bibitem [{\citenamefont {Louis}\ \emph {et~al.}(2025)\citenamefont {Louis}
			\emph {et~al.}}]{AtacamaCosmologyTelescope:2025blo}%
		\BibitemOpen
		\bibfield  {author} {\bibinfo {author} {\bibfnamefont {T.}~\bibnamefont
				{Louis}} \emph {et~al.} (\bibinfo {collaboration} {Atacama Cosmology
				Telescope}),\ }\href {https://doi.org/10.1088/1475-7516/2025/11/062}
		{\bibfield  {journal} {\bibinfo  {journal} {JCAP}\ }\textbf {\bibinfo
				{volume} {11}},\ \bibinfo {pages} {062}},\ \Eprint
		{https://arxiv.org/abs/2503.14452} {arXiv:2503.14452 [astro-ph.CO]}
		\BibitemShut {NoStop}%
		\bibitem [{\citenamefont {Liddle}\ and\ \citenamefont
			{Leach}(2003)}]{Liddle:2003as}%
		\BibitemOpen
		\bibfield  {author} {\bibinfo {author} {\bibfnamefont {A.~R.}\ \bibnamefont
				{Liddle}}\ and\ \bibinfo {author} {\bibfnamefont {S.~M.}\ \bibnamefont
				{Leach}},\ }\href {https://doi.org/10.1103/PhysRevD.68.103503} {\bibfield
			{journal} {\bibinfo  {journal} {Phys. Rev. D}\ }\textbf {\bibinfo {volume}
				{68}},\ \bibinfo {pages} {103503} (\bibinfo {year} {2003})},\ \Eprint
		{https://arxiv.org/abs/astro-ph/0305263} {arXiv:astro-ph/0305263}
		\BibitemShut {NoStop}%
		\bibitem [{\citenamefont {Dai}\ \emph {et~al.}(2014)\citenamefont {Dai},
			\citenamefont {Kamionkowski},\ and\ \citenamefont {Wang}}]{Dai:2014jja}%
		\BibitemOpen
		\bibfield  {author} {\bibinfo {author} {\bibfnamefont {L.}~\bibnamefont
				{Dai}}, \bibinfo {author} {\bibfnamefont {M.}~\bibnamefont {Kamionkowski}},\
			and\ \bibinfo {author} {\bibfnamefont {J.}~\bibnamefont {Wang}},\ }\href
		{https://doi.org/10.1103/PhysRevLett.113.041302} {\bibfield  {journal}
			{\bibinfo  {journal} {Phys. Rev. Lett.}\ }\textbf {\bibinfo {volume} {113}},\
			\bibinfo {pages} {041302} (\bibinfo {year} {2014})},\ \Eprint
		{https://arxiv.org/abs/1404.6704} {arXiv:1404.6704 [astro-ph.CO]}
		\BibitemShut {NoStop}%
		\bibitem [{\citenamefont {Cook}\ \emph {et~al.}(2015)\citenamefont {Cook},
			\citenamefont {Dimastrogiovanni}, \citenamefont {Easson},\ and\ \citenamefont
			{Krauss}}]{Cook:2015vqa}%
		\BibitemOpen
		\bibfield  {author} {\bibinfo {author} {\bibfnamefont {J.~L.}\ \bibnamefont
				{Cook}}, \bibinfo {author} {\bibfnamefont {E.}~\bibnamefont
				{Dimastrogiovanni}}, \bibinfo {author} {\bibfnamefont {D.~A.}\ \bibnamefont
				{Easson}},\ and\ \bibinfo {author} {\bibfnamefont {L.~M.}\ \bibnamefont
				{Krauss}},\ }\href {https://doi.org/10.1088/1475-7516/2015/04/047} {\bibfield
			{journal} {\bibinfo  {journal} {JCAP}\ }\textbf {\bibinfo {volume} {04}},\
			\bibinfo {pages} {047}},\ \Eprint {https://arxiv.org/abs/1502.04673}
		{arXiv:1502.04673 [astro-ph.CO]} \BibitemShut {NoStop}%
		\bibitem [{\citenamefont {Martin}\ \emph {et~al.}(2015)\citenamefont {Martin},
			\citenamefont {Ringeval},\ and\ \citenamefont {Vennin}}]{Martin:2014nya}%
		\BibitemOpen
		\bibfield  {author} {\bibinfo {author} {\bibfnamefont {J.}~\bibnamefont
				{Martin}}, \bibinfo {author} {\bibfnamefont {C.}~\bibnamefont {Ringeval}},\
			and\ \bibinfo {author} {\bibfnamefont {V.}~\bibnamefont {Vennin}},\ }\href
		{https://doi.org/10.1103/PhysRevLett.114.081303} {\bibfield  {journal}
			{\bibinfo  {journal} {Phys. Rev. Lett.}\ }\textbf {\bibinfo {volume} {114}},\
			\bibinfo {pages} {081303} (\bibinfo {year} {2015})},\ \Eprint
		{https://arxiv.org/abs/1410.7958} {arXiv:1410.7958 [astro-ph.CO]}
		\BibitemShut {NoStop}%
		\bibitem [{\citenamefont {Ade}\ \emph {et~al.}(2021)\citenamefont {Ade} \emph
			{et~al.}}]{BICEP:2021xfz}%
		\BibitemOpen
		\bibfield  {author} {\bibinfo {author} {\bibfnamefont {P.~A.~R.}\
				\bibnamefont {Ade}} \emph {et~al.} (\bibinfo {collaboration} {BICEP, Keck}),\
		}\href {https://doi.org/10.1103/PhysRevLett.127.151301} {\bibfield  {journal}
			{\bibinfo  {journal} {Phys. Rev. Lett.}\ }\textbf {\bibinfo {volume} {127}},\
			\bibinfo {pages} {151301} (\bibinfo {year} {2021})},\ \Eprint
		{https://arxiv.org/abs/2110.00483} {arXiv:2110.00483 [astro-ph.CO]}
		\BibitemShut {NoStop}%
		\bibitem [{\citenamefont {Tristram}\ \emph {et~al.}(2022)\citenamefont
			{Tristram} \emph {et~al.}}]{Tristram:2021tvh}%
		\BibitemOpen
		\bibfield  {author} {\bibinfo {author} {\bibfnamefont {M.}~\bibnamefont
				{Tristram}} \emph {et~al.},\ }\href
		{https://doi.org/10.1103/PhysRevD.105.083524} {\bibfield  {journal} {\bibinfo
				{journal} {Phys. Rev. D}\ }\textbf {\bibinfo {volume} {105}},\ \bibinfo
			{pages} {083524} (\bibinfo {year} {2022})},\ \Eprint
		{https://arxiv.org/abs/2112.07961} {arXiv:2112.07961 [astro-ph.CO]}
		\BibitemShut {NoStop}%
		\bibitem [{\citenamefont {Calabrese}\ \emph {et~al.}(2025)\citenamefont
			{Calabrese} \emph {et~al.}}]{AtacamaCosmologyTelescope:2025nti}%
		\BibitemOpen
		\bibfield  {author} {\bibinfo {author} {\bibfnamefont {E.}~\bibnamefont
				{Calabrese}} \emph {et~al.} (\bibinfo {collaboration} {Atacama Cosmology
				Telescope}),\ }\href {https://doi.org/10.1088/1475-7516/2025/11/063}
		{\bibfield  {journal} {\bibinfo  {journal} {JCAP}\ }\textbf {\bibinfo
				{volume} {11}},\ \bibinfo {pages} {063}},\ \Eprint
		{https://arxiv.org/abs/2503.14454} {arXiv:2503.14454 [astro-ph.CO]}
		\BibitemShut {NoStop}%
		\bibitem [{\citenamefont {Balkenhol}\ \emph {et~al.}(2025)\citenamefont
			{Balkenhol} \emph {et~al.}}]{Balkenhol:2025wms}%
		\BibitemOpen
		\bibfield  {author} {\bibinfo {author} {\bibfnamefont {L.}~\bibnamefont
				{Balkenhol}} \emph {et~al.}\ }\href {https://doi.org/10.33232/001c.164435}
		{10.33232/001c.164435} (\bibinfo {year} {2025}),\ \Eprint
		{https://arxiv.org/abs/2512.10613} {arXiv:2512.10613 [astro-ph.CO]}
		\BibitemShut {NoStop}%
		\bibitem [{\citenamefont {Abdul~Karim}\ \emph {et~al.}(2025)\citenamefont
			{Abdul~Karim} \emph {et~al.}}]{DESI:2025zgx}%
		\BibitemOpen
		\bibfield  {author} {\bibinfo {author} {\bibfnamefont {M.}~\bibnamefont
				{Abdul~Karim}} \emph {et~al.} (\bibinfo {collaboration} {DESI}),\ }\href
		{https://doi.org/10.1103/tr6y-kpc6} {\bibfield  {journal} {\bibinfo
				{journal} {Phys. Rev. D}\ }\textbf {\bibinfo {volume} {112}},\ \bibinfo
			{pages} {083515} (\bibinfo {year} {2025})},\ \Eprint
		{https://arxiv.org/abs/2503.14738} {arXiv:2503.14738 [astro-ph.CO]}
		\BibitemShut {NoStop}%
		\bibitem [{\citenamefont {Camphuis}\ \emph {et~al.}(2026)\citenamefont
			{Camphuis} \emph {et~al.}}]{Camphuis:2025SPT}%
		\BibitemOpen
		\bibfield  {author} {\bibinfo {author} {\bibfnamefont {E.}~\bibnamefont
				{Camphuis}} \emph {et~al.} (\bibinfo {collaboration} {SPT-3G}),\ }\href
		{https://doi.org/10.1103/7wt3-9v2y} {\bibfield  {journal} {\bibinfo
				{journal} {Phys. Rev. D}\ }\textbf {\bibinfo {volume} {113}},\ \bibinfo
			{pages} {083504} (\bibinfo {year} {2026})},\ \Eprint
		{https://arxiv.org/abs/2506.20707} {arXiv:2506.20707 [astro-ph.CO]}
		\BibitemShut {NoStop}%
		\bibitem [{\citenamefont {McDonough}\ and\ \citenamefont
			{Ferreira}(2026)}]{McDonough:2025lzo}%
		\BibitemOpen
		\bibfield  {author} {\bibinfo {author} {\bibfnamefont {E.}~\bibnamefont
				{McDonough}}\ and\ \bibinfo {author} {\bibfnamefont {E.~G.~M.}\ \bibnamefont
				{Ferreira}},\ }\href {https://doi.org/10.1103/9fjv-tl3l} {\bibfield
			{journal} {\bibinfo  {journal} {Phys. Rev. D}\ }\textbf {\bibinfo {volume}
				{114}},\ \bibinfo {pages} {023559} (\bibinfo {year} {2026})},\ \Eprint
		{https://arxiv.org/abs/2512.05108} {arXiv:2512.05108 [astro-ph.CO]}
		\BibitemShut {NoStop}%
		\bibitem [{\citenamefont {Ellis}\ \emph {et~al.}(2026)\citenamefont {Ellis},
			\citenamefont {Garcia}, \citenamefont {Olive},\ and\ \citenamefont
			{Verner}}]{Ellis:2025zrf}%
		\BibitemOpen
		\bibfield  {author} {\bibinfo {author} {\bibfnamefont {J.}~\bibnamefont
				{Ellis}}, \bibinfo {author} {\bibfnamefont {M.~A.~G.}\ \bibnamefont
				{Garcia}}, \bibinfo {author} {\bibfnamefont {K.~A.}\ \bibnamefont {Olive}},\
			and\ \bibinfo {author} {\bibfnamefont {S.}~\bibnamefont {Verner}},\ }\href
		{https://doi.org/10.1103/d35r-7bn8} {\bibfield  {journal} {\bibinfo
				{journal} {Phys. Rev. D}\ }\textbf {\bibinfo {volume} {113}},\ \bibinfo
			{pages} {063571} (\bibinfo {year} {2026})},\ \Eprint
		{https://arxiv.org/abs/2510.18656} {arXiv:2510.18656 [hep-ph]} \BibitemShut
		{NoStop}%
		\bibitem [{\citenamefont {Bezerra-Sobrinho}\ and\ \citenamefont
			{Medeiros}(2026)}]{Bezerra-Sobrinho:2025gfg}%
		\BibitemOpen
		\bibfield  {author} {\bibinfo {author} {\bibfnamefont {J.}~\bibnamefont
				{Bezerra-Sobrinho}}\ and\ \bibinfo {author} {\bibfnamefont {L.~G.}\
				\bibnamefont {Medeiros}},\ }\href
		{https://doi.org/10.1140/epjc/s10052-026-15686-0} {\bibfield  {journal}
			{\bibinfo  {journal} {Eur. Phys. J. C}\ }\textbf {\bibinfo {volume} {86}},\
			\bibinfo {pages} {416} (\bibinfo {year} {2026})},\ \Eprint
		{https://arxiv.org/abs/2511.06640} {arXiv:2511.06640 [astro-ph.CO]}
		\BibitemShut {NoStop}%
		\bibitem [{\citenamefont {Kallosh}\ \emph {et~al.}(2019)\citenamefont
			{Kallosh}, \citenamefont {Linde},\ and\ \citenamefont
			{Yamada}}]{Kallosh:2018zsi}%
		\BibitemOpen
		\bibfield  {author} {\bibinfo {author} {\bibfnamefont {R.}~\bibnamefont
				{Kallosh}}, \bibinfo {author} {\bibfnamefont {A.}~\bibnamefont {Linde}},\
			and\ \bibinfo {author} {\bibfnamefont {Y.}~\bibnamefont {Yamada}},\ }\href
		{https://doi.org/10.1007/JHEP01(2019)008} {\bibfield  {journal} {\bibinfo
				{journal} {JHEP}\ }\textbf {\bibinfo {volume} {01}},\ \bibinfo {pages}
			{008}},\ \Eprint {https://arxiv.org/abs/1811.01023} {arXiv:1811.01023
			[hep-th]} \BibitemShut {NoStop}%
		\bibitem [{\citenamefont {Kallosh}\ and\ \citenamefont
			{Linde}(2022)}]{Kallosh:2022feu}%
		\BibitemOpen
		\bibfield  {author} {\bibinfo {author} {\bibfnamefont {R.}~\bibnamefont
				{Kallosh}}\ and\ \bibinfo {author} {\bibfnamefont {A.}~\bibnamefont
				{Linde}},\ }\href {https://doi.org/10.1088/1475-7516/2022/04/017} {\bibfield
			{journal} {\bibinfo  {journal} {JCAP}\ }\textbf {\bibinfo {volume}
				{04}}\bibfield  {number} {\bibinfo  {number} { (04)},\ \bibinfo {pages}
				{017}},\ }\Eprint {https://arxiv.org/abs/2202.06492} {arXiv:2202.06492
			[astro-ph.CO]} \BibitemShut {NoStop}%
		\bibitem [{\citenamefont {Kallosh}\ and\ \citenamefont
			{Linde}(2025)}]{Kallosh:2025ijd}%
		\BibitemOpen
		\bibfield  {author} {\bibinfo {author} {\bibfnamefont {R.}~\bibnamefont
				{Kallosh}}\ and\ \bibinfo {author} {\bibfnamefont {A.}~\bibnamefont
				{Linde}},\ }\href {https://doi.org/10.1007/s10714-025-03470-6} {\bibfield
			{journal} {\bibinfo  {journal} {Gen. Rel. Grav.}\ }\textbf {\bibinfo {volume}
				{57}},\ \bibinfo {pages} {135} (\bibinfo {year} {2025})},\ \Eprint
		{https://arxiv.org/abs/2505.13646} {arXiv:2505.13646 [hep-th]} \BibitemShut
		{NoStop}%
		\bibitem [{\citenamefont {Yi}\ \emph {et~al.}(2025)\citenamefont {Yi},
			\citenamefont {Wang}, \citenamefont {Gao},\ and\ \citenamefont
			{Gong}}]{Yi:2025dms}%
		\BibitemOpen
		\bibfield  {author} {\bibinfo {author} {\bibfnamefont {Z.}~\bibnamefont
				{Yi}}, \bibinfo {author} {\bibfnamefont {X.}~\bibnamefont {Wang}}, \bibinfo
			{author} {\bibfnamefont {Q.}~\bibnamefont {Gao}},\ and\ \bibinfo {author}
			{\bibfnamefont {Y.}~\bibnamefont {Gong}},\ }\href
		{https://doi.org/10.1016/j.physletb.2025.140002} {\bibfield  {journal}
			{\bibinfo  {journal} {Phys. Lett. B}\ }\textbf {\bibinfo {volume} {871}},\
			\bibinfo {pages} {140002} (\bibinfo {year} {2025})},\ \Eprint
		{https://arxiv.org/abs/2505.10268} {arXiv:2505.10268 [astro-ph.CO]}
		\BibitemShut {NoStop}%
		\bibitem [{\citenamefont {Kallosh}\ and\ \citenamefont
			{Linde}(2026{\natexlab{a}})}]{Kallosh:2025sji}%
		\BibitemOpen
		\bibfield  {author} {\bibinfo {author} {\bibfnamefont {R.}~\bibnamefont
				{Kallosh}}\ and\ \bibinfo {author} {\bibfnamefont {A.}~\bibnamefont
				{Linde}},\ }\href {https://doi.org/10.1088/1475-7516/2026/04/075} {\bibfield
			{journal} {\bibinfo  {journal} {JCAP}\ }\textbf {\bibinfo {volume} {04}},\
			\bibinfo {pages} {075}},\ \Eprint {https://arxiv.org/abs/2512.02969}
		{arXiv:2512.02969 [hep-th]} \BibitemShut {NoStop}%
		\bibitem [{\citenamefont {Kallosh}\ and\ \citenamefont
			{Linde}(2026{\natexlab{b}})}]{Kallosh:2026qrc}%
		\BibitemOpen
		\bibfield  {author} {\bibinfo {author} {\bibfnamefont {R.}~\bibnamefont
				{Kallosh}}\ and\ \bibinfo {author} {\bibfnamefont {A.}~\bibnamefont
				{Linde}},\ }\href {https://doi.org/10.1088/1475-7516/2026/09/027} {\bibfield
			{journal} {\bibinfo  {journal} {JCAP}\ }\textbf {\bibinfo {volume} {09}},\
			\bibinfo {pages} {027}},\ \Eprint {https://arxiv.org/abs/2605.04415}
		{arXiv:2605.04415 [hep-th]} \BibitemShut {NoStop}%
		\bibitem [{\citenamefont {Kallosh}\ and\ \citenamefont
			{Linde}(2026{\natexlab{c}})}]{Kallosh:2026tke}%
		\BibitemOpen
		\bibfield  {author} {\bibinfo {author} {\bibfnamefont {R.}~\bibnamefont
				{Kallosh}}\ and\ \bibinfo {author} {\bibfnamefont {A.}~\bibnamefont
				{Linde}},\ }\href {https://doi.org/10.1088/1475-7516/2026/10/058} {\bibfield
			{journal} {\bibinfo  {journal} {JCAP}\ }\textbf {\bibinfo {volume} {10}},\
			\bibinfo {pages} {058}},\ \Eprint {https://arxiv.org/abs/2607.07684}
		{arXiv:2607.07684 [hep-th]} \BibitemShut {NoStop}%
		\bibitem [{\citenamefont {Dioguardi}\ \emph {et~al.}(2025)\citenamefont
			{Dioguardi}, \citenamefont {Iovino},\ and\ \citenamefont
			{Racioppi}}]{Dioguardi:2025vci}%
		\BibitemOpen
		\bibfield  {author} {\bibinfo {author} {\bibfnamefont {C.}~\bibnamefont
				{Dioguardi}}, \bibinfo {author} {\bibfnamefont {A.~J.}\ \bibnamefont
				{Iovino}},\ and\ \bibinfo {author} {\bibfnamefont {A.}~\bibnamefont
				{Racioppi}},\ }\href {https://doi.org/10.1016/j.physletb.2025.139664}
		{\bibfield  {journal} {\bibinfo  {journal} {Phys. Lett. B}\ }\textbf
			{\bibinfo {volume} {868}},\ \bibinfo {pages} {139664} (\bibinfo {year}
			{2025})},\ \Eprint {https://arxiv.org/abs/2504.02809} {arXiv:2504.02809
			[gr-qc]} \BibitemShut {NoStop}%
		\bibitem [{\citenamefont {Pallis}(2025)}]{Pallis:2025gii}%
		\BibitemOpen
		\bibfield  {author} {\bibinfo {author} {\bibfnamefont {C.}~\bibnamefont
				{Pallis}},\ }\href {https://doi.org/10.1088/1475-7516/2025/09/061} {\bibfield
			{journal} {\bibinfo  {journal} {JCAP}\ }\textbf {\bibinfo {volume} {09}},\
			\bibinfo {pages} {061}},\ \Eprint {https://arxiv.org/abs/2507.02219}
		{arXiv:2507.02219 [hep-ph]} \BibitemShut {NoStop}%
		\bibitem [{\citenamefont {Haque}\ and\ \citenamefont
			{Maity}(2026)}]{Haque:2025uga}%
		\BibitemOpen
		\bibfield  {author} {\bibinfo {author} {\bibfnamefont {M.~R.}\ \bibnamefont
				{Haque}}\ and\ \bibinfo {author} {\bibfnamefont {D.}~\bibnamefont {Maity}},\
		}\href {https://doi.org/10.1016/j.physletb.2026.140187} {\bibfield  {journal}
			{\bibinfo  {journal} {Phys. Lett. B}\ }\textbf {\bibinfo {volume} {873}},\
			\bibinfo {pages} {140187} (\bibinfo {year} {2026})},\ \Eprint
		{https://arxiv.org/abs/2505.18267} {arXiv:2505.18267 [astro-ph.CO]}
		\BibitemShut {NoStop}%
		\bibitem [{\citenamefont {Pal}(2025)}]{Pal:2025ewf}%
		\BibitemOpen
		\bibfield  {author} {\bibinfo {author} {\bibfnamefont {B.~K.}\ \bibnamefont
				{Pal}},\ }\href {https://doi.org/10.1140/epjc/s10052-025-15087-9} {\bibfield
			{journal} {\bibinfo  {journal} {Eur. Phys. J. C}\ }\textbf {\bibinfo {volume}
				{85}},\ \bibinfo {pages} {1379} (\bibinfo {year} {2025})},\ \Eprint
		{https://arxiv.org/abs/2506.20744} {arXiv:2506.20744 [astro-ph.CO]}
		\BibitemShut {NoStop}%
		\bibitem [{\citenamefont {Shobcha}\ \emph {et~al.}(2026)\citenamefont
			{Shobcha}, \citenamefont {Sidik~Risdianto},\ and\ \citenamefont
			{Budhi}}]{Shobcha:2026mpc}%
		\BibitemOpen
		\bibfield  {author} {\bibinfo {author} {\bibfnamefont {N.}~\bibnamefont
				{Shobcha}}, \bibinfo {author} {\bibfnamefont {N.}~\bibnamefont
				{Sidik~Risdianto}},\ and\ \bibinfo {author} {\bibfnamefont {R.~H.~S.}\
				\bibnamefont {Budhi}},\ }\href@noop {} {\  (\bibinfo {year} {2026})},\
		\Eprint {https://arxiv.org/abs/2606.24131} {arXiv:2606.24131 [astro-ph.CO]}
		\BibitemShut {NoStop}%
		\bibitem [{\citenamefont {Haque}\ \emph {et~al.}(2025)\citenamefont {Haque},
			\citenamefont {Pal},\ and\ \citenamefont {Paul}}]{Haque:2025uis}%
		\BibitemOpen
		\bibfield  {author} {\bibinfo {author} {\bibfnamefont {M.~R.}\ \bibnamefont
				{Haque}}, \bibinfo {author} {\bibfnamefont {S.}~\bibnamefont {Pal}},\ and\
			\bibinfo {author} {\bibfnamefont {D.}~\bibnamefont {Paul}},\ }\href
		{https://doi.org/10.1016/j.physletb.2025.139852} {\bibfield  {journal}
			{\bibinfo  {journal} {Phys. Lett. B}\ }\textbf {\bibinfo {volume} {869}},\
			\bibinfo {pages} {139852} (\bibinfo {year} {2025})},\ \Eprint
		{https://arxiv.org/abs/2505.04615} {arXiv:2505.04615 [astro-ph.CO]}
		\BibitemShut {NoStop}%
		\bibitem [{\citenamefont {Gialamas}\ \emph
			{et~al.}(2025{\natexlab{a}})\citenamefont {Gialamas}, \citenamefont {Karam},
			\citenamefont {Racioppi},\ and\ \citenamefont {Raidal}}]{Gialamas:2025kef}%
		\BibitemOpen
		\bibfield  {author} {\bibinfo {author} {\bibfnamefont {I.~D.}\ \bibnamefont
				{Gialamas}}, \bibinfo {author} {\bibfnamefont {A.}~\bibnamefont {Karam}},
			\bibinfo {author} {\bibfnamefont {A.}~\bibnamefont {Racioppi}},\ and\
			\bibinfo {author} {\bibfnamefont {M.}~\bibnamefont {Raidal}},\ }\href
		{https://doi.org/10.1103/6fpc-67s1} {\bibfield  {journal} {\bibinfo
				{journal} {Phys. Rev. D}\ }\textbf {\bibinfo {volume} {112}},\ \bibinfo
			{pages} {103544} (\bibinfo {year} {2025}{\natexlab{a}})},\ \Eprint
		{https://arxiv.org/abs/2504.06002} {arXiv:2504.06002 [astro-ph.CO]}
		\BibitemShut {NoStop}%
		\bibitem [{\citenamefont {Wolf}(2026)}]{Wolf:2025ecy}%
		\BibitemOpen
		\bibfield  {author} {\bibinfo {author} {\bibfnamefont {W.~J.}\ \bibnamefont
				{Wolf}},\ }\href {https://doi.org/10.1088/1475-7516/2026/02/088} {\bibfield
			{journal} {\bibinfo  {journal} {JCAP}\ }\textbf {\bibinfo {volume} {02}},\
			\bibinfo {pages} {088}},\ \Eprint {https://arxiv.org/abs/2506.12436}
		{arXiv:2506.12436 [astro-ph.CO]} \BibitemShut {NoStop}%
		\bibitem [{\citenamefont {Ellis}\ \emph {et~al.}(2025)\citenamefont {Ellis},
			\citenamefont {Gherghetta}, \citenamefont {Kaneta}, \citenamefont {Ke},\ and\
			\citenamefont {Olive}}]{Ellis:2025bzi}%
		\BibitemOpen
		\bibfield  {author} {\bibinfo {author} {\bibfnamefont {J.}~\bibnamefont
				{Ellis}}, \bibinfo {author} {\bibfnamefont {T.}~\bibnamefont {Gherghetta}},
			\bibinfo {author} {\bibfnamefont {K.}~\bibnamefont {Kaneta}}, \bibinfo
			{author} {\bibfnamefont {W.}~\bibnamefont {Ke}},\ and\ \bibinfo {author}
			{\bibfnamefont {K.~A.}\ \bibnamefont {Olive}},\ }\href
		{https://doi.org/10.1103/8cx9-c642} {\bibfield  {journal} {\bibinfo
				{journal} {Phys. Rev. D}\ }\textbf {\bibinfo {volume} {112}},\ \bibinfo
			{pages} {123530} (\bibinfo {year} {2025})},\ \Eprint
		{https://arxiv.org/abs/2510.15137} {arXiv:2510.15137 [hep-ph]} \BibitemShut
		{NoStop}%
		\bibitem [{\citenamefont {Han}\ \emph {et~al.}(2026)\citenamefont {Han},
			\citenamefont {Lee},\ and\ \citenamefont {Song}}]{Han:2025cwk}%
		\BibitemOpen
		\bibfield  {author} {\bibinfo {author} {\bibfnamefont {J.}~\bibnamefont
				{Han}}, \bibinfo {author} {\bibfnamefont {H.~M.}\ \bibnamefont {Lee}},\ and\
			\bibinfo {author} {\bibfnamefont {J.-H.}\ \bibnamefont {Song}},\ }\href
		{https://doi.org/10.1007/JHEP05(2026)272} {\bibfield  {journal} {\bibinfo
				{journal} {JHEP}\ }\textbf {\bibinfo {volume} {05}},\ \bibinfo {pages}
			{272}},\ \Eprint {https://arxiv.org/abs/2506.21189} {arXiv:2506.21189
			[hep-ph]} \BibitemShut {NoStop}%
		\bibitem [{\citenamefont {Ahmed}\ and\ \citenamefont
			{Rehman}(2025)}]{Ahmed:2025rrg}%
		\BibitemOpen
		\bibfield  {author} {\bibinfo {author} {\bibfnamefont {W.}~\bibnamefont
				{Ahmed}}\ and\ \bibinfo {author} {\bibfnamefont {M.~U.}\ \bibnamefont
				{Rehman}},\ }\href {https://doi.org/10.1103/7qhl-bskx} {\bibfield  {journal}
			{\bibinfo  {journal} {Phys. Rev. D}\ }\textbf {\bibinfo {volume} {112}},\
			\bibinfo {pages} {063519} (\bibinfo {year} {2025})},\ \Eprint
		{https://arxiv.org/abs/2506.18077} {arXiv:2506.18077 [astro-ph.CO]}
		\BibitemShut {NoStop}%
		\bibitem [{\citenamefont {Addazi}\ \emph {et~al.}(2025)\citenamefont {Addazi},
			\citenamefont {Aldabergenov},\ and\ \citenamefont {Ketov}}]{Addazi:2025qra}%
		\BibitemOpen
		\bibfield  {author} {\bibinfo {author} {\bibfnamefont {A.}~\bibnamefont
				{Addazi}}, \bibinfo {author} {\bibfnamefont {Y.}~\bibnamefont
				{Aldabergenov}},\ and\ \bibinfo {author} {\bibfnamefont {S.~V.}\ \bibnamefont
				{Ketov}},\ }\href {https://doi.org/10.1016/j.physletb.2025.139883} {\bibfield
			{journal} {\bibinfo  {journal} {Phys. Lett. B}\ }\textbf {\bibinfo {volume}
				{869}},\ \bibinfo {pages} {139883} (\bibinfo {year} {2025})},\ \Eprint
		{https://arxiv.org/abs/2505.10305} {arXiv:2505.10305 [gr-qc]} \BibitemShut
		{NoStop}%
		\bibitem [{\citenamefont {Modak}(2025)}]{Modak:2025bjv}%
		\BibitemOpen
		\bibfield  {author} {\bibinfo {author} {\bibfnamefont {T.}~\bibnamefont
				{Modak}},\ }\href {https://doi.org/10.1103/srpt-jd6s} {\bibfield  {journal}
			{\bibinfo  {journal} {Phys. Rev. D}\ }\textbf {\bibinfo {volume} {112}},\
			\bibinfo {pages} {115006} (\bibinfo {year} {2025})},\ \Eprint
		{https://arxiv.org/abs/2509.02979} {arXiv:2509.02979 [hep-ph]} \BibitemShut
		{NoStop}%
		\bibitem [{\citenamefont {Bianchi}\ and\ \citenamefont
			{Gamonal}(2025)}]{Bianchi:2025tyl}%
		\BibitemOpen
		\bibfield  {author} {\bibinfo {author} {\bibfnamefont {E.}~\bibnamefont
				{Bianchi}}\ and\ \bibinfo {author} {\bibfnamefont {M.}~\bibnamefont
				{Gamonal}},\ }\href {https://doi.org/10.1103/vyls-33np} {\bibfield  {journal}
			{\bibinfo  {journal} {Phys. Rev. D}\ }\textbf {\bibinfo {volume} {112}},\
			\bibinfo {pages} {124006} (\bibinfo {year} {2025})},\ \Eprint
		{https://arxiv.org/abs/2506.10081} {arXiv:2506.10081 [gr-qc]} \BibitemShut
		{NoStop}%
		\bibitem [{\citenamefont {Gialamas}\ \emph
			{et~al.}(2025{\natexlab{b}})\citenamefont {Gialamas}, \citenamefont
			{Katsoulas},\ and\ \citenamefont {Tamvakis}}]{Gialamas:2025ofz}%
		\BibitemOpen
		\bibfield  {author} {\bibinfo {author} {\bibfnamefont {I.~D.}\ \bibnamefont
				{Gialamas}}, \bibinfo {author} {\bibfnamefont {T.}~\bibnamefont
				{Katsoulas}},\ and\ \bibinfo {author} {\bibfnamefont {K.}~\bibnamefont
				{Tamvakis}},\ }\href {https://doi.org/10.1088/1475-7516/2025/09/060}
		{\bibfield  {journal} {\bibinfo  {journal} {JCAP}\ }\textbf {\bibinfo
				{volume} {09}},\ \bibinfo {pages} {060}},\ \Eprint
		{https://arxiv.org/abs/2505.03608} {arXiv:2505.03608 [gr-qc]} \BibitemShut
		{NoStop}%
		\bibitem [{\citenamefont {Gao}\ \emph {et~al.}(2025)\citenamefont {Gao},
			\citenamefont {Gong}, \citenamefont {Yi},\ and\ \citenamefont
			{Zhang}}]{Gao:2025onc}%
		\BibitemOpen
		\bibfield  {author} {\bibinfo {author} {\bibfnamefont {Q.}~\bibnamefont
				{Gao}}, \bibinfo {author} {\bibfnamefont {Y.}~\bibnamefont {Gong}}, \bibinfo
			{author} {\bibfnamefont {Z.}~\bibnamefont {Yi}},\ and\ \bibinfo {author}
			{\bibfnamefont {F.}~\bibnamefont {Zhang}},\ }\href
		{https://doi.org/10.1016/j.dark.2025.102106} {\bibfield  {journal} {\bibinfo
				{journal} {Phys. Dark Univ.}\ }\textbf {\bibinfo {volume} {50}},\ \bibinfo
			{pages} {102106} (\bibinfo {year} {2025})},\ \Eprint
		{https://arxiv.org/abs/2504.15218} {arXiv:2504.15218 [astro-ph.CO]}
		\BibitemShut {NoStop}%
		\bibitem [{\citenamefont {Dioguardi}\ and\ \citenamefont
			{Karam}(2025)}]{Dioguardi:2025mpp}%
		\BibitemOpen
		\bibfield  {author} {\bibinfo {author} {\bibfnamefont {C.}~\bibnamefont
				{Dioguardi}}\ and\ \bibinfo {author} {\bibfnamefont {A.}~\bibnamefont
				{Karam}},\ }\href {https://doi.org/10.1103/23b3-9d7q} {\bibfield  {journal}
			{\bibinfo  {journal} {Phys. Rev. D}\ }\textbf {\bibinfo {volume} {111}},\
			\bibinfo {pages} {123521} (\bibinfo {year} {2025})},\ \Eprint
		{https://arxiv.org/abs/2504.12937} {arXiv:2504.12937 [gr-qc]} \BibitemShut
		{NoStop}%
		\bibitem [{\citenamefont {McDonald}(2025)}]{McDonald:2025tfp}%
		\BibitemOpen
		\bibfield  {author} {\bibinfo {author} {\bibfnamefont {J.}~\bibnamefont
				{McDonald}},\ }\href {https://doi.org/10.1103/k3r6-klxs} {\bibfield
			{journal} {\bibinfo  {journal} {Phys. Rev. D}\ }\textbf {\bibinfo {volume}
				{112}},\ \bibinfo {pages} {123525} (\bibinfo {year} {2025})},\ \Eprint
		{https://arxiv.org/abs/2506.12916} {arXiv:2506.12916 [hep-ph]} \BibitemShut
		{NoStop}%
		\bibitem [{\citenamefont {Yuennan}\ \emph {et~al.}(2026)\citenamefont
			{Yuennan}, \citenamefont {Eadkhong}, \citenamefont {Atamurotov},\ and\
			\citenamefont {Channuie}}]{Yuennan:2025mlg}%
		\BibitemOpen
		\bibfield  {author} {\bibinfo {author} {\bibfnamefont {J.}~\bibnamefont
				{Yuennan}}, \bibinfo {author} {\bibfnamefont {T.}~\bibnamefont {Eadkhong}},
			\bibinfo {author} {\bibfnamefont {F.}~\bibnamefont {Atamurotov}},\ and\
			\bibinfo {author} {\bibfnamefont {P.}~\bibnamefont {Channuie}},\ }\href
		{https://doi.org/10.1016/j.dark.2026.102282} {\bibfield  {journal} {\bibinfo
				{journal} {Phys. Dark Univ.}\ }\textbf {\bibinfo {volume} {52}},\ \bibinfo
			{pages} {102282} (\bibinfo {year} {2026})},\ \Eprint
		{https://arxiv.org/abs/2511.17216} {arXiv:2511.17216 [astro-ph.CO]}
		\BibitemShut {NoStop}%
		\bibitem [{\citenamefont {Yogesh}\ \emph {et~al.}(2025)\citenamefont {Yogesh},
			\citenamefont {Mohammadi}, \citenamefont {Wu},\ and\ \citenamefont
			{Zhu}}]{Yogesh:2025wak}%
		\BibitemOpen
		\bibfield  {author} {\bibinfo {author} {\bibnamefont {Yogesh}}, \bibinfo
			{author} {\bibfnamefont {A.}~\bibnamefont {Mohammadi}}, \bibinfo {author}
			{\bibfnamefont {Q.}~\bibnamefont {Wu}},\ and\ \bibinfo {author}
			{\bibfnamefont {T.}~\bibnamefont {Zhu}},\ }\href
		{https://doi.org/10.1088/1475-7516/2025/10/010} {\bibfield  {journal}
			{\bibinfo  {journal} {JCAP}\ }\textbf {\bibinfo {volume} {10}},\ \bibinfo
			{pages} {010}},\ \Eprint {https://arxiv.org/abs/2505.05363} {arXiv:2505.05363
			[astro-ph.CO]} \BibitemShut {NoStop}%
		\bibitem [{\citenamefont {Odintsov}\ and\ \citenamefont
			{Oikonomou}(2025)}]{Odintsov:2025wai}%
		\BibitemOpen
		\bibfield  {author} {\bibinfo {author} {\bibfnamefont {S.~D.}\ \bibnamefont
				{Odintsov}}\ and\ \bibinfo {author} {\bibfnamefont {V.~K.}\ \bibnamefont
				{Oikonomou}},\ }\href {https://doi.org/10.1016/j.physletb.2025.139779}
		{\bibfield  {journal} {\bibinfo  {journal} {Phys. Lett. B}\ }\textbf
			{\bibinfo {volume} {868}},\ \bibinfo {pages} {139779} (\bibinfo {year}
			{2025})},\ \Eprint {https://arxiv.org/abs/2506.08193} {arXiv:2506.08193
			[gr-qc]} \BibitemShut {NoStop}%
		\bibitem [{\citenamefont {Herrera}\ and\ \citenamefont
			{R{\'\i}os-Morales}(2026)}]{Herrera:2026mhr}%
		\BibitemOpen
		\bibfield  {author} {\bibinfo {author} {\bibfnamefont {R.}~\bibnamefont
				{Herrera}}\ and\ \bibinfo {author} {\bibfnamefont {C.}~\bibnamefont
				{R{\'\i}os-Morales}},\ }\href {https://doi.org/10.1088/1475-7516/2026/06/083}
		{\bibfield  {journal} {\bibinfo  {journal} {JCAP}\ }\textbf {\bibinfo
				{volume} {06}},\ \bibinfo {pages} {083}},\ \Eprint
		{https://arxiv.org/abs/2601.18958} {arXiv:2601.18958 [gr-qc]} \BibitemShut
		{NoStop}%
		\bibitem [{\citenamefont {Mohammadi}\ \emph {et~al.}(2026)\citenamefont
			{Mohammadi}, \citenamefont {Yogesh}, \citenamefont {Tan},\ and\ \citenamefont
			{Sami}}]{Mohammadi:2026iod}%
		\BibitemOpen
		\bibfield  {author} {\bibinfo {author} {\bibfnamefont {A.}~\bibnamefont
				{Mohammadi}}, \bibinfo {author} {\bibnamefont {Yogesh}}, \bibinfo {author}
			{\bibfnamefont {H.}~\bibnamefont {Tan}},\ and\ \bibinfo {author}
			{\bibfnamefont {M.}~\bibnamefont {Sami}},\ }\href@noop {} {\bibfield
			{journal} {\bibinfo  {journal} {Phys. Dark Univ.}\ }\textbf {\bibinfo
				{volume} {54}},\ \bibinfo {pages} {102489} (\bibinfo {year} {2026})},\
		\Eprint {https://arxiv.org/abs/2607.06112} {arXiv:2607.06112 [gr-qc]}
		\BibitemShut {NoStop}%
		\bibitem [{\citenamefont {Solbi}\ \emph {et~al.}(2026)\citenamefont {Solbi},
			\citenamefont {Simakachorn},\ and\ \citenamefont {Samart}}]{Solbi:2026muk}%
		\BibitemOpen
		\bibfield  {author} {\bibinfo {author} {\bibfnamefont {M.}~\bibnamefont
				{Solbi}}, \bibinfo {author} {\bibfnamefont {P.}~\bibnamefont {Simakachorn}},\
			and\ \bibinfo {author} {\bibfnamefont {D.}~\bibnamefont {Samart}},\ }\href
		{https://doi.org/10.1140/epjc/s10052-026-16595-y} {\bibfield  {journal}
			{\bibinfo  {journal} {Eur. Phys. J. C}\ }\textbf {\bibinfo {volume} {86}},\
			\bibinfo {pages} {1379} (\bibinfo {year} {2026})},\ \Eprint
		{https://arxiv.org/abs/2605.01992} {arXiv:2605.01992 [gr-qc]} \BibitemShut
		{NoStop}%
		\bibitem [{\citenamefont {Aoki}\ \emph {et~al.}(2025)\citenamefont {Aoki},
			\citenamefont {Otsuka},\ and\ \citenamefont {Yanagita}}]{Aoki:2025ywt}%
		\BibitemOpen
		\bibfield  {author} {\bibinfo {author} {\bibfnamefont {S.}~\bibnamefont
				{Aoki}}, \bibinfo {author} {\bibfnamefont {H.}~\bibnamefont {Otsuka}},\ and\
			\bibinfo {author} {\bibfnamefont {R.}~\bibnamefont {Yanagita}},\ }\href
		{https://doi.org/10.1088/1475-7516/2025/11/088} {\bibfield  {journal}
			{\bibinfo  {journal} {JCAP}\ }\textbf {\bibinfo {volume} {11}},\ \bibinfo
			{pages} {088}},\ \Eprint {https://arxiv.org/abs/2509.06739} {arXiv:2509.06739
			[hep-ph]} \BibitemShut {NoStop}%
		\bibitem [{\citenamefont {Byrnes}\ \emph {et~al.}(2026)\citenamefont {Byrnes},
			\citenamefont {Cort{\^e}s},\ and\ \citenamefont {Liddle}}]{Byrnes:2025kit}%
		\BibitemOpen
		\bibfield  {author} {\bibinfo {author} {\bibfnamefont {C.~T.}\ \bibnamefont
				{Byrnes}}, \bibinfo {author} {\bibfnamefont {M.}~\bibnamefont {Cort{\^e}s}},\
			and\ \bibinfo {author} {\bibfnamefont {A.~R.}\ \bibnamefont {Liddle}},\
		}\href {https://doi.org/10.1103/x43p-zm85} {\bibfield  {journal} {\bibinfo
				{journal} {Phys. Rev. D}\ }\textbf {\bibinfo {volume} {113}},\ \bibinfo
			{pages} {063568} (\bibinfo {year} {2026})},\ \Eprint
		{https://arxiv.org/abs/2505.09682} {arXiv:2505.09682 [astro-ph.CO]}
		\BibitemShut {NoStop}%
		\bibitem [{\citenamefont {Berera}\ \emph {et~al.}(2025)\citenamefont {Berera},
			\citenamefont {Brahma}, \citenamefont {Qiu}, \citenamefont {O.~Ramos},\ and\
			\citenamefont {Rodrigues}}]{Berera:2025vsu}%
		\BibitemOpen
		\bibfield  {author} {\bibinfo {author} {\bibfnamefont {A.}~\bibnamefont
				{Berera}}, \bibinfo {author} {\bibfnamefont {S.}~\bibnamefont {Brahma}},
			\bibinfo {author} {\bibfnamefont {Z.}~\bibnamefont {Qiu}}, \bibinfo {author}
			{\bibfnamefont {R.}~\bibnamefont {O.~Ramos}},\ and\ \bibinfo {author}
			{\bibfnamefont {G.~S.}\ \bibnamefont {Rodrigues}},\ }\href
		{https://doi.org/10.1088/1475-7516/2025/11/059} {\bibfield  {journal}
			{\bibinfo  {journal} {JCAP}\ }\textbf {\bibinfo {volume} {11}},\ \bibinfo
			{pages} {059}},\ \Eprint {https://arxiv.org/abs/2504.02655} {arXiv:2504.02655
			[hep-th]} \BibitemShut {NoStop}%
		\bibitem [{\citenamefont {Maity}(2025)}]{Maity:2025czp}%
		\BibitemOpen
		\bibfield  {author} {\bibinfo {author} {\bibfnamefont {S.}~\bibnamefont
				{Maity}},\ }\href {https://doi.org/10.1016/j.physletb.2025.139913} {\bibfield
			{journal} {\bibinfo  {journal} {Phys. Lett. B}\ }\textbf {\bibinfo {volume}
				{870}},\ \bibinfo {pages} {139913} (\bibinfo {year} {2025})},\ \Eprint
		{https://arxiv.org/abs/2505.10534} {arXiv:2505.10534 [astro-ph.CO]}
		\BibitemShut {NoStop}%
		\bibitem [{\citenamefont {Ashoorioon}\ and\ \citenamefont
			{Yousefi-Sostani}(2026)}]{Ashoorioon:2026cfu}%
		\BibitemOpen
		\bibfield  {author} {\bibinfo {author} {\bibfnamefont {A.}~\bibnamefont
				{Ashoorioon}}\ and\ \bibinfo {author} {\bibfnamefont {A.}~\bibnamefont
				{Yousefi-Sostani}},\ }\href@noop {} {\  (\bibinfo {year} {2026})},\ \Eprint
		{https://arxiv.org/abs/2611.28144} {arXiv:2611.28144 [astro-ph.CO]}
		\BibitemShut {NoStop}%
		\bibitem [{\citenamefont {Turner}(1983)}]{Turner:1983he}%
		\BibitemOpen
		\bibfield  {author} {\bibinfo {author} {\bibfnamefont {M.~S.}\ \bibnamefont
				{Turner}},\ }\href {https://doi.org/10.1103/PhysRevD.28.1243} {\bibfield
			{journal} {\bibinfo  {journal} {Phys. Rev. D}\ }\textbf {\bibinfo {volume}
				{28}},\ \bibinfo {pages} {1243} (\bibinfo {year} {1983})}\BibitemShut
		{NoStop}%
		\bibitem [{\citenamefont {Martin}\ and\ \citenamefont
			{Ringeval}(2010)}]{Martin:2010kz}%
		\BibitemOpen
		\bibfield  {author} {\bibinfo {author} {\bibfnamefont {J.}~\bibnamefont
				{Martin}}\ and\ \bibinfo {author} {\bibfnamefont {C.}~\bibnamefont
				{Ringeval}},\ }\href {https://doi.org/10.1103/PhysRevD.82.023511} {\bibfield
			{journal} {\bibinfo  {journal} {Phys. Rev. D}\ }\textbf {\bibinfo {volume}
				{82}},\ \bibinfo {pages} {023511} (\bibinfo {year} {2010})},\ \Eprint
		{https://arxiv.org/abs/1004.5525} {arXiv:1004.5525 [astro-ph.CO]}
		\BibitemShut {NoStop}%
		\bibitem [{\citenamefont {Drewes}(2016)}]{Drewes:2015coa}%
		\BibitemOpen
		\bibfield  {author} {\bibinfo {author} {\bibfnamefont {M.}~\bibnamefont
				{Drewes}},\ }\href {https://doi.org/10.1088/1475-7516/2016/03/013} {\bibfield
			{journal} {\bibinfo  {journal} {JCAP}\ }\textbf {\bibinfo {volume} {03}},\
			\bibinfo {pages} {013}},\ \Eprint {https://arxiv.org/abs/1511.03280}
		{arXiv:1511.03280 [astro-ph.CO]} \BibitemShut {NoStop}%
		\bibitem [{\citenamefont {Kaur}\ \emph {et~al.}(2024)\citenamefont {Kaur},
			\citenamefont {Nandi},\ and\ \citenamefont {B}}]{Kaur:2023wos}%
		\BibitemOpen
		\bibfield  {author} {\bibinfo {author} {\bibfnamefont {M.}~\bibnamefont
				{Kaur}}, \bibinfo {author} {\bibfnamefont {D.}~\bibnamefont {Nandi}},\ and\
			\bibinfo {author} {\bibfnamefont {S.~R.}\ \bibnamefont {B}},\ }\href
		{https://doi.org/10.1088/1475-7516/2024/05/045} {\bibfield  {journal}
			{\bibinfo  {journal} {JCAP}\ }\textbf {\bibinfo {volume} {05}},\ \bibinfo
			{pages} {045}},\ \Eprint {https://arxiv.org/abs/2309.10570} {arXiv:2309.10570
			[astro-ph.CO]} \BibitemShut {NoStop}%
		\bibitem [{\citenamefont {Nandi}\ \emph {et~al.}(2026)\citenamefont {Nandi},
			\citenamefont {Yadav},\ and\ \citenamefont {Kaur}}]{Nandi:2024dil}%
		\BibitemOpen
		\bibfield  {author} {\bibinfo {author} {\bibfnamefont {D.}~\bibnamefont
				{Nandi}}, \bibinfo {author} {\bibfnamefont {S.}~\bibnamefont {Yadav}},\ and\
			\bibinfo {author} {\bibfnamefont {M.}~\bibnamefont {Kaur}},\ }\href
		{https://doi.org/10.1016/j.dark.2026.102325} {\bibfield  {journal} {\bibinfo
				{journal} {Phys. Dark Univ.}\ }\textbf {\bibinfo {volume} {52}},\ \bibinfo
			{pages} {102325} (\bibinfo {year} {2026})},\ \Eprint
		{https://arxiv.org/abs/2407.01713} {arXiv:2407.01713 [astro-ph.CO]}
		\BibitemShut {NoStop}%
		\bibitem [{\citenamefont {Nandi}\ and\ \citenamefont
			{Saha}(2019)}]{Nandi:2019xve}%
		\BibitemOpen
		\bibfield  {author} {\bibinfo {author} {\bibfnamefont {D.}~\bibnamefont
				{Nandi}}\ and\ \bibinfo {author} {\bibfnamefont {P.}~\bibnamefont {Saha}},\
		}\href@noop {} {\  (\bibinfo {year} {2019})},\ \Eprint
		{https://arxiv.org/abs/1907.10295} {arXiv:1907.10295 [gr-qc]} \BibitemShut
		{NoStop}%
		\bibitem [{\citenamefont {Zharov}\ \emph {et~al.}(2025)\citenamefont {Zharov},
			\citenamefont {Sobol},\ and\ \citenamefont {Vilchinskii}}]{Zharov:2025zjg}%
		\BibitemOpen
		\bibfield  {author} {\bibinfo {author} {\bibfnamefont {D.~S.}\ \bibnamefont
				{Zharov}}, \bibinfo {author} {\bibfnamefont {O.~O.}\ \bibnamefont {Sobol}},\
			and\ \bibinfo {author} {\bibfnamefont {S.~I.}\ \bibnamefont {Vilchinskii}},\
		}\href {https://doi.org/10.1103/km3q-rm34} {\bibfield  {journal} {\bibinfo
				{journal} {Phys. Rev. D}\ }\textbf {\bibinfo {volume} {112}},\ \bibinfo
			{pages} {023544} (\bibinfo {year} {2025})},\ \Eprint
		{https://arxiv.org/abs/2505.01129} {arXiv:2505.01129 [astro-ph.CO]}
		\BibitemShut {NoStop}%
		\bibitem [{\citenamefont {Drees}\ and\ \citenamefont
			{Xu}(2025)}]{Drees:2025ngb}%
		\BibitemOpen
		\bibfield  {author} {\bibinfo {author} {\bibfnamefont {M.}~\bibnamefont
				{Drees}}\ and\ \bibinfo {author} {\bibfnamefont {Y.}~\bibnamefont {Xu}},\
		}\href {https://doi.org/10.1016/j.physletb.2025.139612} {\bibfield  {journal}
			{\bibinfo  {journal} {Phys. Lett. B}\ }\textbf {\bibinfo {volume} {867}},\
			\bibinfo {pages} {139612} (\bibinfo {year} {2025})},\ \Eprint
		{https://arxiv.org/abs/2504.20757} {arXiv:2504.20757 [astro-ph.CO]}
		\BibitemShut {NoStop}%
		\bibitem [{\citenamefont {Liu}\ \emph {et~al.}(2026)\citenamefont {Liu},
			\citenamefont {Yi},\ and\ \citenamefont {Gong}}]{Liu:2025qca}%
		\BibitemOpen
		\bibfield  {author} {\bibinfo {author} {\bibfnamefont {L.}~\bibnamefont
				{Liu}}, \bibinfo {author} {\bibfnamefont {Z.}~\bibnamefont {Yi}},\ and\
			\bibinfo {author} {\bibfnamefont {Y.}~\bibnamefont {Gong}},\ }\href
		{https://doi.org/10.1007/s11433-026-2991-0} {\bibfield  {journal} {\bibinfo
				{journal} {Sci. China Phys. Mech. Astron.}\ }\textbf {\bibinfo {volume}
				{69}},\ \bibinfo {pages} {280413} (\bibinfo {year} {2026})},\ \Eprint
		{https://arxiv.org/abs/2505.02407} {arXiv:2505.02407 [astro-ph.CO]}
		\BibitemShut {NoStop}%
		\bibitem [{\citenamefont {Haque}\ \emph {et~al.}(2026)\citenamefont {Haque},
			\citenamefont {Pal},\ and\ \citenamefont {Paul}}]{Haque:2025uri}%
		\BibitemOpen
		\bibfield  {author} {\bibinfo {author} {\bibfnamefont {M.~R.}\ \bibnamefont
				{Haque}}, \bibinfo {author} {\bibfnamefont {S.}~\bibnamefont {Pal}},\ and\
			\bibinfo {author} {\bibfnamefont {D.}~\bibnamefont {Paul}},\ }\href
		{https://doi.org/10.1103/1kj4-s4ts} {\bibfield  {journal} {\bibinfo
				{journal} {Phys. Rev. D}\ }\textbf {\bibinfo {volume} {114}},\ \bibinfo
			{pages} {023521} (\bibinfo {year} {2026})},\ \Eprint
		{https://arxiv.org/abs/2505.01517} {arXiv:2505.01517 [astro-ph.CO]}
		\BibitemShut {NoStop}%
		\bibitem [{\citenamefont {German}(2025)}]{German:2025mzg}%
		\BibitemOpen
		\bibfield  {author} {\bibinfo {author} {\bibfnamefont {G.}~\bibnamefont
				{German}},\ }\href {https://doi.org/10.1142/S0218271825500658} {\bibfield
			{journal} {\bibinfo  {journal} {Int. J. Mod. Phys. D}\ }\textbf {\bibinfo
				{volume} {34}},\ \bibinfo {pages} {2550065} (\bibinfo {year} {2025})},\
		\Eprint {https://arxiv.org/abs/2504.14082} {arXiv:2504.14082 [astro-ph.CO]}
		\BibitemShut {NoStop}%
		\bibitem [{\citenamefont {Chakraborty}\ \emph {et~al.}(2025)\citenamefont
			{Chakraborty}, \citenamefont {Maity},\ and\ \citenamefont
			{Mondal}}]{Chakraborty:2025oyj}%
		\BibitemOpen
		\bibfield  {author} {\bibinfo {author} {\bibfnamefont {A.}~\bibnamefont
				{Chakraborty}}, \bibinfo {author} {\bibfnamefont {D.}~\bibnamefont {Maity}},\
			and\ \bibinfo {author} {\bibfnamefont {R.}~\bibnamefont {Mondal}},\ }\href
		{https://doi.org/10.1103/yfwj-xs9n} {\bibfield  {journal} {\bibinfo
				{journal} {Phys. Rev. D}\ }\textbf {\bibinfo {volume} {112}},\ \bibinfo
			{pages} {123547} (\bibinfo {year} {2025})},\ \Eprint
		{https://arxiv.org/abs/2506.02141} {arXiv:2506.02141 [astro-ph.CO]}
		\BibitemShut {NoStop}%
		\bibitem [{\citenamefont {Mishra}\ \emph {et~al.}(2021)\citenamefont {Mishra},
			\citenamefont {Sahni},\ and\ \citenamefont {Starobinsky}}]{Mishra:2021wkm}%
		\BibitemOpen
		\bibfield  {author} {\bibinfo {author} {\bibfnamefont {S.~S.}\ \bibnamefont
				{Mishra}}, \bibinfo {author} {\bibfnamefont {V.}~\bibnamefont {Sahni}},\ and\
			\bibinfo {author} {\bibfnamefont {A.~A.}\ \bibnamefont {Starobinsky}},\
		}\href {https://doi.org/10.1088/1475-7516/2021/05/075} {\bibfield  {journal}
			{\bibinfo  {journal} {JCAP}\ }\textbf {\bibinfo {volume} {05}},\ \bibinfo
			{pages} {075}},\ \Eprint {https://arxiv.org/abs/2101.00271} {arXiv:2101.00271
			[gr-qc]} \BibitemShut {NoStop}%
		\bibitem [{\citenamefont {Iacconi}\ \emph {et~al.}(2026)\citenamefont
			{Iacconi}, \citenamefont {Bhattacharya}, \citenamefont {Fasiello},\ and\
			\citenamefont {Wands}}]{Iacconi:2025odq}%
		\BibitemOpen
		\bibfield  {author} {\bibinfo {author} {\bibfnamefont {L.}~\bibnamefont
				{Iacconi}}, \bibinfo {author} {\bibfnamefont {S.}~\bibnamefont
				{Bhattacharya}}, \bibinfo {author} {\bibfnamefont {M.}~\bibnamefont
				{Fasiello}},\ and\ \bibinfo {author} {\bibfnamefont {D.}~\bibnamefont
				{Wands}},\ }\href {https://doi.org/10.1088/1475-7516/2026/06/067} {\bibfield
			{journal} {\bibinfo  {journal} {JCAP}\ }\textbf {\bibinfo {volume} {06}},\
			\bibinfo {pages} {067}},\ \Eprint {https://arxiv.org/abs/2511.14673}
		{arXiv:2511.14673 [astro-ph.CO]} \BibitemShut {NoStop}%
		\bibitem [{\citenamefont {Del~Grosso}\ \emph {et~al.}(2026)\citenamefont
			{Del~Grosso}, \citenamefont {Urbano},\ and\ \citenamefont
			{Ziccolella}}]{DelGrosso:2026bkp}%
		\BibitemOpen
		\bibfield  {author} {\bibinfo {author} {\bibfnamefont {L.}~\bibnamefont
				{Del~Grosso}}, \bibinfo {author} {\bibfnamefont {A.}~\bibnamefont {Urbano}},\
			and\ \bibinfo {author} {\bibfnamefont {M.}~\bibnamefont {Ziccolella}},\
		}\href {https://doi.org/10.1103/1znv-zjgd} {\bibfield  {journal} {\bibinfo
				{journal} {Phys. Rev. D}\ }\textbf {\bibinfo {volume} {114}},\ \bibinfo
			{pages} {083522} (\bibinfo {year} {2026})},\ \Eprint
		{https://arxiv.org/abs/2607.09808} {arXiv:2607.09808 [hep-ph]} \BibitemShut
		{NoStop}%
		\bibitem [{\citenamefont {Carrion}\ \emph {et~al.}(2026)\citenamefont
			{Carrion}, \citenamefont {Padilla}, \citenamefont {Germ{\'a}n},\ and\
			\citenamefont {Hidalgo}}]{Carrion:2026srx}%
		\BibitemOpen
		\bibfield  {author} {\bibinfo {author} {\bibfnamefont {K.}~\bibnamefont
				{Carrion}}, \bibinfo {author} {\bibfnamefont {L.~E.}\ \bibnamefont
				{Padilla}}, \bibinfo {author} {\bibfnamefont {G.}~\bibnamefont
				{Germ{\'a}n}},\ and\ \bibinfo {author} {\bibfnamefont {J.~C.}\ \bibnamefont
				{Hidalgo}},\ }\href@noop {} {\  (\bibinfo {year} {2026})},\ \Eprint
		{https://arxiv.org/abs/2611.31285} {arXiv:2611.31285 [physics.gen-ph]}
		\BibitemShut {NoStop}%
		\bibitem [{\citenamefont {Hodges}\ and\ \citenamefont
			{Blumenthal}(1990)}]{Hodges:1990bf}%
		\BibitemOpen
		\bibfield  {author} {\bibinfo {author} {\bibfnamefont {H.~M.}\ \bibnamefont
				{Hodges}}\ and\ \bibinfo {author} {\bibfnamefont {G.~R.}\ \bibnamefont
				{Blumenthal}},\ }\href {https://doi.org/10.1103/PhysRevD.42.3329} {\bibfield
			{journal} {\bibinfo  {journal} {Phys. Rev. D}\ }\textbf {\bibinfo {volume}
				{42}},\ \bibinfo {pages} {3329} (\bibinfo {year} {1990})}\BibitemShut
		{NoStop}%
		\bibitem [{\citenamefont {Salopek}\ and\ \citenamefont
			{Bond}(1990)}]{Salopek:1990jq}%
		\BibitemOpen
		\bibfield  {author} {\bibinfo {author} {\bibfnamefont {D.~S.}\ \bibnamefont
				{Salopek}}\ and\ \bibinfo {author} {\bibfnamefont {J.~R.}\ \bibnamefont
				{Bond}},\ }\href {https://doi.org/10.1103/PhysRevD.42.3936} {\bibfield
			{journal} {\bibinfo  {journal} {Phys. Rev. D}\ }\textbf {\bibinfo {volume}
				{42}},\ \bibinfo {pages} {3936} (\bibinfo {year} {1990})}\BibitemShut
		{NoStop}%
		\bibitem [{\citenamefont {Copeland}\ \emph {et~al.}(1993)\citenamefont
			{Copeland}, \citenamefont {Kolb}, \citenamefont {Liddle},\ and\ \citenamefont
			{Lidsey}}]{Copeland:1993jj}%
		\BibitemOpen
		\bibfield  {author} {\bibinfo {author} {\bibfnamefont {E.~J.}\ \bibnamefont
				{Copeland}}, \bibinfo {author} {\bibfnamefont {E.~W.}\ \bibnamefont {Kolb}},
			\bibinfo {author} {\bibfnamefont {A.~R.}\ \bibnamefont {Liddle}},\ and\
			\bibinfo {author} {\bibfnamefont {J.~E.}\ \bibnamefont {Lidsey}},\ }\href
		{https://doi.org/10.1103/PhysRevD.48.2529} {\bibfield  {journal} {\bibinfo
				{journal} {Phys. Rev. D}\ }\textbf {\bibinfo {volume} {48}},\ \bibinfo
			{pages} {2529} (\bibinfo {year} {1993})},\ \Eprint
		{https://arxiv.org/abs/hep-ph/9303288} {arXiv:hep-ph/9303288} \BibitemShut
		{NoStop}%
		\bibitem [{\citenamefont {Lidsey}\ \emph {et~al.}(1997)\citenamefont {Lidsey},
			\citenamefont {Liddle}, \citenamefont {Kolb}, \citenamefont {Copeland},
			\citenamefont {Barreiro},\ and\ \citenamefont {Abney}}]{Lidsey:1995np}%
		\BibitemOpen
		\bibfield  {author} {\bibinfo {author} {\bibfnamefont {J.~E.}\ \bibnamefont
				{Lidsey}}, \bibinfo {author} {\bibfnamefont {A.~R.}\ \bibnamefont {Liddle}},
			\bibinfo {author} {\bibfnamefont {E.~W.}\ \bibnamefont {Kolb}}, \bibinfo
			{author} {\bibfnamefont {E.~J.}\ \bibnamefont {Copeland}}, \bibinfo {author}
			{\bibfnamefont {T.}~\bibnamefont {Barreiro}},\ and\ \bibinfo {author}
			{\bibfnamefont {M.}~\bibnamefont {Abney}},\ }\href
		{https://doi.org/10.1103/RevModPhys.69.373} {\bibfield  {journal} {\bibinfo
				{journal} {Rev. Mod. Phys.}\ }\textbf {\bibinfo {volume} {69}},\ \bibinfo
			{pages} {373} (\bibinfo {year} {1997})},\ \Eprint
		{https://arxiv.org/abs/astro-ph/9508078} {arXiv:astro-ph/9508078}
		\BibitemShut {NoStop}%
		\bibitem [{\citenamefont {Liddle}\ \emph {et~al.}(1994)\citenamefont {Liddle},
			\citenamefont {Parsons},\ and\ \citenamefont {Barrow}}]{Liddle:1994dx}%
		\BibitemOpen
		\bibfield  {author} {\bibinfo {author} {\bibfnamefont {A.~R.}\ \bibnamefont
				{Liddle}}, \bibinfo {author} {\bibfnamefont {P.}~\bibnamefont {Parsons}},\
			and\ \bibinfo {author} {\bibfnamefont {J.~D.}\ \bibnamefont {Barrow}},\
		}\href {https://doi.org/10.1103/PhysRevD.50.7222} {\bibfield  {journal}
			{\bibinfo  {journal} {Phys. Rev. D}\ }\textbf {\bibinfo {volume} {50}},\
			\bibinfo {pages} {7222} (\bibinfo {year} {1994})},\ \Eprint
		{https://arxiv.org/abs/astro-ph/9408015} {arXiv:astro-ph/9408015}
		\BibitemShut {NoStop}%
		\bibitem [{\citenamefont {Hoffman}\ and\ \citenamefont
			{Turner}(2001)}]{Hoffman:2000ue}%
		\BibitemOpen
		\bibfield  {author} {\bibinfo {author} {\bibfnamefont {M.~B.}\ \bibnamefont
				{Hoffman}}\ and\ \bibinfo {author} {\bibfnamefont {M.~S.}\ \bibnamefont
				{Turner}},\ }\href {https://doi.org/10.1103/PhysRevD.64.023506} {\bibfield
			{journal} {\bibinfo  {journal} {Phys. Rev. D}\ }\textbf {\bibinfo {volume}
				{64}},\ \bibinfo {pages} {023506} (\bibinfo {year} {2001})},\ \Eprint
		{https://arxiv.org/abs/astro-ph/0006321} {arXiv:astro-ph/0006321}
		\BibitemShut {NoStop}%
		\bibitem [{\citenamefont {Kinney}(2002)}]{Kinney:2002qn}%
		\BibitemOpen
		\bibfield  {author} {\bibinfo {author} {\bibfnamefont {W.~H.}\ \bibnamefont
				{Kinney}},\ }\href {https://doi.org/10.1103/PhysRevD.66.083508} {\bibfield
			{journal} {\bibinfo  {journal} {Phys. Rev. D}\ }\textbf {\bibinfo {volume}
				{66}},\ \bibinfo {pages} {083508} (\bibinfo {year} {2002})},\ \Eprint
		{https://arxiv.org/abs/astro-ph/0206032} {arXiv:astro-ph/0206032}
		\BibitemShut {NoStop}%
		\bibitem [{\citenamefont {Easther}\ and\ \citenamefont
			{Kinney}(2003)}]{Easther:2002rw}%
		\BibitemOpen
		\bibfield  {author} {\bibinfo {author} {\bibfnamefont {R.}~\bibnamefont
				{Easther}}\ and\ \bibinfo {author} {\bibfnamefont {W.~H.}\ \bibnamefont
				{Kinney}},\ }\href {https://doi.org/10.1103/PhysRevD.67.043511} {\bibfield
			{journal} {\bibinfo  {journal} {Phys. Rev. D}\ }\textbf {\bibinfo {volume}
				{67}},\ \bibinfo {pages} {043511} (\bibinfo {year} {2003})},\ \Eprint
		{https://arxiv.org/abs/astro-ph/0210345} {arXiv:astro-ph/0210345}
		\BibitemShut {NoStop}%
		\bibitem [{\citenamefont {Chiba}(2015)}]{Chiba:2015zpa}%
		\BibitemOpen
		\bibfield  {author} {\bibinfo {author} {\bibfnamefont {T.}~\bibnamefont
				{Chiba}},\ }\href {https://doi.org/10.1093/ptep/ptv090} {\bibfield  {journal}
			{\bibinfo  {journal} {PTEP}\ }\textbf {\bibinfo {volume} {2015}},\ \bibinfo
			{pages} {073E02} (\bibinfo {year} {2015})},\ \Eprint
		{https://arxiv.org/abs/1504.07692} {arXiv:1504.07692 [astro-ph.CO]}
		\BibitemShut {NoStop}%
		\bibitem [{\citenamefont {Lin}\ \emph {et~al.}(2016)\citenamefont {Lin},
			\citenamefont {Gao},\ and\ \citenamefont {Gong}}]{Lin:2015fqa}%
		\BibitemOpen
		\bibfield  {author} {\bibinfo {author} {\bibfnamefont {J.}~\bibnamefont
				{Lin}}, \bibinfo {author} {\bibfnamefont {Q.}~\bibnamefont {Gao}},\ and\
			\bibinfo {author} {\bibfnamefont {Y.}~\bibnamefont {Gong}},\ }\href
		{https://doi.org/10.1093/mnras/stw915} {\bibfield  {journal} {\bibinfo
				{journal} {Mon. Not. Roy. Astron. Soc.}\ }\textbf {\bibinfo {volume} {459}},\
			\bibinfo {pages} {4029} (\bibinfo {year} {2016})},\ \Eprint
		{https://arxiv.org/abs/1508.07145} {arXiv:1508.07145 [gr-qc]} \BibitemShut
		{NoStop}%
		\bibitem [{\citenamefont {Motohashi}\ \emph {et~al.}(2015)\citenamefont
			{Motohashi}, \citenamefont {Starobinsky},\ and\ \citenamefont
			{Yokoyama}}]{Motohashi:2014ppa}%
		\BibitemOpen
		\bibfield  {author} {\bibinfo {author} {\bibfnamefont {H.}~\bibnamefont
				{Motohashi}}, \bibinfo {author} {\bibfnamefont {A.~A.}\ \bibnamefont
				{Starobinsky}},\ and\ \bibinfo {author} {\bibfnamefont {J.}~\bibnamefont
				{Yokoyama}},\ }\href {https://doi.org/10.1088/1475-7516/2015/09/018}
		{\bibfield  {journal} {\bibinfo  {journal} {JCAP}\ }\textbf {\bibinfo
				{volume} {09}},\ \bibinfo {pages} {018}},\ \Eprint
		{https://arxiv.org/abs/1411.5021} {arXiv:1411.5021 [astro-ph.CO]}
		\BibitemShut {NoStop}%
		\bibitem [{\citenamefont {Barrow}\ and\ \citenamefont
			{Paliathanasis}(2018)}]{Barrow:2016wiy}%
		\BibitemOpen
		\bibfield  {author} {\bibinfo {author} {\bibfnamefont {J.~D.}\ \bibnamefont
				{Barrow}}\ and\ \bibinfo {author} {\bibfnamefont {A.}~\bibnamefont
				{Paliathanasis}},\ }\href {https://doi.org/10.1007/s10714-018-2402-4}
		{\bibfield  {journal} {\bibinfo  {journal} {Gen. Rel. Grav.}\ }\textbf
			{\bibinfo {volume} {50}},\ \bibinfo {pages} {82} (\bibinfo {year} {2018})},\
		\Eprint {https://arxiv.org/abs/1611.06680} {arXiv:1611.06680 [gr-qc]}
		\BibitemShut {NoStop}%
		\bibitem [{\citenamefont {Mukhanov}(2013)}]{Mukhanov:2013tua}%
		\BibitemOpen
		\bibfield  {author} {\bibinfo {author} {\bibfnamefont {V.}~\bibnamefont
				{Mukhanov}},\ }\href {https://doi.org/10.1140/epjc/s10052-013-2486-7}
		{\bibfield  {journal} {\bibinfo  {journal} {Eur. Phys. J. C}\ }\textbf
			{\bibinfo {volume} {73}},\ \bibinfo {pages} {2486} (\bibinfo {year}
			{2013})},\ \Eprint {https://arxiv.org/abs/1303.3925} {arXiv:1303.3925
			[astro-ph.CO]} \BibitemShut {NoStop}%
		\bibitem [{\citenamefont {Roest}(2014)}]{Roest:2013fha}%
		\BibitemOpen
		\bibfield  {author} {\bibinfo {author} {\bibfnamefont {D.}~\bibnamefont
				{Roest}},\ }\href {https://doi.org/10.1088/1475-7516/2014/01/007} {\bibfield
			{journal} {\bibinfo  {journal} {JCAP}\ }\textbf {\bibinfo {volume} {01}},\
			\bibinfo {pages} {007}},\ \Eprint {https://arxiv.org/abs/1309.1285}
		{arXiv:1309.1285 [hep-th]} \BibitemShut {NoStop}%
		\bibitem [{\citenamefont {Garcia-Bellido}\ and\ \citenamefont
			{Roest}(2014)}]{Garcia-Bellido:2014gna}%
		\BibitemOpen
		\bibfield  {author} {\bibinfo {author} {\bibfnamefont {J.}~\bibnamefont
				{Garcia-Bellido}}\ and\ \bibinfo {author} {\bibfnamefont {D.}~\bibnamefont
				{Roest}},\ }\href {https://doi.org/10.1103/PhysRevD.89.103527} {\bibfield
			{journal} {\bibinfo  {journal} {Phys. Rev. D}\ }\textbf {\bibinfo {volume}
				{89}},\ \bibinfo {pages} {103527} (\bibinfo {year} {2014})},\ \Eprint
		{https://arxiv.org/abs/1402.2059} {arXiv:1402.2059 [astro-ph.CO]}
		\BibitemShut {NoStop}%
		\bibitem [{\citenamefont {Binetruy}\ \emph {et~al.}(2015)\citenamefont
			{Binetruy}, \citenamefont {Kiritsis}, \citenamefont {Mabillard},
			\citenamefont {Pieroni},\ and\ \citenamefont {Rosset}}]{Binetruy:2014zya}%
		\BibitemOpen
		\bibfield  {author} {\bibinfo {author} {\bibfnamefont {P.}~\bibnamefont
				{Binetruy}}, \bibinfo {author} {\bibfnamefont {E.}~\bibnamefont {Kiritsis}},
			\bibinfo {author} {\bibfnamefont {J.}~\bibnamefont {Mabillard}}, \bibinfo
			{author} {\bibfnamefont {M.}~\bibnamefont {Pieroni}},\ and\ \bibinfo {author}
			{\bibfnamefont {C.}~\bibnamefont {Rosset}},\ }\href
		{https://doi.org/10.1088/1475-7516/2015/04/033} {\bibfield  {journal}
			{\bibinfo  {journal} {JCAP}\ }\textbf {\bibinfo {volume} {04}},\ \bibinfo
			{pages} {033}},\ \Eprint {https://arxiv.org/abs/1407.0820} {arXiv:1407.0820
			[astro-ph.CO]} \BibitemShut {NoStop}%
		\bibitem [{\citenamefont {Broy}\ \emph {et~al.}(2015)\citenamefont {Broy},
			\citenamefont {Galante}, \citenamefont {Roest},\ and\ \citenamefont
			{Westphal}}]{Broy:2015qna}%
		\BibitemOpen
		\bibfield  {author} {\bibinfo {author} {\bibfnamefont {B.~J.}\ \bibnamefont
				{Broy}}, \bibinfo {author} {\bibfnamefont {M.}~\bibnamefont {Galante}},
			\bibinfo {author} {\bibfnamefont {D.}~\bibnamefont {Roest}},\ and\ \bibinfo
			{author} {\bibfnamefont {A.}~\bibnamefont {Westphal}},\ }\href
		{https://doi.org/10.1007/JHEP12(2015)149} {\bibfield  {journal} {\bibinfo
				{journal} {JHEP}\ }\textbf {\bibinfo {volume} {12}},\ \bibinfo {pages}
			{149}},\ \Eprint {https://arxiv.org/abs/1507.02277} {arXiv:1507.02277
			[hep-th]} \BibitemShut {NoStop}%
		\bibitem [{\citenamefont {Linder}(2021)}]{Linder:2021dia}%
		\BibitemOpen
		\bibfield  {author} {\bibinfo {author} {\bibfnamefont {E.~V.}\ \bibnamefont
				{Linder}},\ }\href@noop {} {\  (\bibinfo {year} {2021})},\ \Eprint
		{https://arxiv.org/abs/2110.07622} {arXiv:2110.07622 [astro-ph.CO]}
		\BibitemShut {NoStop}%
		\bibitem [{\citenamefont {Lyth}(1997)}]{Lyth:1996im}%
		\BibitemOpen
		\bibfield  {author} {\bibinfo {author} {\bibfnamefont {D.~H.}\ \bibnamefont
				{Lyth}},\ }\href {https://doi.org/10.1103/PhysRevLett.78.1861} {\bibfield
			{journal} {\bibinfo  {journal} {Phys. Rev. Lett.}\ }\textbf {\bibinfo
				{volume} {78}},\ \bibinfo {pages} {1861} (\bibinfo {year} {1997})},\ \Eprint
		{https://arxiv.org/abs/hep-ph/9606387} {arXiv:hep-ph/9606387} \BibitemShut
		{NoStop}%
		\bibitem [{\citenamefont {Efstathiou}\ and\ \citenamefont
			{Mack}(2005)}]{Efstathiou:2005tq}%
		\BibitemOpen
		\bibfield  {author} {\bibinfo {author} {\bibfnamefont {G.}~\bibnamefont
				{Efstathiou}}\ and\ \bibinfo {author} {\bibfnamefont {K.~J.}\ \bibnamefont
				{Mack}},\ }\href {https://doi.org/10.1088/1475-7516/2005/05/008} {\bibfield
			{journal} {\bibinfo  {journal} {JCAP}\ }\textbf {\bibinfo {volume} {05}},\
			\bibinfo {pages} {008}},\ \Eprint {https://arxiv.org/abs/astro-ph/0503360}
		{arXiv:astro-ph/0503360} \BibitemShut {NoStop}%
		\bibitem [{\citenamefont {Easther}\ \emph {et~al.}(2006)\citenamefont
			{Easther}, \citenamefont {Kinney},\ and\ \citenamefont
			{Powell}}]{Easther:2006qu}%
		\BibitemOpen
		\bibfield  {author} {\bibinfo {author} {\bibfnamefont {R.}~\bibnamefont
				{Easther}}, \bibinfo {author} {\bibfnamefont {W.~H.}\ \bibnamefont
				{Kinney}},\ and\ \bibinfo {author} {\bibfnamefont {B.~A.}\ \bibnamefont
				{Powell}},\ }\href {https://doi.org/10.1088/1475-7516/2006/08/004} {\bibfield
			{journal} {\bibinfo  {journal} {JCAP}\ }\textbf {\bibinfo {volume} {08}},\
			\bibinfo {pages} {004}},\ \Eprint {https://arxiv.org/abs/astro-ph/0601276}
		{arXiv:astro-ph/0601276} \BibitemShut {NoStop}%
		\bibitem [{\citenamefont {Garcia-Bellido}\ \emph
			{et~al.}(2014{\natexlab{a}})\citenamefont {Garcia-Bellido}, \citenamefont
			{Roest}, \citenamefont {Scalisi},\ and\ \citenamefont
			{Zavala}}]{Garcia-Bellido:2014eva}%
		\BibitemOpen
		\bibfield  {author} {\bibinfo {author} {\bibfnamefont {J.}~\bibnamefont
				{Garcia-Bellido}}, \bibinfo {author} {\bibfnamefont {D.}~\bibnamefont
				{Roest}}, \bibinfo {author} {\bibfnamefont {M.}~\bibnamefont {Scalisi}},\
			and\ \bibinfo {author} {\bibfnamefont {I.}~\bibnamefont {Zavala}},\ }\href
		{https://doi.org/10.1088/1475-7516/2014/09/006} {\bibfield  {journal}
			{\bibinfo  {journal} {JCAP}\ }\textbf {\bibinfo {volume} {09}},\ \bibinfo
			{pages} {006}},\ \Eprint {https://arxiv.org/abs/1405.7399} {arXiv:1405.7399
			[hep-th]} \BibitemShut {NoStop}%
		\bibitem [{\citenamefont {Garcia-Bellido}\ \emph
			{et~al.}(2014{\natexlab{b}})\citenamefont {Garcia-Bellido}, \citenamefont
			{Roest}, \citenamefont {Scalisi},\ and\ \citenamefont
			{Zavala}}]{Garcia-Bellido:2014wfa}%
		\BibitemOpen
		\bibfield  {author} {\bibinfo {author} {\bibfnamefont {J.}~\bibnamefont
				{Garcia-Bellido}}, \bibinfo {author} {\bibfnamefont {D.}~\bibnamefont
				{Roest}}, \bibinfo {author} {\bibfnamefont {M.}~\bibnamefont {Scalisi}},\
			and\ \bibinfo {author} {\bibfnamefont {I.}~\bibnamefont {Zavala}},\ }\href
		{https://doi.org/10.1103/PhysRevD.90.123539} {\bibfield  {journal} {\bibinfo
				{journal} {Phys. Rev. D}\ }\textbf {\bibinfo {volume} {90}},\ \bibinfo
			{pages} {123539} (\bibinfo {year} {2014}{\natexlab{b}})},\ \Eprint
		{https://arxiv.org/abs/1408.6839} {arXiv:1408.6839 [hep-th]} \BibitemShut
		{NoStop}%
		\bibitem [{\citenamefont {Antusch}\ and\ \citenamefont
			{Nolde}(2014)}]{Antusch:2014cpa}%
		\BibitemOpen
		\bibfield  {author} {\bibinfo {author} {\bibfnamefont {S.}~\bibnamefont
				{Antusch}}\ and\ \bibinfo {author} {\bibfnamefont {D.}~\bibnamefont
				{Nolde}},\ }\href {https://doi.org/10.1088/1475-7516/2014/05/035} {\bibfield
			{journal} {\bibinfo  {journal} {JCAP}\ }\textbf {\bibinfo {volume} {05}},\
			\bibinfo {pages} {035}},\ \Eprint {https://arxiv.org/abs/1404.1821}
		{arXiv:1404.1821 [hep-ph]} \BibitemShut {NoStop}%
		\bibitem [{\citenamefont {Banerjee}\ and\ \citenamefont
			{Koley}(2016)}]{Banerjee:2015qen}%
		\BibitemOpen
		\bibfield  {author} {\bibinfo {author} {\bibfnamefont {A.}~\bibnamefont
				{Banerjee}}\ and\ \bibinfo {author} {\bibfnamefont {R.}~\bibnamefont
				{Koley}},\ }\href {https://doi.org/10.1103/PhysRevD.94.123506} {\bibfield
			{journal} {\bibinfo  {journal} {Phys. Rev. D}\ }\textbf {\bibinfo {volume}
				{94}},\ \bibinfo {pages} {123506} (\bibinfo {year} {2016})},\ \Eprint
		{https://arxiv.org/abs/1512.08759} {arXiv:1512.08759 [hep-th]} \BibitemShut
		{NoStop}%
		\bibitem [{\citenamefont {Yang}\ \emph {et~al.}(2027)\citenamefont {Yang},
			\citenamefont {Tao}, \citenamefont {Wang},\ and\ \citenamefont
			{Zhu}}]{Yang:2026rzn}%
		\BibitemOpen
		\bibfield  {author} {\bibinfo {author} {\bibfnamefont {R.}~\bibnamefont
				{Yang}}, \bibinfo {author} {\bibfnamefont {J.}~\bibnamefont {Tao}}, \bibinfo
			{author} {\bibfnamefont {P.}~\bibnamefont {Wang}},\ and\ \bibinfo {author}
			{\bibfnamefont {M.}~\bibnamefont {Zhu}},\ }\href
		{https://doi.org/10.1088/1674-1137/ae9b9c} {\bibfield  {journal} {\bibinfo
				{journal} {Chin. Phys. C}\ }\textbf {\bibinfo {volume} {51}},\ \bibinfo
			{pages} {015102} (\bibinfo {year} {2027})},\ \Eprint
		{https://arxiv.org/abs/2606.16711} {arXiv:2606.16711 [astro-ph.CO]}
		\BibitemShut {NoStop}%
		\bibitem [{\citenamefont {Auclair}\ \emph {et~al.}(2024)\citenamefont
			{Auclair}, \citenamefont {Blachier},\ and\ \citenamefont
			{Ringeval}}]{Auclair:2024udj}%
		\BibitemOpen
		\bibfield  {author} {\bibinfo {author} {\bibfnamefont {P.}~\bibnamefont
				{Auclair}}, \bibinfo {author} {\bibfnamefont {B.}~\bibnamefont {Blachier}},\
			and\ \bibinfo {author} {\bibfnamefont {C.}~\bibnamefont {Ringeval}},\ }\href
		{https://doi.org/10.1088/1475-7516/2024/10/049} {\bibfield  {journal}
			{\bibinfo  {journal} {JCAP}\ }\textbf {\bibinfo {volume} {10}},\ \bibinfo
			{pages} {049}},\ \Eprint {https://arxiv.org/abs/2406.14152} {arXiv:2406.14152
			[astro-ph.CO]} \BibitemShut {NoStop}%
		\bibitem [{\citenamefont {Garcia}\ \emph {et~al.}(2023)\citenamefont {Garcia},
			\citenamefont {Germ{\'a}n}, \citenamefont {Gonzalez~Quaglia},\ and\
			\citenamefont {Colorado}}]{Garcia:2023tkk}%
		\BibitemOpen
		\bibfield  {author} {\bibinfo {author} {\bibfnamefont {M.~A.~G.}\
				\bibnamefont {Garcia}}, \bibinfo {author} {\bibfnamefont {G.}~\bibnamefont
				{Germ{\'a}n}}, \bibinfo {author} {\bibfnamefont {R.}~\bibnamefont
				{Gonzalez~Quaglia}},\ and\ \bibinfo {author} {\bibfnamefont {A.~M.~M.}\
				\bibnamefont {Colorado}},\ }\href
		{https://doi.org/10.1088/1475-7516/2023/12/015} {\bibfield  {journal}
			{\bibinfo  {journal} {JCAP}\ }\textbf {\bibinfo {volume} {12}},\ \bibinfo
			{pages} {015}},\ \Eprint {https://arxiv.org/abs/2306.15831} {arXiv:2306.15831
			[astro-ph.CO]} \BibitemShut {NoStop}%
		\bibitem [{\citenamefont {Chiba}\ and\ \citenamefont
			{Kohri}(2014)}]{Chiba:2014gfa}%
		\BibitemOpen
		\bibfield  {author} {\bibinfo {author} {\bibfnamefont {T.}~\bibnamefont
				{Chiba}}\ and\ \bibinfo {author} {\bibfnamefont {K.}~\bibnamefont {Kohri}},\
		}\href {https://doi.org/10.1093/ptep/ptu123} {\bibfield  {journal} {\bibinfo
				{journal} {PTEP}\ }\textbf {\bibinfo {volume} {2014}},\ \bibinfo {pages}
			{093E01} (\bibinfo {year} {2014})},\ \Eprint
		{https://arxiv.org/abs/1406.6117} {arXiv:1406.6117 [astro-ph.CO]}
		\BibitemShut {NoStop}%
		\bibitem [{\citenamefont {Chiba}\ and\ \citenamefont
			{Kohri}(2015)}]{Chiba:2014sva}%
		\BibitemOpen
		\bibfield  {author} {\bibinfo {author} {\bibfnamefont {T.}~\bibnamefont
				{Chiba}}\ and\ \bibinfo {author} {\bibfnamefont {K.}~\bibnamefont {Kohri}},\
		}\href {https://doi.org/10.1093/ptep/ptv007} {\bibfield  {journal} {\bibinfo
				{journal} {PTEP}\ }\textbf {\bibinfo {volume} {2015}},\ \bibinfo {pages}
			{023E01} (\bibinfo {year} {2015})},\ \Eprint
		{https://arxiv.org/abs/1411.7104} {arXiv:1411.7104 [astro-ph.CO]}
		\BibitemShut {NoStop}%
		\bibitem [{\citenamefont {Motohashi}(2015)}]{Motohashi:2014tra}%
		\BibitemOpen
		\bibfield  {author} {\bibinfo {author} {\bibfnamefont {H.}~\bibnamefont
				{Motohashi}},\ }\href {https://doi.org/10.1103/PhysRevD.91.064016} {\bibfield
			{journal} {\bibinfo  {journal} {Phys. Rev. D}\ }\textbf {\bibinfo {volume}
				{91}},\ \bibinfo {pages} {064016} (\bibinfo {year} {2015})},\ \Eprint
		{https://arxiv.org/abs/1411.2972} {arXiv:1411.2972 [astro-ph.CO]}
		\BibitemShut {NoStop}%
		\bibitem [{\citenamefont {Martin}\ \emph
			{et~al.}(2024{\natexlab{b}})\citenamefont {Martin}, \citenamefont
			{Ringeval},\ and\ \citenamefont {Vennin}}]{Martin:2024nlo}%
		\BibitemOpen
		\bibfield  {author} {\bibinfo {author} {\bibfnamefont {J.}~\bibnamefont
				{Martin}}, \bibinfo {author} {\bibfnamefont {C.}~\bibnamefont {Ringeval}},\
			and\ \bibinfo {author} {\bibfnamefont {V.}~\bibnamefont {Vennin}},\ }\href
		{https://doi.org/10.1209/0295-5075/ad847c} {\bibfield  {journal} {\bibinfo
				{journal} {EPL}\ }\textbf {\bibinfo {volume} {148}},\ \bibinfo {pages}
			{29002} (\bibinfo {year} {2024}{\natexlab{b}})},\ \Eprint
		{https://arxiv.org/abs/2404.15089} {arXiv:2404.15089 [astro-ph.CO]}
		\BibitemShut {NoStop}%
		\bibitem [{\citenamefont {Stewart}\ and\ \citenamefont
			{Lyth}(1993)}]{Stewart:1993bc}%
		\BibitemOpen
		\bibfield  {author} {\bibinfo {author} {\bibfnamefont {E.~D.}\ \bibnamefont
				{Stewart}}\ and\ \bibinfo {author} {\bibfnamefont {D.~H.}\ \bibnamefont
				{Lyth}},\ }\href {https://doi.org/10.1016/0370-2693(93)90379-V} {\bibfield
			{journal} {\bibinfo  {journal} {Phys. Lett. B}\ }\textbf {\bibinfo {volume}
				{302}},\ \bibinfo {pages} {171} (\bibinfo {year} {1993})},\ \Eprint
		{https://arxiv.org/abs/gr-qc/9302019} {arXiv:gr-qc/9302019} \BibitemShut
		{NoStop}%
		\bibitem [{\citenamefont {Schwarz}\ \emph {et~al.}(2001)\citenamefont
			{Schwarz}, \citenamefont {Terrero-Escalante},\ and\ \citenamefont
			{Garcia}}]{Schwarz:2001vv}%
		\BibitemOpen
		\bibfield  {author} {\bibinfo {author} {\bibfnamefont {D.~J.}\ \bibnamefont
				{Schwarz}}, \bibinfo {author} {\bibfnamefont {C.~A.}\ \bibnamefont
				{Terrero-Escalante}},\ and\ \bibinfo {author} {\bibfnamefont {A.~A.}\
				\bibnamefont {Garcia}},\ }\href
		{https://doi.org/10.1016/S0370-2693(01)01036-X} {\bibfield  {journal}
			{\bibinfo  {journal} {Phys. Lett. B}\ }\textbf {\bibinfo {volume} {517}},\
			\bibinfo {pages} {243} (\bibinfo {year} {2001})},\ \Eprint
		{https://arxiv.org/abs/astro-ph/0106020} {arXiv:astro-ph/0106020}
		\BibitemShut {NoStop}%
		\bibitem [{\citenamefont {Gong}\ and\ \citenamefont
			{Stewart}(2001)}]{Gong:2001he}%
		\BibitemOpen
		\bibfield  {author} {\bibinfo {author} {\bibfnamefont {J.-O.}\ \bibnamefont
				{Gong}}\ and\ \bibinfo {author} {\bibfnamefont {E.~D.}\ \bibnamefont
				{Stewart}},\ }\href {https://doi.org/10.1016/S0370-2693(01)00616-5}
		{\bibfield  {journal} {\bibinfo  {journal} {Phys. Lett. B}\ }\textbf
			{\bibinfo {volume} {510}},\ \bibinfo {pages} {1} (\bibinfo {year} {2001})},\
		\Eprint {https://arxiv.org/abs/astro-ph/0101225} {arXiv:astro-ph/0101225}
		\BibitemShut {NoStop}%
		\bibitem [{\citenamefont {Auclair}\ and\ \citenamefont
			{Ringeval}(2022)}]{Auclair:2022yxs}%
		\BibitemOpen
		\bibfield  {author} {\bibinfo {author} {\bibfnamefont {P.}~\bibnamefont
				{Auclair}}\ and\ \bibinfo {author} {\bibfnamefont {C.}~\bibnamefont
				{Ringeval}},\ }\href {https://doi.org/10.1103/PhysRevD.106.063512} {\bibfield
			{journal} {\bibinfo  {journal} {Phys. Rev. D}\ }\textbf {\bibinfo {volume}
				{106}},\ \bibinfo {pages} {063512} (\bibinfo {year} {2022})},\ \Eprint
		{https://arxiv.org/abs/2205.12608} {arXiv:2205.12608 [astro-ph.CO]}
		\BibitemShut {NoStop}%
		\bibitem [{\citenamefont {Nandi}()}]{Nandi:PaperII}%
		\BibitemOpen
		\bibfield  {author} {\bibinfo {author} {\bibfnamefont {D.}~\bibnamefont
				{Nandi}},\ }\bibinfo {note} {in preparation}\BibitemShut {NoStop}%
		\bibitem [{\citenamefont {Linde}(1983)}]{Linde:1983gd}%
		\BibitemOpen
		\bibfield  {author} {\bibinfo {author} {\bibfnamefont {A.~D.}\ \bibnamefont
				{Linde}},\ }\href {https://doi.org/10.1016/0370-2693(83)90837-7} {\bibfield
			{journal} {\bibinfo  {journal} {Phys. Lett. B}\ }\textbf {\bibinfo {volume}
				{129}},\ \bibinfo {pages} {177} (\bibinfo {year} {1983})}\BibitemShut
		{NoStop}%
		\bibitem [{\citenamefont {Boubekeur}\ and\ \citenamefont
			{Lyth}(2005)}]{Boubekeur:2005zm}%
		\BibitemOpen
		\bibfield  {author} {\bibinfo {author} {\bibfnamefont {L.}~\bibnamefont
				{Boubekeur}}\ and\ \bibinfo {author} {\bibfnamefont {D.~H.}\ \bibnamefont
				{Lyth}},\ }\href {https://doi.org/10.1088/1475-7516/2005/07/010} {\bibfield
			{journal} {\bibinfo  {journal} {JCAP}\ }\textbf {\bibinfo {volume} {07}},\
			\bibinfo {pages} {010}},\ \Eprint {https://arxiv.org/abs/hep-ph/0502047}
		{arXiv:hep-ph/0502047} \BibitemShut {NoStop}%
		\bibitem [{\citenamefont {Kallosh}\ \emph {et~al.}(2014)\citenamefont
			{Kallosh}, \citenamefont {Linde},\ and\ \citenamefont
			{Roest}}]{Kallosh:2014rga}%
		\BibitemOpen
		\bibfield  {author} {\bibinfo {author} {\bibfnamefont {R.}~\bibnamefont
				{Kallosh}}, \bibinfo {author} {\bibfnamefont {A.}~\bibnamefont {Linde}},\
			and\ \bibinfo {author} {\bibfnamefont {D.}~\bibnamefont {Roest}},\ }\href
		{https://doi.org/10.1007/JHEP08(2014)052} {\bibfield  {journal} {\bibinfo
				{journal} {JHEP}\ }\textbf {\bibinfo {volume} {08}},\ \bibinfo {pages}
			{052}},\ \Eprint {https://arxiv.org/abs/1405.3646} {arXiv:1405.3646 [hep-th]}
		\BibitemShut {NoStop}%
		\bibitem [{\citenamefont {Pal}\ \emph {et~al.}(2010)\citenamefont {Pal},
			\citenamefont {Pal},\ and\ \citenamefont {Basu}}]{Pal:2009sd}%
		\BibitemOpen
		\bibfield  {author} {\bibinfo {author} {\bibfnamefont {B.~K.}\ \bibnamefont
				{Pal}}, \bibinfo {author} {\bibfnamefont {S.}~\bibnamefont {Pal}},\ and\
			\bibinfo {author} {\bibfnamefont {B.}~\bibnamefont {Basu}},\ }\href
		{https://doi.org/10.1088/1475-7516/2010/01/029} {\bibfield  {journal}
			{\bibinfo  {journal} {JCAP}\ }\textbf {\bibinfo {volume} {01}},\ \bibinfo
			{pages} {029}},\ \Eprint {https://arxiv.org/abs/0908.2302} {arXiv:0908.2302
			[hep-th]} \BibitemShut {NoStop}%
		\bibitem [{\citenamefont {Freese}\ \emph {et~al.}(1990)\citenamefont {Freese},
			\citenamefont {Frieman},\ and\ \citenamefont {Olinto}}]{Freese:1990rb}%
		\BibitemOpen
		\bibfield  {author} {\bibinfo {author} {\bibfnamefont {K.}~\bibnamefont
				{Freese}}, \bibinfo {author} {\bibfnamefont {J.~A.}\ \bibnamefont
				{Frieman}},\ and\ \bibinfo {author} {\bibfnamefont {A.~V.}\ \bibnamefont
				{Olinto}},\ }\href {https://doi.org/10.1103/PhysRevLett.65.3233} {\bibfield
			{journal} {\bibinfo  {journal} {Phys. Rev. Lett.}\ }\textbf {\bibinfo
				{volume} {65}},\ \bibinfo {pages} {3233} (\bibinfo {year}
			{1990})}\BibitemShut {NoStop}%
		\bibitem [{\citenamefont {Silverstein}\ and\ \citenamefont
			{Westphal}(2008)}]{Silverstein:2008sg}%
		\BibitemOpen
		\bibfield  {author} {\bibinfo {author} {\bibfnamefont {E.}~\bibnamefont
				{Silverstein}}\ and\ \bibinfo {author} {\bibfnamefont {A.}~\bibnamefont
				{Westphal}},\ }\href {https://doi.org/10.1103/PhysRevD.78.106003} {\bibfield
			{journal} {\bibinfo  {journal} {Phys. Rev. D}\ }\textbf {\bibinfo {volume}
				{78}},\ \bibinfo {pages} {106003} (\bibinfo {year} {2008})},\ \Eprint
		{https://arxiv.org/abs/0803.3085} {arXiv:0803.3085 [hep-th]} \BibitemShut
		{NoStop}%
		\bibitem [{\citenamefont {McAllister}\ \emph {et~al.}(2010)\citenamefont
			{McAllister}, \citenamefont {Silverstein},\ and\ \citenamefont
			{Westphal}}]{McAllister:2008hb}%
		\BibitemOpen
		\bibfield  {author} {\bibinfo {author} {\bibfnamefont {L.}~\bibnamefont
				{McAllister}}, \bibinfo {author} {\bibfnamefont {E.}~\bibnamefont
				{Silverstein}},\ and\ \bibinfo {author} {\bibfnamefont {A.}~\bibnamefont
				{Westphal}},\ }\href {https://doi.org/10.1103/PhysRevD.82.046003} {\bibfield
			{journal} {\bibinfo  {journal} {Phys. Rev. D}\ }\textbf {\bibinfo {volume}
				{82}},\ \bibinfo {pages} {046003} (\bibinfo {year} {2010})},\ \Eprint
		{https://arxiv.org/abs/0808.0706} {arXiv:0808.0706 [hep-th]} \BibitemShut
		{NoStop}%
		\bibitem [{\citenamefont {Binetruy}\ and\ \citenamefont
			{Dvali}(1996)}]{Binetruy:1996xj}%
		\BibitemOpen
		\bibfield  {author} {\bibinfo {author} {\bibfnamefont {P.}~\bibnamefont
				{Binetruy}}\ and\ \bibinfo {author} {\bibfnamefont {G.~R.}\ \bibnamefont
				{Dvali}},\ }\href {https://doi.org/10.1016/S0370-2693(96)01083-0} {\bibfield
			{journal} {\bibinfo  {journal} {Phys. Lett. B}\ }\textbf {\bibinfo {volume}
				{388}},\ \bibinfo {pages} {241} (\bibinfo {year} {1996})},\ \Eprint
		{https://arxiv.org/abs/hep-ph/9606342} {arXiv:hep-ph/9606342} \BibitemShut
		{NoStop}%
		\bibitem [{\citenamefont {Shafi}\ and\ \citenamefont
			{Senoguz}(2006)}]{Shafi:2006cs}%
		\BibitemOpen
		\bibfield  {author} {\bibinfo {author} {\bibfnamefont {Q.}~\bibnamefont
				{Shafi}}\ and\ \bibinfo {author} {\bibfnamefont {V.~N.}\ \bibnamefont
				{Senoguz}},\ }\href {https://doi.org/10.1103/PhysRevD.73.127301} {\bibfield
			{journal} {\bibinfo  {journal} {Phys. Rev. D}\ }\textbf {\bibinfo {volume}
				{73}},\ \bibinfo {pages} {127301} (\bibinfo {year} {2006})},\ \Eprint
		{https://arxiv.org/abs/astro-ph/0603830} {arXiv:astro-ph/0603830}
		\BibitemShut {NoStop}%
		\bibitem [{\citenamefont {Coleman}\ and\ \citenamefont
			{Weinberg}(1973)}]{Coleman:1973jx}%
		\BibitemOpen
		\bibfield  {author} {\bibinfo {author} {\bibfnamefont {S.~R.}\ \bibnamefont
				{Coleman}}\ and\ \bibinfo {author} {\bibfnamefont {E.~J.}\ \bibnamefont
				{Weinberg}},\ }\href {https://doi.org/10.1103/PhysRevD.7.1888} {\bibfield
			{journal} {\bibinfo  {journal} {Phys. Rev. D}\ }\textbf {\bibinfo {volume}
				{7}},\ \bibinfo {pages} {1888} (\bibinfo {year} {1973})}\BibitemShut
		{NoStop}%
		\bibitem [{\citenamefont {Allahverdi}\ \emph {et~al.}(2008)\citenamefont
			{Allahverdi}, \citenamefont {Dutta},\ and\ \citenamefont
			{Mazumdar}}]{Allahverdi:2008bt}%
		\BibitemOpen
		\bibfield  {author} {\bibinfo {author} {\bibfnamefont {R.}~\bibnamefont
				{Allahverdi}}, \bibinfo {author} {\bibfnamefont {B.}~\bibnamefont {Dutta}},\
			and\ \bibinfo {author} {\bibfnamefont {A.}~\bibnamefont {Mazumdar}},\ }\href
		{https://doi.org/10.1103/PhysRevD.78.063507} {\bibfield  {journal} {\bibinfo
				{journal} {Phys. Rev. D}\ }\textbf {\bibinfo {volume} {78}},\ \bibinfo
			{pages} {063507} (\bibinfo {year} {2008})},\ \Eprint
		{https://arxiv.org/abs/0806.4557} {arXiv:0806.4557 [hep-ph]} \BibitemShut
		{NoStop}%
		\bibitem [{\citenamefont {Lucchin}\ and\ \citenamefont
			{Matarrese}(1985)}]{Lucchin:1984yf}%
		\BibitemOpen
		\bibfield  {author} {\bibinfo {author} {\bibfnamefont {F.}~\bibnamefont
				{Lucchin}}\ and\ \bibinfo {author} {\bibfnamefont {S.}~\bibnamefont
				{Matarrese}},\ }\href {https://doi.org/10.1103/PhysRevD.32.1316} {\bibfield
			{journal} {\bibinfo  {journal} {Phys. Rev. D}\ }\textbf {\bibinfo {volume}
				{32}},\ \bibinfo {pages} {1316} (\bibinfo {year} {1985})}\BibitemShut
		{NoStop}%
	\end{thebibliography}
\end{document}